\documentclass[aps,prl,reprint,amsmath,amssymb,nofootinbib,longbibliography]{revtex4-2}
\usepackage{graphicx,booktabs,xcolor,array,placeins}
\usepackage{microtype}
\usepackage[colorlinks=true,linkcolor=black,citecolor=blue!45!black,urlcolor=blue!45!black]{hyperref}
\hypersetup{pdftitle={Predicting the Power-Law Tail of Tunneling Decay from the Resonance Width},pdfauthor={Tinglong Feng}}
\newcommand{\ii}{\mathrm i}
\newcommand{\dd}{\mathrm d}
\newcommand{\ee}{\mathrm e}
\newcommand{\SMcell}[2]{%
  \parbox[t]{#1\linewidth}{\raggedright #2%
    \rule[-\arraystretch\dp\strutbox]{0pt}{0pt}}}
\newcounter{letterheading}
\newcommand{\head}[1]{%
  \par\medskip\noindent\stepcounter{letterheading}%
  \pdfbookmark[1]{#1}{letter.\arabic{letterheading}}%
  \textit{#1.}---}
\newcommand{\norm}[1]{\lVert#1\rVert_W}
\begin{document}
\title{Predicting the Power-Law Tail of Tunneling Decay from the Resonance Width}
\author{Tinglong Feng}
\email{tinglong.feng@ista.ac.at}
\affiliation{Institute of Science and Technology Austria (ISTA), Am Campus 1, 3400 Klosterneuburg, Austria}
\begin{abstract}
Faster exponential decay can leave a larger population at late times. We study ground-state tunneling from a flat half-line well. As the barrier rises at fixed shape and width, the inverse-cube tail coefficient scales as the squared linewidth with a universal prefactor set by the closed-well energy. AI-assisted proofs verified in Lean~4 show that the crossover time in lifetimes is asymptotic to ten times the barrier action. In this limit, fixed equilibrium occupations in an ideal Fermi gas advance the crossing by up to half a lifetime. We propose a two-port optical readout at finite height.
\end{abstract}
\maketitle

\head{Introduction}
Can a tunneling lifetime predict how many particles remain in a well long after the exponential regime? During exponential decay the outward flux per trapped particle is $\Gamma/\hbar$~\cite{direct16}. Instanton and outgoing-wave calculations agree on the ground-state width $\Gamma$~\cite{garbrecht26} and hence the lifetime $\tau=\hbar/\Gamma$~\cite{fonda1978}. The width probes a resonance at positive energy. The late population probes the continuum near zero.

The probability of remaining in the well (nonescape) differs from that of return to the initial state~\cite{gc95,comment98}. For a point barrier the inverse-cube nonescape tail, its coefficient and orbital weights are known~\cite{winter1961,dicus02,delcampo2006}. Earlier work gave logarithmic crossover estimates~\cite{cavalcanti1999,krauss2008} and linked return to the linewidth~\cite{garcia01}, with a fifth power in the crossover law for a single resonance~\cite{RamirezJimenez2019}.

Experiments have seen deviations from exponential decay in atomic tunneling at short times~\cite{wilkinson1997} and in molecular luminescence at late times~\cite{rothe2006,giacosa2026}. Photonic lattices have simulated both regimes~\cite{crespi2019}.

We show that for a class of finite-width barriers one transfer factor fixes both the linewidth and the threshold amplitude as the barrier rises. After ground-state release the whole-well probability obeys $P_1(t)\sim C_1t^{-3}$ at fixed height. At fixed shape and width, $C_1\sim(\pi/96)(\hbar/E_1)^3(\Gamma_1/E_1)^2$ in the opaque limit, where $E_1$ is the closed-well ground-state energy and $\Gamma_1$ the first resonance width. Thus at a common late time a shorter lifetime can mean a larger population.

The companion paper~\cite{mathpaper} proves this matching and controls the relative error in the population through the receding crossover. From the AI-assisted proofs verified in Lean~4~\cite{leanrepo} we read off a matter-wave mirror picture. It explains the squared linewidth and suggests how to locate the crossover optically even when finite-height corrections are large.

\begin{figure*}[t]
\centering\includegraphics[width=\textwidth]{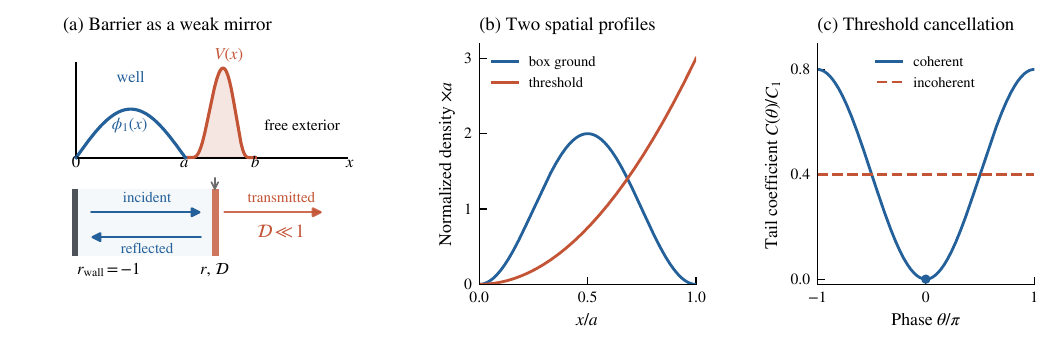}
\caption{Matter-wave mirror and threshold response. (a) Ground-state wave function $\phi_1$ and barrier on separate vertical scales. Here $U(\ell s)=\exp[4-1/(s(1-s))+0.65(2s-1)]$ for $0<s<1$ and zero elsewhere. Arrows show the directions of the stationary-wave components. (b) Ground-state density and limiting late-time density $3x^2/a^3$ conditional on finding the particle in the well. Both integrate to one. (c) Tail coefficient ratio $C(\theta)/C_1$ for $\psi_\theta=(\phi_1+2\ee^{\ii\theta}\phi_2)/\sqrt5$. The ratio is $(4/5)\sin^2(\theta/2)$. An incoherent mixture with the same populations gives $2/5$.}
\label{fig:mirror}
\end{figure*}

\head{Setup}
A particle of mass $m$ moves on the half-line $x>0$ with Hamiltonian $H=-(\hbar^2/2m)\partial_x^2+V(x)$ and a hard wall, $\psi(0)=0$. A nonnegative barrier at $a<x<b=a+\ell$ separates the well $W=(0,a)$ from the free exterior [Fig.~\ref{fig:mirror}(a)]. Both have $V=0$. Before release, particles occupy the closed-well orbitals $\phi_n(x)=\sqrt{2/a}\,\sin(n\pi x/a)$, extended by zero, with energies $E_n=n^2E_1$ and $E_1=\pi^2\hbar^2/(2ma^2)$. For one particle the well detector measures $P(t)=\int_0^a|\psi(t,x)|^2\,\dd x=\norm{\psi(t)}^2$.

We increase the energy scale $V_0$ in $V(a+\xi)=V_0U(\xi)$, with $s=\xi/\ell\in[0,1]$, keeping the well, barrier shape, and barrier width fixed. The profile $U$ is bounded, nonnegative, and piecewise continuous on a finite partition, with positive integral on every subinterval of nonzero length. The first well resonance $z_1=E_R-\ii\Gamma_1/2$ approaches the lowest closed-well energy $E_1$ in the opaque limit. Its lifetime is $\tau_1=\hbar/\Gamma_1$. The dimensionless barrier action at energy $E$ is
\begin{equation}
 S(E)=\frac1\hbar\int_a^b\sqrt{2m[V(x)-E]_+}\,\dd x ;
 \label{eq:actions}
\end{equation}
we write $S_0=S(0)$ and $S_R=S(E_R)$. As the barrier rises, $S_R/S_0\to1$.

\head{The weakly transmitting mirror}
The barrier acts as a partially transmitting mirror for matter waves~\cite{landau,landaufields}. At late times the relevant wavelengths far exceed the well size, and the reflection phase matters.

The stationary Schr\"odinger equation,
\[
 -\frac{\hbar^2}{2m}\frac{\dd^2\psi}{\dd x^2}+V(x)\psi=E\psi ,
\]
is equivalent to a first-order system in the spatial coordinate $x$,
\begin{equation}
 \frac{\dd}{\dd x}\binom{\psi}{\psi'}
 =\begin{pmatrix}0&1\\2m(V-E)/\hbar^2&0\end{pmatrix}\binom{\psi}{\psi'} .
 \label{eq:spatial-flow}
\end{equation}
The transfer matrix $T(E)$ maps $(\psi,\psi')$ from $a$ to $b$. The generator in Eq.~(\ref{eq:spatial-flow}) has zero trace, so $\det T=1$. The map preserves the Wronskian and, at real energy, the probability current.

At zero energy the solution $c$ with $c(a)=1$ and $c'(a)=0$ stays positive and grows across the barrier. Its slope at the exit, $K=T_{21}(0)=c'(b)>0$, sets the scale of the entire transfer matrix in the opaque limit,
\begin{equation}
 \frac{T(E)}{K}\longrightarrow
 \begin{pmatrix}0&0\\1&0\end{pmatrix},\qquad
 \ln(aK)=S_0+o(S_0),
 \label{eq:common-transfer}
\end{equation}
uniformly on compact sets of complex energies~\cite{mathpaper}. Section~\ref{sec:transfer-sm} of the Supplemental Material (SM) outlines the proof~\cite{SM}. This uniformity links the zero-energy threshold to finite-energy resonances.

For incidence from the well side with wave number $k=\sqrt{2mE}/\hbar$, matching across the isolated barrier gives the reflection amplitude and transmission probability
\begin{equation}
 \begin{gathered}
 r(E)=\frac{T_{21}+k^2T_{12}+\ii k(T_{22}-T_{11})}{\Delta},\\
 \Delta=\ii k(T_{11}+T_{22})+k^2T_{12}-T_{21},\quad
 \mathcal D(E)=\frac{4k^2}{|\Delta|^2} ,
 \end{gathered}
 \label{eq:mirror-scattering}
\end{equation}
with $|r|^2+\mathcal D=1$ at real energy. Summing the round trips between the wall and the mirror gives the continuum states $\chi_E$ normalized per unit energy. For $x$ and $y$ in the well,
\begin{equation}
 \chi_E(x)\chi_E^*(y)=\frac{2m}{\pi\hbar^2k}\,
 \frac{\mathcal D(E)\sin(kx)\sin(ky)}{|1+r(E)\ee^{2\ii ka}|^2} .
 \label{eq:spectral-kernel}
\end{equation}
A particle initially confined to the well evolves according to
\begin{equation}
 \psi(t,x)=\int_0^\infty\!\dd E\,\ee^{-\ii Et/\hbar}\chi_E(x)\!\int_0^a\!\dd y\,\chi_E^*(y)\psi(0,y)
 \label{eq:spectral-evolution}
\end{equation}
for $x$ in the well. Resonance poles give exponential decay and the low-energy endpoint gives the power law. The pole $z_1$ belongs to the analytically continued kernel. The self-adjoint Hamiltonian $H$ has real spectrum.

The complex zeros of the round-trip denominator near the closed-well levels locate the resonances. For the lowest level, $k_1=\pi/a$, the identity $\det T=1$ and the common transfer factor give
\begin{equation}
 \mathcal D(E_1)\sim\frac{4k_1^2}{K^2},\qquad
 \Gamma_1\sim\frac{2\hbar^2k_1^3}{maK^2}
 \sim\frac{E_1}{\pi}\mathcal D(E_1).
 \label{eq:width-transmission}
\end{equation}
Thus, to leading order, the decay rate $\Gamma_1/\hbar$ is the transmission probability divided by the round-trip time $2a/v_1$, where $v_1=\hbar k_1/m$.

At fixed height and long wavelengths, $ka\ll1$, Eq.~(\ref{eq:mirror-scattering}) gives $\mathcal D(E)\sim4k^2/K^2$ and $r=-1-2\ii k\ell_0+O(k^2)$ with $\ell_0=T_{22}(0)/K$ real. The reflection phase is that of a hard wall at $a+\ell_0$. The transmission probability and the squared modulus of the round-trip denominator vanish quadratically, giving
\begin{equation}
 \frac{\mathcal D(E)}{|1+r(E)\ee^{2\ii ka}|^2}\longrightarrow
 \frac{1}{K^2(a+\ell_0)^2}=\frac{1}{F(0)^2} ,
 \label{eq:threshold-mirror}
\end{equation}
where $F(0)=aK+T_{22}(0)>0$ is the zero-energy Jost function. Reversing an asymmetric barrier preserves $\mathcal D(E)$ at every energy. The length $\ell_0$ and hence the tail can change (SM, Sec.~\ref{sec:transfer-sm}). In the opaque limit $\ell_0/a\to0$, so $F(0)^{-2}\sim\mathcal D_1/(4\pi^2)$ with $\mathcal D_1=\mathcal D(E_1)$.

Choose real standing waves normalized per unit wave number, $\chi_k=\sqrt{\hbar^2k/m}\,\chi_E$. Then
\begin{equation}
 \chi_k(x)\sim\sqrt{\frac2\pi}\,\frac{kx}{F(0)}
 \simeq\sqrt{\frac2\pi}\,\frac{\sqrt{\mathcal D_1}}{2\pi}kx ,
 \label{eq:long-wave}
\end{equation}
where we take $k\downarrow0$ at fixed height before the opaque limit. The long wave enters twice, in the initial overlap and at the observation point. Together these factors supply one transmission probability. For a box orbital or finite superposition, define $J=\int_0^ay\,\psi(0,y)\,\dd y$. The leading endpoint term in Eq.~(\ref{eq:spectral-evolution}) is
\[
 \frac{2xJ}{\pi F(0)^2}\int_0^\infty\dd k\,k^2\ee^{-\ii\hbar k^2t/(2m)} .
\]
Abel regularization and a remainder estimate (SM, Sec.~\ref{sec:threshold-sm}) give the late wave in the well,
\begin{equation}
 \begin{gathered}
 \psi(t)|_W=t^{-3/2}\mathcal U+o_W(t^{-3/2}),\\
 \mathcal U(x)=\frac{\ee^{-3\pi\ii/4}}{2\sqrt\pi F(0)^2}
 \left(\frac{2m}{\hbar}\right)^{3/2}xJ ,
 \end{gathered}
 \label{eq:threshold-tail}
\end{equation}
as $t\to\infty$ at fixed height. For $J\ne0$ the population in the well thus decays as $P(t)\sim Ct^{-3}$ with $C=\norm{\mathcal U}^2$. For $J=0$ the leading tail vanishes, $P(t)=o(t^{-3})$. The ground orbital has $J_1=\sqrt2\,a^{3/2}/\pi$.

\head{Width-controlled crossover}
For the ground orbital of the box, Eq.~(\ref{eq:threshold-tail}) gives $C_1/t_1^3=\pi^3/[6K^4(a+\ell_0)^4]$ with $t_1=\hbar/E_1$. At any fixed height the transmission slope and reflection phase at threshold thus fix $C_1$. As the barrier rises, $\ell_0/a\to0$ and $K^{-2}$ cancels between the threshold amplitude and linewidth. Writing the pole contribution as $\ee^{-\ii z_1t/\hbar}R_1$ gives
\begin{equation}
 A_1=\norm{R_1}\longrightarrow1,\qquad
 \frac{C_1/t_1^3}{(\Gamma_1/E_1)^2}\longrightarrow\frac\pi{96},
 \label{eq:matched-weights}
\end{equation}
These limits extend to a ground state released by removing a cap $V_0v_c$ beyond $b$ with $v_c>0$ fixed (SM, Sec.~\ref{sec:cap}). The crossover is the late intersection of the envelopes $A_1^2\ee^{-t/\tau_1}$ and $C_1t^{-3}$. At $t_\times=X\tau_1$, $X>3$,
\begin{equation}
 X^3\ee^{-X}=\frac{C_1}{A_1^2}\left(\frac{\Gamma_1}{\hbar}\right)^3
 \sim\frac\pi{96}\left(\frac{\Gamma_1}{E_1}\right)^5
 \sim\frac{\mathcal D_1^5}{96\pi^4} .
 \label{eq:ground-crossing}
\end{equation}
With $L=\ln(E_1/\Gamma_1)$ the late root is $X=5L+3\ln(5L)+\ln(96/\pi)+o(1)$. Its leading logarithm agrees with earlier crossover estimates~\cite{cavalcanti1999,krauss2008}.

Why the fifth power? Near threshold, phases add coherently for $k\lesssim k_t=\sqrt{2m/(\hbar t)}$. At $t=X\tau_1$, $(ak_t)^2\sim\pi\mathcal D_1/X$. Each standing wave supplies $\sqrt{\mathcal D_1}$ from transmission and a factor of order $ak_t$ from the wall node. Integration supplies a third factor $ak_t$. Squaring gives $\mathcal D_1^2(ak_t)^6\propto\mathcal D_1^5X^{-3}$. Since $\ln\mathcal D_1=-2S_R+o(S_R)$, coupling contributes $4S_R$ to the negative logarithm of the probability and the inverse-cube tail in lifetime units adds $6S_R$ at leading order. Balancing against $\ee^{-X}$ gives $X/S_R\to10$.

The whole-well coefficient $\pi/96$ exceeds the ground-state return coefficient $1/(16\pi)$~\cite{RamirezJimenez2019} by the factor $\pi^2/6$ found for a point barrier~\cite{dicus02}. SM Sec.~\ref{sec:crossing-sm} compares propagator and current estimates~\cite{fmt2025,janssen26}.

\begin{figure*}[t]
\centering\includegraphics[width=\textwidth]{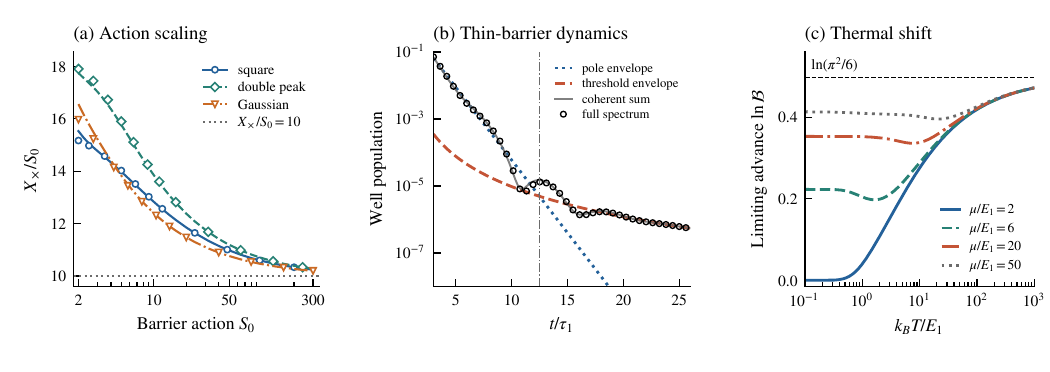}
\caption{Barrier shape, dynamics, and statistics. (a) Crossing $X_\times=t_\times/\tau_1$ divided by $S_0$ at $\ell/a=1/2$. Symbols use the computed pole and tail weights. Curves use the linewidth in Eq.~(\ref{eq:ground-crossing}). (b) Thin square barrier ($V_0/E_1=16/\pi^2$, $\ell/a=0.1$, $S_0=0.4$, $\Gamma_1/E_1=0.468$). Points show spectral quadrature. Curves show the finite-height envelopes and the population from the coherent sum of the waves. The vertical line marks envelope equality, outside the window of Eq.~(\ref{eq:moving-window}). (c) Limiting advance $\ln\mathcal B$ for Fermi--Dirac occupations at fixed $\mu/E_1$. The upper line marks $\ln(\pi^2/6)$.}
\label{fig:crossing}
\end{figure*}

Figure~\ref{fig:crossing}(a) compares three barriers at equal $S_0$. The square barrier has $U=1$. The double peak has $U(\ell s)=0.04$ for $1/4\le s<3/4$ and $1$ on the outer quarters. The truncated Gaussian has $U(\ell s)=\exp[-(s-1/2)^2/(2\cdot0.18^2)]$. In all three cases $X/S_0$ approaches ten slowly. For the square and double peak we find $\Gamma_1^{\rm peak}/\Gamma_1^{\rm sq}\to1/9$ and $X=10S_0+13\ln S_0+O(1)$ (SM, Sec.~\ref{sec:numerics-sm}).

\head{Degenerate and thermal Fermi gases}
As the barrier rises, $\Gamma_n/\Gamma_1\to n^3$ at fixed $n$ (SM, Sec.~\ref{sec:gas-sm}). Why does one linewidth still suffice for a gas?

Fill the lowest $N$ box orbitals with noninteracting spin-polarized fermions. After collisionless release the Slater determinant gives the mean number in the well $N_W^{(N)}(t)=\sum_{n=1}^NP_n(t)$, where $P_n(t)=\norm{\ee^{-\ii Ht/\hbar}\phi_n}^2$. The probability that all remain is a different observable~\cite{delcampo2011} (SM, Sec.~\ref{sec:scope-controls}). Each orbital contributes through its threshold overlap,
\begin{equation}
 J_n=\frac{(-1)^{n+1}}{n}J_1,\qquad
 N_W^{(N)}(t)\sim C_1t^{-3}\sum_{n=1}^N\frac1{n^2} .
 \label{eq:filled-tail}
\end{equation}
Partial cancellation between lobes gives the weight $1/n^2$, as for a point barrier $V(x)=(\hbar^2\lambda/2ma)\delta(x-a)$~\cite{delcampo2006}. At fixed height the second filled orbital increases the late count by a factor $5/4$, giving $5/8$ per particle relative to the ground orbital.

At finite height excited orbitals also populate the first resonance. As $z_1\to E_1$, orthogonality selects the ground orbital for the pole. Every orbital feeds the tail.

For fixed diagonal occupations $w_n\ge0$, $w_1>0$, $\sum_nn^6w_n<\infty$, the mean count is $N_W(t)=\sum_nw_nP_n(t)$. Fermi--Dirac weights $w_n=[1+\ee^{\beta(E_n-\mu)}]^{-1}$ satisfy these conditions at fixed $\beta=1/k_BT>0$ and chemical potential $\mu$~\cite{landaustat}. Temperature enters only through the initial occupations. At fixed height the tail coefficient is $C_w=C_1W_w$, with $W_w=\sum_nw_n/n^2$. With $R_n$ the first-pole profile excited by $\phi_n$, $A_w^2=\sum_nw_n\norm{R_n}^2\to w_1$ in the opaque limit. The envelopes $A_w^2\ee^{-t/\tau_1}$ and $C_wt^{-3}$ cross at $t=X_w\tau_1$, $X_w>3$, with
\begin{equation}
 X_w^3\ee^{-X_w}=\frac\pi{96}\left(\frac{\Gamma_1}{E_1}\right)^5
 \mathcal B\,[1+o(1)],\quad \mathcal B=\frac{W_w}{w_1} .
 \label{eq:ensemble-crossing}
\end{equation}
With $X_1=X$ for ground-state release, $X_1-X_w\to\ln\mathcal B$ and $X_w/S_R\to10$. Fermi--Dirac occupations yield
\begin{equation}
 \mathcal B(T,\mu)=\sum_{n\ge1}
 \frac{1+\ee^{\beta(E_1-\mu)}}{n^2[1+\ee^{\beta(E_n-\mu)}]}.
 \label{eq:thermal-factor}
\end{equation}
For filled and thermal gases $w_n\le w_1$, so $1\le\mathcal B\le\pi^2/6$. The limiting advance is at most $\ln(\pi^2/6)\simeq0.498$ lifetimes. This bound can fail at finite height. At fixed $\mu$ the advance approaches the bound, possibly nonmonotonically, as $T\to\infty$ after the opaque limit [Fig.~\ref{fig:crossing}(c)].

A fixed-height expansion gives no error bound at the receding crossing. Let $M_n(t)=\ee^{-\ii z_1t/\hbar}R_n+t^{-3/2}\mathcal U_n$ be the coherent sum of the pole and threshold waves and $N_{\rm lead}(t)=\sum_nw_n\norm{M_n(t)}^2$. Throughout the moving window $I_{\rm cross}=\{t:8S_0\le t/\tau_1\le12S_0\}$,
\begin{equation}
 \sup_{t\in I_{\rm cross}}\frac{|N_W(t)-N_{\rm lead}(t)|}
 {N_{\rm lead}(t)}\longrightarrow0
 \label{eq:moving-window}
\end{equation}
as the barrier rises at fixed occupations~\cite{mathpaper,leanrepo}. Eventually the window contains the crossing. The limit gives no finite-height error bar. The sixth moment controls the sum, and distinct spatial profiles prevent complete cancellation (SM, Secs.~\ref{sec:window-sm} and \ref{sec:formal-map}).

The pole beats against the threshold at $E_R/\hbar$. Over one period $T_b=2\pi\hbar/E_R$ centered on $t_w=X_w\tau_1$, the visibility $(N_{\max}-N_{\min})/(N_{\max}+N_{\min})$ tends to $\sqrt6/(\pi\sqrt{\mathcal B})$ (SM, Sec.~\ref{sec:window-sm}). Only the ground orbital contributes to the leading interference. In this limit an advance $\Delta X=X_1-X_w$ reduces visibility by a factor $\ee^{-\Delta X/2}$. Filling a second orbital gives $\Delta X\to\ln(5/4)\simeq0.223$ and reduces the limiting visibility from $0.780$ to $0.697$.

At fixed height the normalized density tends to $3x^2/a^3$ in $L^1(W)$ at late times [Fig.~\ref{fig:mirror}(b)]. The half nearest the barrier, $D=(a/2,a)$, collects $7/8$ of the tail and, at high opacity, half the pole signal. Average $N_D$ and $N_W$ over $T_b$ centered on $t$. For fixed $u=(t-t_w)/\tau_1$, the interference averages out as the barrier rises, giving
\[
 f_D(t)=\frac{\overline N_D(t)}{\overline N_W(t)}
 \longrightarrow \frac12+\frac{3}{8(1+\ee^{-u})}.
\]
The limiting value $f_D=11/16$ marks the crossing. At finite height the pole fraction needs calibration and $T_b\ll\tau_1$ can fail, as in Fig.~\ref{fig:crossing}(b).

\head{Experiments}
To test the threshold overlap at fixed height, prepare $\psi_\theta=(\phi_1+2\ee^{\ii\theta}\phi_2)/\sqrt5$. Compare its well fraction $P_\theta(t)$ with $P_1(t)$ at the same time. Since $J_2=-J_1/2$, the tail coefficient $C(\theta)=\lim_{t\to\infty}t^3P_\theta(t)$ obeys
\begin{equation}
 \lim_{t\to\infty}\frac{P_\theta(t)}{P_1(t)}
 =\frac{C(\theta)}{C_1}=\frac45\sin^2\frac\theta2 .
 \label{eq:phase-scan}
\end{equation}
At $\theta=0$, exact threshold cancellation~\cite{miyamoto04,noth2023} raises the decay exponent and changes the crossover scaling (SM, Sec.~\ref{sec:cap}). Compare $\theta=\pi$ with the $\pm\pi/2$ average, equal to the incoherent mean at all times. Their ratios to $P_1$ tend to $4/5$ and $2/5$ even without a barrier [Fig.~\ref{fig:mirror}(c)]. Comparing ground-state counts with and without the barrier isolates the late attenuation $F(0)^{-4}$.

For a nearly noninteracting $^{39}$K condensate~\cite{eid2024}, take $a=10\,\mu{\rm m}$, $\ell=a/2$ and the Gaussian in Fig.~\ref{fig:crossing}(a). Its peak $V_0/h=5.19$~Hz lies below both occupied levels. At $0.491$~s the calculated ratios are $0.8035$ and $0.4018$ while $t^3P_1$ is still $15\%$ below its plateau. For $10^5$ atoms across dilute wells the excess at $\pi$ is $0.13$ atoms per release. With ideal detection and zero background, a signal-to-noise ratio of three requires 175 releases per phase (SM, Sec.~\ref{sec:scope-controls}).

To test the linewidth law, vary only the height for each profile. Measure $E_1$ and $\Gamma_1$ independently of late counts. At matched $g=\Gamma_1/E_1$, compare plateaus of $t^3N_W(t)$ for known occupations against
\begin{equation}
 \frac{C_w/t_1^3}{(\Gamma_1/E_1)^2}
 \longrightarrow\frac\pi{96} W_w .
 \label{eq:width-tail-test}
\end{equation}
At $g=0.3$ and $\ell/a=0.1$ the eight profiles in SM Table~\ref{tab:robust-sm} give $C_1$ between $5.94$ and $7.65$ times the linewidth prediction. The ratio of tail to pole weights enters $X-3\ln X$ logarithmically. The crossings occur at $15.71$--$16.09$ lifetimes, earlier than the predicted $18.13$. In Fig.~\ref{fig:crossing}(b) the coefficient ratio is $13.1$ and the envelopes meet at $12.49$ lifetimes versus the predicted $15.43$. In a scan of 381 cases, $C_1$ agrees within $10\%$ only when each envelope at equality lies below $2.51\times10^{-11}$ (SM, Table~\ref{tab:signal-cuts}). Testing $X/S_R\to10$ requires independent action calibration.

How can one locate the crossing despite interference? In paraxial optics~\cite{MarteStenholm1997} the node of an odd field between symmetric index depressions acts as the hard wall. Let $\Pi_R$ and $\Pi_h$ project onto the calibrated pole profile and the linear threshold profile. These modes overlap. A coherent sorter~\cite{defienne20} sends the two orthogonal eigenmodes of $\Pi_R-\Pi_h$ with opposite eigenvalues to separate ports. Both powers contain the same interference term in the two-wave model. Their difference is proportional to the envelope difference, with no need for cycle averaging.

For ground-state release through each of the eight barriers in SM Table~\ref{tab:robust-sm}, spectral quadrature predicts a positive power difference at $15.5$ lifetimes and a negative one at $16.4$. Both times precede the linewidth estimate of $18.13$. For $780$~nm light, refractive index $1.45$ and $a=10\,\mu{\rm m}$, the two propagation lengths are $12.23$ and $12.94$~mm. The calculated zeros lie within $0.068$ lifetimes of the individual crossings. Differential backgrounds must be kept below the smallest signal, $5.94\times10^{-9}$ of incident power (SM, Secs.~\ref{sec:numerics-sm} and \ref{sec:scope-controls}).

\head{Discussion}
Why ten lifetimes per unit action? For $g=\ee^{-2S_R+o(S_R)}$ and a nonzero inverse-cube tail with $\norm{\mathcal U_1}/(A_1t_1^{3/2})=\ee^{-2\eta S_R+o(S_R)}$, $\eta\ge0$, the envelopes cross at $X\sim(6+4\eta)S_R$ (SM, Sec.~\ref{sec:crossing-sm}). The common transfer factor enforces $\eta=1$. Low transmission alone leaves this exponent undetermined. Long-range forces~\cite{wigner1948,martorell2008}, additional thresholds, zero-energy resonances, interactions or a different opaque limit can invalidate it.

\head{Acknowledgement}
I thank Dr. Micha\l{} Wrochna for valuable discussions and suggestions
on the mathematical results of this work, and for his support throughout
their development.
Claude Fable~5.2 (Anthropic) and GPT-6.2 Astra (OpenAI) were used to construct and compile the Lean~4 code of the companion formalization~\cite{leanrepo} and math paper~\cite{mathpaper}.

\head{Data Availability}
\begin{samepage}
The Supplemental Material~\cite{SM} describes the numerical methods and reports the results. The mathematical proofs~\cite{mathpaper} and Lean~4 formalization~\cite{leanrepo} are publicly available.
\par\end{samepage}

\bibliography{references}

\begin{thebibliography}{66}%
\makeatletter
\providecommand \@ifxundefined [1]{%
 \@ifx{#1\undefined}
}%
\providecommand \@ifnum [1]{%
 \ifnum #1\expandafter \@firstoftwo
 \else \expandafter \@secondoftwo
 \fi
}%
\providecommand \@ifx [1]{%
 \ifx #1\expandafter \@firstoftwo
 \else \expandafter \@secondoftwo
 \fi
}%
\providecommand \natexlab [1]{#1}%
\providecommand \enquote  [1]{``#1''}%
\providecommand \bibnamefont  [1]{#1}%
\providecommand \bibfnamefont [1]{#1}%
\providecommand \citenamefont [1]{#1}%
\providecommand \href@noop [0]{\@secondoftwo}%
\providecommand \href [0]{\begingroup \@sanitize@url \@href}%
\providecommand \@href[1]{\@@startlink{#1}\@@href}%
\providecommand \@@href[1]{\endgroup#1\@@endlink}%
\providecommand \@sanitize@url [0]{\catcode `\\12\catcode `\$12\catcode
  `\&12\catcode `\#12\catcode `\^12\catcode `\_12\catcode `\%12\relax}%
\providecommand \@@startlink[1]{}%
\providecommand \@@endlink[0]{}%
\providecommand \url  [0]{\begingroup\@sanitize@url \@url }%
\providecommand \@url [1]{\endgroup\@href {#1}{\urlprefix }}%
\providecommand \urlprefix  [0]{URL }%
\providecommand \Eprint [0]{\href }%
\providecommand \doibase [0]{https://doi.org/}%
\providecommand \selectlanguage [0]{\@gobble}%
\providecommand \bibinfo  [0]{\@secondoftwo}%
\providecommand \bibfield  [0]{\@secondoftwo}%
\providecommand \translation [1]{[#1]}%
\providecommand \BibitemOpen [0]{}%
\providecommand \bibitemStop [0]{}%
\providecommand \bibitemNoStop [0]{.\EOS\space}%
\providecommand \EOS [0]{\spacefactor3000\relax}%
\providecommand \BibitemShut  [1]{\csname bibitem#1\endcsname}%
\let\auto@bib@innerbib\@empty
\bibitem [{\citenamefont {Andreassen}\ \emph {et~al.}(2016)\citenamefont
  {Andreassen}, \citenamefont {Farhi}, \citenamefont {Frost},\ and\
  \citenamefont {Schwartz}}]{direct16}%
  \BibitemOpen
  \bibfield  {author} {\bibinfo {author} {\bibfnamefont {A.}~\bibnamefont
  {Andreassen}}, \bibinfo {author} {\bibfnamefont {D.}~\bibnamefont {Farhi}},
  \bibinfo {author} {\bibfnamefont {W.}~\bibnamefont {Frost}},\ and\ \bibinfo
  {author} {\bibfnamefont {M.~D.}\ \bibnamefont {Schwartz}},\ }\bibfield
  {title} {\bibinfo {title} {Direct approach to quantum tunneling},\ }\href
  {https://doi.org/10.1103/PhysRevLett.117.231601} {\bibfield  {journal}
  {\bibinfo  {journal} {Phys. Rev. Lett.}\ }\textbf {\bibinfo {volume} {117}},\
  \bibinfo {pages} {231601} (\bibinfo {year} {2016})}\BibitemShut {NoStop}%
\bibitem [{\citenamefont {Garbrecht}\ and\ \citenamefont
  {Wagner}(2026)}]{garbrecht26}%
  \BibitemOpen
  \bibfield  {author} {\bibinfo {author} {\bibfnamefont {B.}~\bibnamefont
  {Garbrecht}}\ and\ \bibinfo {author} {\bibfnamefont {N.}~\bibnamefont
  {Wagner}},\ }\bibfield  {title} {\bibinfo {title} {Path integral analysis of
  {Schr{\"o}dinger}-type eigenvalue problems in the complex plane: Establishing
  the relation between instantons and resonant states},\ }\href
  {https://doi.org/10.1103/2hb4-58nz} {\bibfield  {journal} {\bibinfo
  {journal} {Phys. Rev. D}\ }\textbf {\bibinfo {volume} {114}},\ \bibinfo
  {pages} {085002} (\bibinfo {year} {2026})}\BibitemShut {NoStop}%
\bibitem [{\citenamefont {Fonda}\ \emph {et~al.}(1978)\citenamefont {Fonda},
  \citenamefont {Ghirardi},\ and\ \citenamefont {Rimini}}]{fonda1978}%
  \BibitemOpen
  \bibfield  {author} {\bibinfo {author} {\bibfnamefont {L.}~\bibnamefont
  {Fonda}}, \bibinfo {author} {\bibfnamefont {G.~C.}\ \bibnamefont
  {Ghirardi}},\ and\ \bibinfo {author} {\bibfnamefont {A.}~\bibnamefont
  {Rimini}},\ }\bibfield  {title} {\bibinfo {title} {Decay theory of unstable
  quantum systems},\ }\href {https://doi.org/10.1088/0034-4885/41/4/003}
  {\bibfield  {journal} {\bibinfo  {journal} {Rep. Prog. Phys.}\ }\textbf
  {\bibinfo {volume} {41}},\ \bibinfo {pages} {587} (\bibinfo {year}
  {1978})}\BibitemShut {NoStop}%
\bibitem [{\citenamefont {Garc{\'i}a-Calder{\'o}n}\ \emph
  {et~al.}(1995)\citenamefont {Garc{\'i}a-Calder{\'o}n}, \citenamefont
  {Mateos},\ and\ \citenamefont {Moshinsky}}]{gc95}%
  \BibitemOpen
  \bibfield  {author} {\bibinfo {author} {\bibfnamefont {G.}~\bibnamefont
  {Garc{\'i}a-Calder{\'o}n}}, \bibinfo {author} {\bibfnamefont {J.~L.}\
  \bibnamefont {Mateos}},\ and\ \bibinfo {author} {\bibfnamefont
  {M.}~\bibnamefont {Moshinsky}},\ }\bibfield  {title} {\bibinfo {title}
  {Resonant spectra and the time evolution of the survival and nonescape
  probabilities},\ }\href {https://doi.org/10.1103/PhysRevLett.74.337}
  {\bibfield  {journal} {\bibinfo  {journal} {Phys. Rev. Lett.}\ }\textbf
  {\bibinfo {volume} {74}},\ \bibinfo {pages} {337} (\bibinfo {year}
  {1995})}\BibitemShut {NoStop}%
\bibitem [{\citenamefont {Cavalcanti}(1998)}]{comment98}%
  \BibitemOpen
  \bibfield  {author} {\bibinfo {author} {\bibfnamefont {R.~M.}\ \bibnamefont
  {Cavalcanti}},\ }\bibfield  {title} {\bibinfo {title} {Comment on ``resonant
  spectra and the time evolution of the survival and nonescape
  probabilities''},\ }\href {https://doi.org/10.1103/PhysRevLett.80.4353}
  {\bibfield  {journal} {\bibinfo  {journal} {Phys. Rev. Lett.}\ }\textbf
  {\bibinfo {volume} {80}},\ \bibinfo {pages} {4353} (\bibinfo {year}
  {1998})}\BibitemShut {NoStop}%
\bibitem [{\citenamefont {Winter}(1961)}]{winter1961}%
  \BibitemOpen
  \bibfield  {author} {\bibinfo {author} {\bibfnamefont {R.~G.}\ \bibnamefont
  {Winter}},\ }\bibfield  {title} {\bibinfo {title} {Evolution of a
  quasi-stationary state},\ }\href {https://doi.org/10.1103/PhysRev.123.1503}
  {\bibfield  {journal} {\bibinfo  {journal} {Phys. Rev.}\ }\textbf {\bibinfo
  {volume} {123}},\ \bibinfo {pages} {1503} (\bibinfo {year}
  {1961})}\BibitemShut {NoStop}%
\bibitem [{\citenamefont {Dicus}\ \emph {et~al.}(2002)\citenamefont {Dicus},
  \citenamefont {Repko}, \citenamefont {Schwitters},\ and\ \citenamefont
  {Tinsley}}]{dicus02}%
  \BibitemOpen
  \bibfield  {author} {\bibinfo {author} {\bibfnamefont {D.~A.}\ \bibnamefont
  {Dicus}}, \bibinfo {author} {\bibfnamefont {W.~W.}\ \bibnamefont {Repko}},
  \bibinfo {author} {\bibfnamefont {R.~F.}\ \bibnamefont {Schwitters}},\ and\
  \bibinfo {author} {\bibfnamefont {T.~M.}\ \bibnamefont {Tinsley}},\
  }\bibfield  {title} {\bibinfo {title} {Time development of a quasistationary
  state},\ }\href {https://doi.org/10.1103/PhysRevA.65.032116} {\bibfield
  {journal} {\bibinfo  {journal} {Phys. Rev. A}\ }\textbf {\bibinfo {volume}
  {65}},\ \bibinfo {pages} {032116} (\bibinfo {year} {2002})}\BibitemShut
  {NoStop}%
\bibitem [{\citenamefont {del Campo}\ \emph {et~al.}(2006)\citenamefont {del
  Campo}, \citenamefont {Delgado}, \citenamefont {Garc{\'i}a-Calder{\'o}n},
  \citenamefont {Muga},\ and\ \citenamefont {Raizen}}]{delcampo2006}%
  \BibitemOpen
  \bibfield  {author} {\bibinfo {author} {\bibfnamefont {A.}~\bibnamefont {del
  Campo}}, \bibinfo {author} {\bibfnamefont {F.}~\bibnamefont {Delgado}},
  \bibinfo {author} {\bibfnamefont {G.}~\bibnamefont
  {Garc{\'i}a-Calder{\'o}n}}, \bibinfo {author} {\bibfnamefont {J.~G.}\
  \bibnamefont {Muga}},\ and\ \bibinfo {author} {\bibfnamefont {M.~G.}\
  \bibnamefont {Raizen}},\ }\bibfield  {title} {\bibinfo {title} {Decay by
  tunneling of bosonic and fermionic {Tonks-Girardeau} gases},\ }\href
  {https://doi.org/10.1103/PhysRevA.74.013605} {\bibfield  {journal} {\bibinfo
  {journal} {Phys. Rev. A}\ }\textbf {\bibinfo {volume} {74}},\ \bibinfo
  {pages} {013605} (\bibinfo {year} {2006})}\BibitemShut {NoStop}%
\bibitem [{\citenamefont {Cavalcanti}\ and\ \citenamefont
  {de~Carvalho}(1999)}]{cavalcanti1999}%
  \BibitemOpen
  \bibfield  {author} {\bibinfo {author} {\bibfnamefont {R.~M.}\ \bibnamefont
  {Cavalcanti}}\ and\ \bibinfo {author} {\bibfnamefont {C.~A.~A.}\ \bibnamefont
  {de~Carvalho}},\ }\bibfield  {title} {\bibinfo {title} {On the effectiveness
  of {Gamow}'s method for calculating decay rates},\ }\href
  {https://arxiv.org/abs/quant-ph/9711037} {\bibfield  {journal} {\bibinfo
  {journal} {Rev. Bras. Ens. F{\'i}s.}\ }\textbf {\bibinfo {volume} {21}},\
  \bibinfo {pages} {464} (\bibinfo {year} {1999})},\ \Eprint
  {https://arxiv.org/abs/quant-ph/9711037} {arXiv:quant-ph/9711037}
  \BibitemShut {NoStop}%
\bibitem [{\citenamefont {Krauss}\ and\ \citenamefont
  {Dent}(2008)}]{krauss2008}%
  \BibitemOpen
  \bibfield  {author} {\bibinfo {author} {\bibfnamefont {L.~M.}\ \bibnamefont
  {Krauss}}\ and\ \bibinfo {author} {\bibfnamefont {J.}~\bibnamefont {Dent}},\
  }\bibfield  {title} {\bibinfo {title} {Late time behavior of false vacuum
  decay: Possible implications for cosmology and metastable inflating states},\
  }\href {https://doi.org/10.1103/PhysRevLett.100.171301} {\bibfield  {journal}
  {\bibinfo  {journal} {Phys. Rev. Lett.}\ }\textbf {\bibinfo {volume} {100}},\
  \bibinfo {pages} {171301} (\bibinfo {year} {2008})}\BibitemShut {NoStop}%
\bibitem [{\citenamefont {Garc{\'i}a-Calder{\'o}n}\ \emph
  {et~al.}(2001)\citenamefont {Garc{\'i}a-Calder{\'o}n}, \citenamefont
  {Riquer},\ and\ \citenamefont {Romo}}]{garcia01}%
  \BibitemOpen
  \bibfield  {author} {\bibinfo {author} {\bibfnamefont {G.}~\bibnamefont
  {Garc{\'i}a-Calder{\'o}n}}, \bibinfo {author} {\bibfnamefont
  {V.}~\bibnamefont {Riquer}},\ and\ \bibinfo {author} {\bibfnamefont
  {R.}~\bibnamefont {Romo}},\ }\bibfield  {title} {\bibinfo {title} {Survival
  probability of a single resonance},\ }\href
  {https://doi.org/10.1088/0305-4470/34/19/313} {\bibfield  {journal} {\bibinfo
   {journal} {J. Phys. A: Math. Gen.}\ }\textbf {\bibinfo {volume} {34}},\
  \bibinfo {pages} {4155} (\bibinfo {year} {2001})}\BibitemShut {NoStop}%
\bibitem [{\citenamefont {Ram{\'i}rez~Jim{\'e}nez}\ and\ \citenamefont
  {Kelkar}(2019)}]{RamirezJimenez2019}%
  \BibitemOpen
  \bibfield  {author} {\bibinfo {author} {\bibfnamefont {D.~F.}\ \bibnamefont
  {Ram{\'i}rez~Jim{\'e}nez}}\ and\ \bibinfo {author} {\bibfnamefont {N.~G.}\
  \bibnamefont {Kelkar}},\ }\bibfield  {title} {\bibinfo {title} {Quantum decay
  law: critical times and the equivalence of approaches},\ }\href
  {https://doi.org/10.1088/1751-8121/aaf9f3} {\bibfield  {journal} {\bibinfo
  {journal} {J. Phys. A: Math. Theor.}\ }\textbf {\bibinfo {volume} {52}},\
  \bibinfo {pages} {055201} (\bibinfo {year} {2019})}\BibitemShut {NoStop}%
\bibitem [{\citenamefont {Wilkinson}\ \emph {et~al.}(1997)\citenamefont
  {Wilkinson}, \citenamefont {Bharucha}, \citenamefont {Fischer}, \citenamefont
  {Madison}, \citenamefont {Morrow}, \citenamefont {Niu}, \citenamefont
  {Sundaram},\ and\ \citenamefont {Raizen}}]{wilkinson1997}%
  \BibitemOpen
  \bibfield  {author} {\bibinfo {author} {\bibfnamefont {S.~R.}\ \bibnamefont
  {Wilkinson}}, \bibinfo {author} {\bibfnamefont {C.~F.}\ \bibnamefont
  {Bharucha}}, \bibinfo {author} {\bibfnamefont {M.~C.}\ \bibnamefont
  {Fischer}}, \bibinfo {author} {\bibfnamefont {K.~W.}\ \bibnamefont
  {Madison}}, \bibinfo {author} {\bibfnamefont {P.~R.}\ \bibnamefont {Morrow}},
  \bibinfo {author} {\bibfnamefont {Q.}~\bibnamefont {Niu}}, \bibinfo {author}
  {\bibfnamefont {B.}~\bibnamefont {Sundaram}},\ and\ \bibinfo {author}
  {\bibfnamefont {M.~G.}\ \bibnamefont {Raizen}},\ }\bibfield  {title}
  {\bibinfo {title} {Experimental evidence for non-exponential decay in quantum
  tunnelling},\ }\href {https://doi.org/10.1038/42418} {\bibfield  {journal}
  {\bibinfo  {journal} {Nature}\ }\textbf {\bibinfo {volume} {387}},\ \bibinfo
  {pages} {575} (\bibinfo {year} {1997})}\BibitemShut {NoStop}%
\bibitem [{\citenamefont {Rothe}\ \emph {et~al.}(2006)\citenamefont {Rothe},
  \citenamefont {Hintschich},\ and\ \citenamefont {Monkman}}]{rothe2006}%
  \BibitemOpen
  \bibfield  {author} {\bibinfo {author} {\bibfnamefont {C.}~\bibnamefont
  {Rothe}}, \bibinfo {author} {\bibfnamefont {S.~I.}\ \bibnamefont
  {Hintschich}},\ and\ \bibinfo {author} {\bibfnamefont {A.~P.}\ \bibnamefont
  {Monkman}},\ }\bibfield  {title} {\bibinfo {title} {Violation of the
  exponential-decay law at long times},\ }\href
  {https://doi.org/10.1103/PhysRevLett.96.163601} {\bibfield  {journal}
  {\bibinfo  {journal} {Phys. Rev. Lett.}\ }\textbf {\bibinfo {volume} {96}},\
  \bibinfo {pages} {163601} (\bibinfo {year} {2006})}\BibitemShut {NoStop}%
\bibitem [{\citenamefont {Giacosa}\ \emph
  {et~al.}(2026{\natexlab{a}})\citenamefont {Giacosa}, \citenamefont {Kolbus},
  \citenamefont {Kyziol}, \citenamefont {Plodowska}, \citenamefont
  {Piotrowska}, \citenamefont {Szary},\ and\ \citenamefont
  {Vereijken}}]{giacosa2026}%
  \BibitemOpen
  \bibfield  {author} {\bibinfo {author} {\bibfnamefont {F.}~\bibnamefont
  {Giacosa}}, \bibinfo {author} {\bibfnamefont {A.}~\bibnamefont {Kolbus}},
  \bibinfo {author} {\bibfnamefont {K.}~\bibnamefont {Kyziol}}, \bibinfo
  {author} {\bibfnamefont {M.}~\bibnamefont {Plodowska}}, \bibinfo {author}
  {\bibfnamefont {M.}~\bibnamefont {Piotrowska}}, \bibinfo {author}
  {\bibfnamefont {K.}~\bibnamefont {Szary}},\ and\ \bibinfo {author}
  {\bibfnamefont {A.}~\bibnamefont {Vereijken}},\ }\bibfield  {title} {\bibinfo
  {title} {Quantum late-time decay and channel dependence},\ }\href
  {https://doi.org/10.1103/6r7p-mjxb} {\bibfield  {journal} {\bibinfo
  {journal} {Phys. Rev. A}\ }\textbf {\bibinfo {volume} {114}},\ \bibinfo
  {pages} {012218} (\bibinfo {year} {2026}{\natexlab{a}})}\BibitemShut
  {NoStop}%
\bibitem [{\citenamefont {Crespi}\ \emph {et~al.}(2019)\citenamefont {Crespi},
  \citenamefont {Pepe}, \citenamefont {Facchi}, \citenamefont {Sciarrino},
  \citenamefont {Mataloni}, \citenamefont {Nakazato}, \citenamefont
  {Pascazio},\ and\ \citenamefont {Osellame}}]{crespi2019}%
  \BibitemOpen
  \bibfield  {author} {\bibinfo {author} {\bibfnamefont {A.}~\bibnamefont
  {Crespi}}, \bibinfo {author} {\bibfnamefont {F.~V.}\ \bibnamefont {Pepe}},
  \bibinfo {author} {\bibfnamefont {P.}~\bibnamefont {Facchi}}, \bibinfo
  {author} {\bibfnamefont {F.}~\bibnamefont {Sciarrino}}, \bibinfo {author}
  {\bibfnamefont {P.}~\bibnamefont {Mataloni}}, \bibinfo {author}
  {\bibfnamefont {H.}~\bibnamefont {Nakazato}}, \bibinfo {author}
  {\bibfnamefont {S.}~\bibnamefont {Pascazio}},\ and\ \bibinfo {author}
  {\bibfnamefont {R.}~\bibnamefont {Osellame}},\ }\bibfield  {title} {\bibinfo
  {title} {Experimental investigation of quantum decay at short, intermediate,
  and long times via integrated photonics},\ }\href
  {https://doi.org/10.1103/PhysRevLett.122.130401} {\bibfield  {journal}
  {\bibinfo  {journal} {Phys. Rev. Lett.}\ }\textbf {\bibinfo {volume} {122}},\
  \bibinfo {pages} {130401} (\bibinfo {year} {2019})}\BibitemShut {NoStop}%
\bibitem [{\citenamefont {Feng}(2026{\natexlab{a}})}]{mathpaper}%
  \BibitemOpen
  \bibfield  {author} {\bibinfo {author} {\bibfnamefont {T.}~\bibnamefont
  {Feng}},\ }\href {https://arxiv.org/abs/2612.17001v1} {\bibinfo {title}
  {Threshold amplitudes and twilight times for half-line tunnelling}} (\bibinfo
  {year} {2026}{\natexlab{a}}),\ \Eprint {https://arxiv.org/abs/2612.17001v1}
  {arXiv:2612.17001v1 [math-ph]} \BibitemShut {NoStop}%
\bibitem [{\citenamefont {Feng}(2026{\natexlab{b}})}]{leanrepo}%
  \BibitemOpen
  \bibfield  {author} {\bibinfo {author} {\bibfnamefont {T.}~\bibnamefont
  {Feng}},\ }\href {https://doi.org/10.5281/zenodo.25023249} {\bibinfo {title}
  {Threshold amplitudes and twilight times for half-line tunnelling: {Lean} 4
  formalization}} (\bibinfo {year} {2026}{\natexlab{b}}),\ \bibinfo {note}
  {{Zenodo} software release
  \href{https://github.com/Arendelle-ftl/twilight-moving-window-lean4/releases/tag/v1.0.0}{v1.0.0},
  \href{https://doi.org/10.5281/zenodo.25023249}{doi:10.5281/\allowbreak
  zenodo.25023249}}\BibitemShut {NoStop}%
\bibitem [{\citenamefont {Landau}\ and\ \citenamefont
  {Lifshitz}(1965)}]{landau}%
  \BibitemOpen
  \bibfield  {author} {\bibinfo {author} {\bibfnamefont {L.~D.}\ \bibnamefont
  {Landau}}\ and\ \bibinfo {author} {\bibfnamefont {E.~M.}\ \bibnamefont
  {Lifshitz}},\ }\href@noop {} {\emph {\bibinfo {title} {Quantum Mechanics:
  Non-Relativistic Theory}}},\ \bibinfo {edition} {2nd}\ ed.\ (\bibinfo
  {publisher} {Pergamon Press},\ \bibinfo {address} {Oxford},\ \bibinfo {year}
  {1965})\BibitemShut {NoStop}%
\bibitem [{\citenamefont {Landau}\ and\ \citenamefont
  {Lifshitz}(1971)}]{landaufields}%
  \BibitemOpen
  \bibfield  {author} {\bibinfo {author} {\bibfnamefont {L.~D.}\ \bibnamefont
  {Landau}}\ and\ \bibinfo {author} {\bibfnamefont {E.~M.}\ \bibnamefont
  {Lifshitz}},\ }\href@noop {} {\emph {\bibinfo {title} {The Classical Theory
  of Fields}}},\ \bibinfo {edition} {3rd}\ ed.\ (\bibinfo  {publisher}
  {Pergamon Press},\ \bibinfo {address} {Oxford},\ \bibinfo {year} {1971})\
  \bibinfo {note} {{Sec.}~53}\BibitemShut {NoStop}%
\bibitem [{SM()}]{SM}%
  \BibitemOpen
  \bibinfo {note} {{See the \hyperlink{smstart}{Supplemental Material}} for
  derivations, numerical tests of eight barrier profiles, experimental
  protocols, and a guide to the formal proofs. It includes
  {Refs.}~\cite{chiu1977,khalfin1958,garbrechtexc25,lin2026,vandijk99,pen25,pen26,serwane2011,zurn2012,garciaromo19,ramirez21,garbrechtshort25,kaiser25,linfull2026,garciaromo2016,giacosacheck26,corless1996,longhi06,vandijk19,JensenNenciu2006HalfLine,DinuJensenNenciu2011,NakamuraStefanovZworski2003,WolakSilvaKondejSlipko2026,andreassen2017,zurn13,potnis17,Olshanii1998,fattori08,krippendorf2026,tanizaki14,kaisertemp24,pen23,feldbrugge26,garciamendoza11}}\BibitemShut
  {NoStop}%
\bibitem [{\citenamefont {Feng}\ \emph {et~al.}(2025)\citenamefont {Feng},
  \citenamefont {Moes},\ and\ \citenamefont {Prokopec}}]{fmt2025}%
  \BibitemOpen
  \bibfield  {author} {\bibinfo {author} {\bibfnamefont {T.}~\bibnamefont
  {Feng}}, \bibinfo {author} {\bibfnamefont {J.}~\bibnamefont {Moes}},\ and\
  \bibinfo {author} {\bibfnamefont {T.}~\bibnamefont {Prokopec}},\ }\href
  {https://arxiv.org/abs/2512.14809v1} {\bibinfo {title} {Dawn and twilight
  time in quantum tunneling}} (\bibinfo {year} {2025}),\ \Eprint
  {https://arxiv.org/abs/2512.14809v1} {arXiv:2512.14809v1 [quant-ph]}
  \BibitemShut {NoStop}%
\bibitem [{\citenamefont {Janssen}\ \emph {et~al.}(2026)\citenamefont
  {Janssen}, \citenamefont {Kleban},\ and\ \citenamefont {Norton}}]{janssen26}%
  \BibitemOpen
  \bibfield  {author} {\bibinfo {author} {\bibfnamefont {O.}~\bibnamefont
  {Janssen}}, \bibinfo {author} {\bibfnamefont {M.}~\bibnamefont {Kleban}},\
  and\ \bibinfo {author} {\bibfnamefont {C.}~\bibnamefont {Norton}},\ }\href
  {https://arxiv.org/abs/2605.04139v2} {\bibinfo {title} {Tunneling from an
  oscillating state in quantum mechanics}},\ \bibinfo {howpublished} {preprint}
  (\bibinfo {year} {2026}),\ \Eprint {https://arxiv.org/abs/2605.04139v2}
  {arXiv:2605.04139v2 [quant-ph]} \BibitemShut {NoStop}%
\bibitem [{\citenamefont {del Campo}(2011)}]{delcampo2011}%
  \BibitemOpen
  \bibfield  {author} {\bibinfo {author} {\bibfnamefont {A.}~\bibnamefont {del
  Campo}},\ }\bibfield  {title} {\bibinfo {title} {Long-time behavior of
  many-particle quantum decay},\ }\href
  {https://doi.org/10.1103/PhysRevA.84.012113} {\bibfield  {journal} {\bibinfo
  {journal} {Phys. Rev. A}\ }\textbf {\bibinfo {volume} {84}},\ \bibinfo
  {pages} {012113} (\bibinfo {year} {2011})}\BibitemShut {NoStop}%
\bibitem [{\citenamefont {Landau}\ and\ \citenamefont
  {Lifshitz}(1969)}]{landaustat}%
  \BibitemOpen
  \bibfield  {author} {\bibinfo {author} {\bibfnamefont {L.~D.}\ \bibnamefont
  {Landau}}\ and\ \bibinfo {author} {\bibfnamefont {E.~M.}\ \bibnamefont
  {Lifshitz}},\ }\href@noop {} {\emph {\bibinfo {title} {Statistical
  Physics}}},\ \bibinfo {edition} {2nd}\ ed.\ (\bibinfo  {publisher} {Pergamon
  Press},\ \bibinfo {address} {Oxford},\ \bibinfo {year} {1969})\ \bibinfo
  {note} {{Sec.}~52}\BibitemShut {NoStop}%
\bibitem [{\citenamefont {Miyamoto}(2004)}]{miyamoto04}%
  \BibitemOpen
  \bibfield  {author} {\bibinfo {author} {\bibfnamefont {M.}~\bibnamefont
  {Miyamoto}},\ }\bibfield  {title} {\bibinfo {title} {Initial wave packets and
  the various power-law decreases of scattered wave packets at long times},\
  }\href {https://doi.org/10.1103/PhysRevA.69.042704} {\bibfield  {journal}
  {\bibinfo  {journal} {Phys. Rev. A}\ }\textbf {\bibinfo {volume} {69}},\
  \bibinfo {pages} {042704} (\bibinfo {year} {2004})}\BibitemShut {NoStop}%
\bibitem [{\citenamefont {N{\"o}th}(2023)}]{noth2023}%
  \BibitemOpen
  \bibfield  {author} {\bibinfo {author} {\bibfnamefont {M.}~\bibnamefont
  {N{\"o}th}},\ }\bibfield  {title} {\bibinfo {title} {Time evolution of a
  decaying quantum state: Evaluation and onset of nonexponential decay},\
  }\href {https://doi.org/10.1103/PhysRevC.107.L021602} {\bibfield  {journal}
  {\bibinfo  {journal} {Phys. Rev. C}\ }\textbf {\bibinfo {volume} {107}},\
  \bibinfo {pages} {L021602} (\bibinfo {year} {2023})}\BibitemShut {NoStop}%
\bibitem [{\citenamefont {Eid}\ \emph {et~al.}(2024)\citenamefont {Eid},
  \citenamefont {Hammond}, \citenamefont {Lavoine},\ and\ \citenamefont
  {Bourdel}}]{eid2024}%
  \BibitemOpen
  \bibfield  {author} {\bibinfo {author} {\bibfnamefont {R.}~\bibnamefont
  {Eid}}, \bibinfo {author} {\bibfnamefont {A.}~\bibnamefont {Hammond}},
  \bibinfo {author} {\bibfnamefont {L.}~\bibnamefont {Lavoine}},\ and\ \bibinfo
  {author} {\bibfnamefont {T.}~\bibnamefont {Bourdel}},\ }\bibfield  {title}
  {\bibinfo {title} {Ultracold-atom quantum tunneling through single and double
  optical barriers},\ }\href {https://doi.org/10.1103/PhysRevA.110.043316}
  {\bibfield  {journal} {\bibinfo  {journal} {Phys. Rev. A}\ }\textbf {\bibinfo
  {volume} {110}},\ \bibinfo {pages} {043316} (\bibinfo {year}
  {2024})}\BibitemShut {NoStop}%
\bibitem [{\citenamefont {Marte}\ and\ \citenamefont
  {Stenholm}(1997)}]{MarteStenholm1997}%
  \BibitemOpen
  \bibfield  {author} {\bibinfo {author} {\bibfnamefont {M.~A.~M.}\
  \bibnamefont {Marte}}\ and\ \bibinfo {author} {\bibfnamefont
  {S.}~\bibnamefont {Stenholm}},\ }\bibfield  {title} {\bibinfo {title}
  {Paraxial light and atom optics: The optical {Schr{\"o}dinger} equation and
  beyond},\ }\href {https://doi.org/10.1103/PhysRevA.56.2940} {\bibfield
  {journal} {\bibinfo  {journal} {Phys. Rev. A}\ }\textbf {\bibinfo {volume}
  {56}},\ \bibinfo {pages} {2940} (\bibinfo {year} {1997})}\BibitemShut
  {NoStop}%
\bibitem [{\citenamefont {Defienne}\ and\ \citenamefont
  {Faccio}(2020)}]{defienne20}%
  \BibitemOpen
  \bibfield  {author} {\bibinfo {author} {\bibfnamefont {H.}~\bibnamefont
  {Defienne}}\ and\ \bibinfo {author} {\bibfnamefont {D.}~\bibnamefont
  {Faccio}},\ }\bibfield  {title} {\bibinfo {title} {Arbitrary spatial mode
  sorting in a multimode fiber},\ }\href
  {https://doi.org/10.1103/PhysRevA.101.063830} {\bibfield  {journal} {\bibinfo
   {journal} {Phys. Rev. A}\ }\textbf {\bibinfo {volume} {101}},\ \bibinfo
  {pages} {063830} (\bibinfo {year} {2020})}\BibitemShut {NoStop}%
\bibitem [{\citenamefont {Wigner}(1948)}]{wigner1948}%
  \BibitemOpen
  \bibfield  {author} {\bibinfo {author} {\bibfnamefont {E.~P.}\ \bibnamefont
  {Wigner}},\ }\bibfield  {title} {\bibinfo {title} {On the behavior of cross
  sections near thresholds},\ }\href {https://doi.org/10.1103/PhysRev.73.1002}
  {\bibfield  {journal} {\bibinfo  {journal} {Phys. Rev.}\ }\textbf {\bibinfo
  {volume} {73}},\ \bibinfo {pages} {1002} (\bibinfo {year}
  {1948})}\BibitemShut {NoStop}%
\bibitem [{\citenamefont {Martorell}\ \emph {et~al.}(2008)\citenamefont
  {Martorell}, \citenamefont {Muga},\ and\ \citenamefont
  {Sprung}}]{martorell2008}%
  \BibitemOpen
  \bibfield  {author} {\bibinfo {author} {\bibfnamefont {J.}~\bibnamefont
  {Martorell}}, \bibinfo {author} {\bibfnamefont {J.~G.}\ \bibnamefont
  {Muga}},\ and\ \bibinfo {author} {\bibfnamefont {D.~W.~L.}\ \bibnamefont
  {Sprung}},\ }\bibfield  {title} {\bibinfo {title} {Long-time deviations from
  exponential decay for inverse-square potentials},\ }\href
  {https://doi.org/10.1103/PhysRevA.77.042719} {\bibfield  {journal} {\bibinfo
  {journal} {Phys. Rev. A}\ }\textbf {\bibinfo {volume} {77}},\ \bibinfo
  {pages} {042719} (\bibinfo {year} {2008})}\BibitemShut {NoStop}%
\bibitem [{\citenamefont {Chiu}\ \emph {et~al.}(1977)\citenamefont {Chiu},
  \citenamefont {Sudarshan},\ and\ \citenamefont {Misra}}]{chiu1977}%
  \BibitemOpen
  \bibfield  {author} {\bibinfo {author} {\bibfnamefont {C.~B.}\ \bibnamefont
  {Chiu}}, \bibinfo {author} {\bibfnamefont {E.~C.~G.}\ \bibnamefont
  {Sudarshan}},\ and\ \bibinfo {author} {\bibfnamefont {B.}~\bibnamefont
  {Misra}},\ }\bibfield  {title} {\bibinfo {title} {Time evolution of unstable
  quantum states and a resolution of {Zeno's} paradox},\ }\href
  {https://doi.org/10.1103/PhysRevD.16.520} {\bibfield  {journal} {\bibinfo
  {journal} {Phys. Rev. D}\ }\textbf {\bibinfo {volume} {16}},\ \bibinfo
  {pages} {520} (\bibinfo {year} {1977})}\BibitemShut {NoStop}%
\bibitem [{\citenamefont {Khalfin}(1958)}]{khalfin1958}%
  \BibitemOpen
  \bibfield  {author} {\bibinfo {author} {\bibfnamefont {L.~A.}\ \bibnamefont
  {Khalfin}},\ }\bibfield  {title} {\bibinfo {title} {Contribution to the decay
  theory of a quasi-stationary state},\ }\href@noop {} {\bibfield  {journal}
  {\bibinfo  {journal} {Sov. Phys. JETP}\ }\textbf {\bibinfo {volume} {6}},\
  \bibinfo {pages} {1053} (\bibinfo {year} {1958})},\ \bibinfo {note} {[Zh.
  Eksp. Teor. Fiz. \textbf{33}, 1371 (1957)]}\BibitemShut {NoStop}%
\bibitem [{\citenamefont {Garbrecht}\ and\ \citenamefont
  {Wagner}(2025{\natexlab{a}})}]{garbrechtexc25}%
  \BibitemOpen
  \bibfield  {author} {\bibinfo {author} {\bibfnamefont {B.}~\bibnamefont
  {Garbrecht}}\ and\ \bibinfo {author} {\bibfnamefont {N.}~\bibnamefont
  {Wagner}},\ }\bibfield  {title} {\bibinfo {title} {False vacuum decay of
  excited states in finite-time instanton calculus},\ }\href
  {https://doi.org/10.1007/JHEP05(2025)076} {\bibfield  {journal} {\bibinfo
  {journal} {J. High Energy Phys.}\ }\textbf {\bibinfo {volume} {05}}\bibinfo
  {number} { (2025)},\ \bibinfo {pages} {076}}\BibitemShut {NoStop}%
\bibitem [{\citenamefont {Lin}\ \emph {et~al.}(2026{\natexlab{a}})\citenamefont
  {Lin}, \citenamefont {Scheihing-Hitschfeld},\ and\ \citenamefont
  {Steingasser}}]{lin2026}%
  \BibitemOpen
\bibfield  {number} {  }\bibfield  {author} {\bibinfo {author} {\bibfnamefont
  {J.}~\bibnamefont {Lin}}, \bibinfo {author} {\bibfnamefont {B.}~\bibnamefont
  {Scheihing-Hitschfeld}},\ and\ \bibinfo {author} {\bibfnamefont
  {T.}~\bibnamefont {Steingasser}},\ }\bibfield  {title} {\bibinfo {title}
  {Path-integral predictions for preasymptotic quantum tunneling},\ }\href
  {https://doi.org/10.1103/vlvy-3xgq} {\bibfield  {journal} {\bibinfo
  {journal} {Phys. Rev. D}\ }\textbf {\bibinfo {volume} {114}},\ \bibinfo
  {pages} {L011903} (\bibinfo {year} {2026}{\natexlab{a}})}\BibitemShut
  {NoStop}%
\bibitem [{\citenamefont {van Dijk}\ and\ \citenamefont
  {Nogami}(1999)}]{vandijk99}%
  \BibitemOpen
  \bibfield  {author} {\bibinfo {author} {\bibfnamefont {W.}~\bibnamefont {van
  Dijk}}\ and\ \bibinfo {author} {\bibfnamefont {Y.}~\bibnamefont {Nogami}},\
  }\bibfield  {title} {\bibinfo {title} {Novel expression for the wave function
  of a decaying quantum system},\ }\href
  {https://doi.org/10.1103/PhysRevLett.83.2867} {\bibfield  {journal} {\bibinfo
   {journal} {Phys. Rev. Lett.}\ }\textbf {\bibinfo {volume} {83}},\ \bibinfo
  {pages} {2867} (\bibinfo {year} {1999})}\BibitemShut {NoStop}%
\bibitem [{\citenamefont {Feldbrugge}\ \emph {et~al.}(2025)\citenamefont
  {Feldbrugge}, \citenamefont {Jow},\ and\ \citenamefont {Pen}}]{pen25}%
  \BibitemOpen
  \bibfield  {author} {\bibinfo {author} {\bibfnamefont {J.}~\bibnamefont
  {Feldbrugge}}, \bibinfo {author} {\bibfnamefont {D.~L.}\ \bibnamefont
  {Jow}},\ and\ \bibinfo {author} {\bibfnamefont {U.-L.}\ \bibnamefont {Pen}},\
  }\bibfield  {title} {\bibinfo {title} {Complex classical paths in quantum
  reflections and tunneling},\ }\href
  {https://doi.org/10.1103/PhysRevD.111.085027} {\bibfield  {journal} {\bibinfo
   {journal} {Phys. Rev. D}\ }\textbf {\bibinfo {volume} {111}},\ \bibinfo
  {pages} {085027} (\bibinfo {year} {2025})}\BibitemShut {NoStop}%
\bibitem [{\citenamefont {Feldbrugge}\ and\ \citenamefont {Pen}(2026)}]{pen26}%
  \BibitemOpen
  \bibfield  {author} {\bibinfo {author} {\bibfnamefont {J.}~\bibnamefont
  {Feldbrugge}}\ and\ \bibinfo {author} {\bibfnamefont {U.-L.}\ \bibnamefont
  {Pen}},\ }\bibfield  {title} {\bibinfo {title} {The real-time {Feynman} path
  integral for step potentials},\ }\href
  {https://doi.org/10.1016/j.aop.2026.170490} {\bibfield  {journal} {\bibinfo
  {journal} {Ann. Phys. (N.Y.)}\ }\textbf {\bibinfo {volume} {490}},\ \bibinfo
  {pages} {170490} (\bibinfo {year} {2026})}\BibitemShut {NoStop}%
\bibitem [{\citenamefont {Serwane}\ \emph {et~al.}(2011)\citenamefont
  {Serwane}, \citenamefont {Z{\"u}rn}, \citenamefont {Lompe}, \citenamefont
  {Ottenstein}, \citenamefont {Wenz},\ and\ \citenamefont
  {Jochim}}]{serwane2011}%
  \BibitemOpen
  \bibfield  {author} {\bibinfo {author} {\bibfnamefont {F.}~\bibnamefont
  {Serwane}}, \bibinfo {author} {\bibfnamefont {G.}~\bibnamefont {Z{\"u}rn}},
  \bibinfo {author} {\bibfnamefont {T.}~\bibnamefont {Lompe}}, \bibinfo
  {author} {\bibfnamefont {T.~B.}\ \bibnamefont {Ottenstein}}, \bibinfo
  {author} {\bibfnamefont {A.~N.}\ \bibnamefont {Wenz}},\ and\ \bibinfo
  {author} {\bibfnamefont {S.}~\bibnamefont {Jochim}},\ }\bibfield  {title}
  {\bibinfo {title} {Deterministic preparation of a tunable few-fermion
  system},\ }\href {https://doi.org/10.1126/science.1201351} {\bibfield
  {journal} {\bibinfo  {journal} {Science}\ }\textbf {\bibinfo {volume}
  {332}},\ \bibinfo {pages} {336} (\bibinfo {year} {2011})}\BibitemShut
  {NoStop}%
\bibitem [{\citenamefont {Z{\"u}rn}\ \emph {et~al.}(2012)\citenamefont
  {Z{\"u}rn}, \citenamefont {Serwane}, \citenamefont {Lompe}, \citenamefont
  {Wenz}, \citenamefont {Ries}, \citenamefont {Bohn},\ and\ \citenamefont
  {Jochim}}]{zurn2012}%
  \BibitemOpen
  \bibfield  {author} {\bibinfo {author} {\bibfnamefont {G.}~\bibnamefont
  {Z{\"u}rn}}, \bibinfo {author} {\bibfnamefont {F.}~\bibnamefont {Serwane}},
  \bibinfo {author} {\bibfnamefont {T.}~\bibnamefont {Lompe}}, \bibinfo
  {author} {\bibfnamefont {A.~N.}\ \bibnamefont {Wenz}}, \bibinfo {author}
  {\bibfnamefont {M.~G.}\ \bibnamefont {Ries}}, \bibinfo {author}
  {\bibfnamefont {J.~E.}\ \bibnamefont {Bohn}},\ and\ \bibinfo {author}
  {\bibfnamefont {S.}~\bibnamefont {Jochim}},\ }\bibfield  {title} {\bibinfo
  {title} {Fermionization of two distinguishable fermions},\ }\href
  {https://doi.org/10.1103/PhysRevLett.108.075303} {\bibfield  {journal}
  {\bibinfo  {journal} {Phys. Rev. Lett.}\ }\textbf {\bibinfo {volume} {108}},\
  \bibinfo {pages} {075303} (\bibinfo {year} {2012})}\BibitemShut {NoStop}%
\bibitem [{\citenamefont {Garc{\'i}a-Calder{\'o}n}\ and\ \citenamefont
  {Romo}(2019)}]{garciaromo19}%
  \BibitemOpen
  \bibfield  {author} {\bibinfo {author} {\bibfnamefont {G.}~\bibnamefont
  {Garc{\'i}a-Calder{\'o}n}}\ and\ \bibinfo {author} {\bibfnamefont
  {R.}~\bibnamefont {Romo}},\ }\bibfield  {title} {\bibinfo {title}
  {Interference in the time domain of a decaying particle with itself as the
  physical mechanism for the exponential-nonexponential transition in quantum
  decay},\ }\href {https://doi.org/10.1103/PhysRevA.100.032121} {\bibfield
  {journal} {\bibinfo  {journal} {Phys. Rev. A}\ }\textbf {\bibinfo {volume}
  {100}},\ \bibinfo {pages} {032121} (\bibinfo {year} {2019})}\BibitemShut
  {NoStop}%
\bibitem [{\citenamefont {Ram{\'i}rez~Jim{\'e}nez}\ and\ \citenamefont
  {Kelkar}(2021)}]{ramirez21}%
  \BibitemOpen
  \bibfield  {author} {\bibinfo {author} {\bibfnamefont {D.~F.}\ \bibnamefont
  {Ram{\'i}rez~Jim{\'e}nez}}\ and\ \bibinfo {author} {\bibfnamefont {N.~G.}\
  \bibnamefont {Kelkar}},\ }\bibfield  {title} {\bibinfo {title} {Formal
  aspects of quantum decay},\ }\href
  {https://doi.org/10.1103/PhysRevA.104.022214} {\bibfield  {journal} {\bibinfo
   {journal} {Phys. Rev. A}\ }\textbf {\bibinfo {volume} {104}},\ \bibinfo
  {pages} {022214} (\bibinfo {year} {2021})}\BibitemShut {NoStop}%
\bibitem [{\citenamefont {Garbrecht}\ and\ \citenamefont
  {Wagner}(2025{\natexlab{b}})}]{garbrechtshort25}%
  \BibitemOpen
  \bibfield  {author} {\bibinfo {author} {\bibfnamefont {B.}~\bibnamefont
  {Garbrecht}}\ and\ \bibinfo {author} {\bibfnamefont {N.}~\bibnamefont
  {Wagner}},\ }\href {https://arxiv.org/abs/2512.04907} {\bibinfo {title}
  {Instantons meet resonances: Unifying two seemingly distinct approaches to
  quantum tunneling}} (\bibinfo {year} {2025}{\natexlab{b}}),\ \Eprint
  {https://arxiv.org/abs/2512.04907} {arXiv:2512.04907 [hep-th]} \BibitemShut
  {NoStop}%
\bibitem [{\citenamefont {Steingasser}\ and\ \citenamefont
  {Kaiser}(2025)}]{kaiser25}%
  \BibitemOpen
  \bibfield  {author} {\bibinfo {author} {\bibfnamefont {T.}~\bibnamefont
  {Steingasser}}\ and\ \bibinfo {author} {\bibfnamefont {D.~I.}\ \bibnamefont
  {Kaiser}},\ }\bibfield  {title} {\bibinfo {title} {Toward quantum tunneling
  from excited states: Recovering imaginary-time instantons from a real-time
  analysis},\ }\href {https://doi.org/10.1103/PhysRevD.111.096009} {\bibfield
  {journal} {\bibinfo  {journal} {Phys. Rev. D}\ }\textbf {\bibinfo {volume}
  {111}},\ \bibinfo {pages} {096009} (\bibinfo {year} {2025})}\BibitemShut
  {NoStop}%
\bibitem [{\citenamefont {Lin}\ \emph {et~al.}(2026{\natexlab{b}})\citenamefont
  {Lin}, \citenamefont {Scheihing-Hitschfeld},\ and\ \citenamefont
  {Steingasser}}]{linfull2026}%
  \BibitemOpen
  \bibfield  {author} {\bibinfo {author} {\bibfnamefont {J.}~\bibnamefont
  {Lin}}, \bibinfo {author} {\bibfnamefont {B.}~\bibnamefont
  {Scheihing-Hitschfeld}},\ and\ \bibinfo {author} {\bibfnamefont
  {T.}~\bibnamefont {Steingasser}},\ }\href {https://doi.org/10.1103/l4wc-6383}
  {\bibinfo {title} {Quantum tunneling from excited states in the steadyon
  picture}},\ \bibinfo {howpublished} {Phys. Rev. D, accepted} (\bibinfo {year}
  {2026}{\natexlab{b}}),\ \Eprint {https://arxiv.org/abs/2511.08670}
  {arXiv:2511.08670 [hep-th]} \BibitemShut {NoStop}%
\bibitem [{\citenamefont {Garc{\'i}a-Calder{\'o}n}\ and\ \citenamefont
  {Romo}(2016)}]{garciaromo2016}%
  \BibitemOpen
  \bibfield  {author} {\bibinfo {author} {\bibfnamefont {G.}~\bibnamefont
  {Garc{\'i}a-Calder{\'o}n}}\ and\ \bibinfo {author} {\bibfnamefont
  {R.}~\bibnamefont {Romo}},\ }\bibfield  {title} {\bibinfo {title}
  {Nonexponential tunneling decay of a single ultracold atom},\ }\href
  {https://doi.org/10.1103/PhysRevA.93.022118} {\bibfield  {journal} {\bibinfo
  {journal} {Phys. Rev. A}\ }\textbf {\bibinfo {volume} {93}},\ \bibinfo
  {pages} {022118} (\bibinfo {year} {2016})}\BibitemShut {NoStop}%
\bibitem [{\citenamefont {Giacosa}\ \emph
  {et~al.}(2026{\natexlab{b}})\citenamefont {Giacosa}, \citenamefont {Kolbus},
  \citenamefont {Kyziol}, \citenamefont {Plodowska}, \citenamefont
  {Piotrowska}, \citenamefont {Szary},\ and\ \citenamefont
  {Vereijken}}]{giacosacheck26}%
  \BibitemOpen
  \bibfield  {author} {\bibinfo {author} {\bibfnamefont {F.}~\bibnamefont
  {Giacosa}}, \bibinfo {author} {\bibfnamefont {A.}~\bibnamefont {Kolbus}},
  \bibinfo {author} {\bibfnamefont {K.}~\bibnamefont {Kyziol}}, \bibinfo
  {author} {\bibfnamefont {M.}~\bibnamefont {Plodowska}}, \bibinfo {author}
  {\bibfnamefont {M.}~\bibnamefont {Piotrowska}}, \bibinfo {author}
  {\bibfnamefont {K.}~\bibnamefont {Szary}},\ and\ \bibinfo {author}
  {\bibfnamefont {A.}~\bibnamefont {Vereijken}},\ }\href
  {https://arxiv.org/abs/2610.00603} {\bibinfo {title} {Late-time power laws in
  fluorescence decays: Quantum decay or alternative mechanisms?}} (\bibinfo
  {year} {2026}{\natexlab{b}}),\ \Eprint {https://arxiv.org/abs/2610.00603}
  {arXiv:2610.00603 [quant-ph]} \BibitemShut {NoStop}%
\bibitem [{\citenamefont {Corless}\ \emph {et~al.}(1996)\citenamefont
  {Corless}, \citenamefont {Gonnet}, \citenamefont {Hare}, \citenamefont
  {Jeffrey},\ and\ \citenamefont {Knuth}}]{corless1996}%
  \BibitemOpen
  \bibfield  {author} {\bibinfo {author} {\bibfnamefont {R.~M.}\ \bibnamefont
  {Corless}}, \bibinfo {author} {\bibfnamefont {G.~H.}\ \bibnamefont {Gonnet}},
  \bibinfo {author} {\bibfnamefont {D.~E.~G.}\ \bibnamefont {Hare}}, \bibinfo
  {author} {\bibfnamefont {D.~J.}\ \bibnamefont {Jeffrey}},\ and\ \bibinfo
  {author} {\bibfnamefont {D.~E.}\ \bibnamefont {Knuth}},\ }\bibfield  {title}
  {\bibinfo {title} {On the {Lambert W} function},\ }\href
  {https://doi.org/10.1007/BF02124750} {\bibfield  {journal} {\bibinfo
  {journal} {Adv. Comput. Math.}\ }\textbf {\bibinfo {volume} {5}},\ \bibinfo
  {pages} {329} (\bibinfo {year} {1996})}\BibitemShut {NoStop}%
\bibitem [{\citenamefont {Longhi}(2006)}]{longhi06}%
  \BibitemOpen
  \bibfield  {author} {\bibinfo {author} {\bibfnamefont {S.}~\bibnamefont
  {Longhi}},\ }\bibfield  {title} {\bibinfo {title} {Nonexponential decay via
  tunneling in tight-binding lattices and the optical {Zeno} effect},\ }\href
  {https://doi.org/10.1103/PhysRevLett.97.110402} {\bibfield  {journal}
  {\bibinfo  {journal} {Phys. Rev. Lett.}\ }\textbf {\bibinfo {volume} {97}},\
  \bibinfo {pages} {110402} (\bibinfo {year} {2006})}\BibitemShut {NoStop}%
\bibitem [{\citenamefont {van Dijk}\ and\ \citenamefont
  {Toyama}(2019)}]{vandijk19}%
  \BibitemOpen
  \bibfield  {author} {\bibinfo {author} {\bibfnamefont {W.}~\bibnamefont {van
  Dijk}}\ and\ \bibinfo {author} {\bibfnamefont {F.~M.}\ \bibnamefont
  {Toyama}},\ }\bibfield  {title} {\bibinfo {title} {Decay of a quasistable
  quantum system and quantum backflow},\ }\href
  {https://doi.org/10.1103/PhysRevA.100.052101} {\bibfield  {journal} {\bibinfo
   {journal} {Phys. Rev. A}\ }\textbf {\bibinfo {volume} {100}},\ \bibinfo
  {pages} {052101} (\bibinfo {year} {2019})}\BibitemShut {NoStop}%
\bibitem [{\citenamefont {Jensen}\ and\ \citenamefont
  {Nenciu}(2006)}]{JensenNenciu2006HalfLine}%
  \BibitemOpen
  \bibfield  {author} {\bibinfo {author} {\bibfnamefont {A.}~\bibnamefont
  {Jensen}}\ and\ \bibinfo {author} {\bibfnamefont {G.}~\bibnamefont
  {Nenciu}},\ }\bibfield  {title} {\bibinfo {title} {{Schr{\"o}dinger}
  operators on the half line: Resolvent expansions and the {Fermi} golden rule
  at thresholds},\ }\href {https://doi.org/10.1007/BF02829696} {\bibfield
  {journal} {\bibinfo  {journal} {Proc. Indian Acad. Sci. (Math. Sci.)}\
  }\textbf {\bibinfo {volume} {116}},\ \bibinfo {pages} {375} (\bibinfo {year}
  {2006})}\BibitemShut {NoStop}%
\bibitem [{\citenamefont {Dinu}\ \emph {et~al.}(2011)\citenamefont {Dinu},
  \citenamefont {Jensen},\ and\ \citenamefont {Nenciu}}]{DinuJensenNenciu2011}%
  \BibitemOpen
  \bibfield  {author} {\bibinfo {author} {\bibfnamefont {V.}~\bibnamefont
  {Dinu}}, \bibinfo {author} {\bibfnamefont {A.}~\bibnamefont {Jensen}},\ and\
  \bibinfo {author} {\bibfnamefont {G.}~\bibnamefont {Nenciu}},\ }\bibfield
  {title} {\bibinfo {title} {Perturbation of near threshold eigenvalues:
  Crossover from exponential to non-exponential decay laws},\ }\href
  {https://doi.org/10.1142/S0129055X11004230} {\bibfield  {journal} {\bibinfo
  {journal} {Rev. Math. Phys.}\ }\textbf {\bibinfo {volume} {23}},\ \bibinfo
  {pages} {83} (\bibinfo {year} {2011})}\BibitemShut {NoStop}%
\bibitem [{\citenamefont {Nakamura}\ \emph {et~al.}(2003)\citenamefont
  {Nakamura}, \citenamefont {Stefanov},\ and\ \citenamefont
  {Zworski}}]{NakamuraStefanovZworski2003}%
  \BibitemOpen
  \bibfield  {author} {\bibinfo {author} {\bibfnamefont {S.}~\bibnamefont
  {Nakamura}}, \bibinfo {author} {\bibfnamefont {P.}~\bibnamefont {Stefanov}},\
  and\ \bibinfo {author} {\bibfnamefont {M.}~\bibnamefont {Zworski}},\
  }\bibfield  {title} {\bibinfo {title} {Resonance expansions of propagators in
  the presence of potential barriers},\ }\href
  {https://doi.org/10.1016/S0022-1236(02)00112-X} {\bibfield  {journal}
  {\bibinfo  {journal} {J. Funct. Anal.}\ }\textbf {\bibinfo {volume} {205}},\
  \bibinfo {pages} {180} (\bibinfo {year} {2003})}\BibitemShut {NoStop}%
\bibitem [{\citenamefont {Wolak}\ \emph {et~al.}(2026)\citenamefont {Wolak},
  \citenamefont {Silva}, \citenamefont {Kondej},\ and\ \citenamefont
  {{\'S}lipko}}]{WolakSilvaKondejSlipko2026}%
  \BibitemOpen
  \bibfield  {author} {\bibinfo {author} {\bibfnamefont {W.}~\bibnamefont
  {Wolak}}, \bibinfo {author} {\bibfnamefont {J.~G.~M.}\ \bibnamefont {Silva}},
  \bibinfo {author} {\bibfnamefont {S.}~\bibnamefont {Kondej}},\ and\ \bibinfo
  {author} {\bibfnamefont {K.}~\bibnamefont {{\'S}lipko}},\ }\bibfield  {title}
  {\bibinfo {title} {Survival probability in waveguides with delta barriers: A
  study of tunneling and resonances},\ }\href
  {https://doi.org/10.3390/sym18091436} {\bibfield  {journal} {\bibinfo
  {journal} {Symmetry}\ }\textbf {\bibinfo {volume} {18}},\ \bibinfo {pages}
  {1436} (\bibinfo {year} {2026})}\BibitemShut {NoStop}%
\bibitem [{\citenamefont {Andreassen}\ \emph {et~al.}(2017)\citenamefont
  {Andreassen}, \citenamefont {Farhi}, \citenamefont {Frost},\ and\
  \citenamefont {Schwartz}}]{andreassen2017}%
  \BibitemOpen
  \bibfield  {author} {\bibinfo {author} {\bibfnamefont {A.}~\bibnamefont
  {Andreassen}}, \bibinfo {author} {\bibfnamefont {D.}~\bibnamefont {Farhi}},
  \bibinfo {author} {\bibfnamefont {W.}~\bibnamefont {Frost}},\ and\ \bibinfo
  {author} {\bibfnamefont {M.~D.}\ \bibnamefont {Schwartz}},\ }\bibfield
  {title} {\bibinfo {title} {Precision decay rate calculations in quantum field
  theory},\ }\href {https://doi.org/10.1103/PhysRevD.95.085011} {\bibfield
  {journal} {\bibinfo  {journal} {Phys. Rev. D}\ }\textbf {\bibinfo {volume}
  {95}},\ \bibinfo {pages} {085011} (\bibinfo {year} {2017})}\BibitemShut
  {NoStop}%
\bibitem [{\citenamefont {Z{\"u}rn}\ \emph {et~al.}(2013)\citenamefont
  {Z{\"u}rn}, \citenamefont {Wenz}, \citenamefont {Murmann}, \citenamefont
  {Bergschneider}, \citenamefont {Lompe},\ and\ \citenamefont
  {Jochim}}]{zurn13}%
  \BibitemOpen
  \bibfield  {author} {\bibinfo {author} {\bibfnamefont {G.}~\bibnamefont
  {Z{\"u}rn}}, \bibinfo {author} {\bibfnamefont {A.~N.}\ \bibnamefont {Wenz}},
  \bibinfo {author} {\bibfnamefont {S.}~\bibnamefont {Murmann}}, \bibinfo
  {author} {\bibfnamefont {A.}~\bibnamefont {Bergschneider}}, \bibinfo {author}
  {\bibfnamefont {T.}~\bibnamefont {Lompe}},\ and\ \bibinfo {author}
  {\bibfnamefont {S.}~\bibnamefont {Jochim}},\ }\bibfield  {title} {\bibinfo
  {title} {Pairing in few-fermion systems with attractive interactions},\
  }\href {https://doi.org/10.1103/PhysRevLett.111.175302} {\bibfield  {journal}
  {\bibinfo  {journal} {Phys. Rev. Lett.}\ }\textbf {\bibinfo {volume} {111}},\
  \bibinfo {pages} {175302} (\bibinfo {year} {2013})}\BibitemShut {NoStop}%
\bibitem [{\citenamefont {Potnis}\ \emph {et~al.}(2017)\citenamefont {Potnis},
  \citenamefont {Ramos}, \citenamefont {Maeda}, \citenamefont {Carr},\ and\
  \citenamefont {Steinberg}}]{potnis17}%
  \BibitemOpen
  \bibfield  {author} {\bibinfo {author} {\bibfnamefont {S.}~\bibnamefont
  {Potnis}}, \bibinfo {author} {\bibfnamefont {R.}~\bibnamefont {Ramos}},
  \bibinfo {author} {\bibfnamefont {K.}~\bibnamefont {Maeda}}, \bibinfo
  {author} {\bibfnamefont {L.~D.}\ \bibnamefont {Carr}},\ and\ \bibinfo
  {author} {\bibfnamefont {A.~M.}\ \bibnamefont {Steinberg}},\ }\bibfield
  {title} {\bibinfo {title} {Interaction-assisted quantum tunneling of a
  {Bose-Einstein} condensate out of a single trapping well},\ }\href
  {https://doi.org/10.1103/PhysRevLett.118.060402} {\bibfield  {journal}
  {\bibinfo  {journal} {Phys. Rev. Lett.}\ }\textbf {\bibinfo {volume} {118}},\
  \bibinfo {pages} {060402} (\bibinfo {year} {2017})}\BibitemShut {NoStop}%
\bibitem [{\citenamefont {Olshanii}(1998)}]{Olshanii1998}%
  \BibitemOpen
  \bibfield  {author} {\bibinfo {author} {\bibfnamefont {M.}~\bibnamefont
  {Olshanii}},\ }\bibfield  {title} {\bibinfo {title} {Atomic scattering in the
  presence of an external confinement and a gas of impenetrable bosons},\
  }\href {https://doi.org/10.1103/PhysRevLett.81.938} {\bibfield  {journal}
  {\bibinfo  {journal} {Phys. Rev. Lett.}\ }\textbf {\bibinfo {volume} {81}},\
  \bibinfo {pages} {938} (\bibinfo {year} {1998})}\BibitemShut {NoStop}%
\bibitem [{\citenamefont {Fattori}\ \emph {et~al.}(2008)\citenamefont
  {Fattori}, \citenamefont {Roati}, \citenamefont {Deissler}, \citenamefont
  {D'Errico}, \citenamefont {Zaccanti}, \citenamefont {Jona-Lasinio},
  \citenamefont {Santos}, \citenamefont {Inguscio},\ and\ \citenamefont
  {Modugno}}]{fattori08}%
  \BibitemOpen
  \bibfield  {author} {\bibinfo {author} {\bibfnamefont {M.}~\bibnamefont
  {Fattori}}, \bibinfo {author} {\bibfnamefont {G.}~\bibnamefont {Roati}},
  \bibinfo {author} {\bibfnamefont {B.}~\bibnamefont {Deissler}}, \bibinfo
  {author} {\bibfnamefont {C.}~\bibnamefont {D'Errico}}, \bibinfo {author}
  {\bibfnamefont {M.}~\bibnamefont {Zaccanti}}, \bibinfo {author}
  {\bibfnamefont {M.}~\bibnamefont {Jona-Lasinio}}, \bibinfo {author}
  {\bibfnamefont {L.}~\bibnamefont {Santos}}, \bibinfo {author} {\bibfnamefont
  {M.}~\bibnamefont {Inguscio}},\ and\ \bibinfo {author} {\bibfnamefont
  {G.}~\bibnamefont {Modugno}},\ }\bibfield  {title} {\bibinfo {title}
  {Magnetic dipolar interaction in a {Bose-Einstein} condensate atomic
  interferometer},\ }\href {https://doi.org/10.1103/PhysRevLett.101.190405}
  {\bibfield  {journal} {\bibinfo  {journal} {Phys. Rev. Lett.}\ }\textbf
  {\bibinfo {volume} {101}},\ \bibinfo {pages} {190405} (\bibinfo {year}
  {2008})}\BibitemShut {NoStop}%
\bibitem [{\citenamefont {Krippendorf}\ \emph {et~al.}(2026)\citenamefont
  {Krippendorf}, \citenamefont {Sarra},\ and\ \citenamefont
  {Tooby-Smith}}]{krippendorf2026}%
  \BibitemOpen
  \bibfield  {author} {\bibinfo {author} {\bibfnamefont {S.}~\bibnamefont
  {Krippendorf}}, \bibinfo {author} {\bibfnamefont {L.}~\bibnamefont {Sarra}},\
  and\ \bibinfo {author} {\bibfnamefont {J.}~\bibnamefont {Tooby-Smith}},\
  }\href {https://arxiv.org/abs/2610.14059v1} {\bibinfo {title} {The future of
  {AI}-assisted physics: Discovering, verifying and organizing results via
  formalization}} (\bibinfo {year} {2026}),\ \Eprint
  {https://arxiv.org/abs/2610.14059v1} {arXiv:2610.14059v1 [hep-ph]}
  \BibitemShut {NoStop}%
\bibitem [{\citenamefont {Tanizaki}\ and\ \citenamefont
  {Koike}(2014)}]{tanizaki14}%
  \BibitemOpen
  \bibfield  {author} {\bibinfo {author} {\bibfnamefont {Y.}~\bibnamefont
  {Tanizaki}}\ and\ \bibinfo {author} {\bibfnamefont {T.}~\bibnamefont
  {Koike}},\ }\bibfield  {title} {\bibinfo {title} {Real-time {Feynman} path
  integral with {Picard--Lefschetz} theory and its applications to quantum
  tunneling},\ }\href {https://doi.org/10.1016/j.aop.2014.09.003} {\bibfield
  {journal} {\bibinfo  {journal} {Ann. Phys. (N.Y.)}\ }\textbf {\bibinfo
  {volume} {351}},\ \bibinfo {pages} {250} (\bibinfo {year}
  {2014})}\BibitemShut {NoStop}%
\bibitem [{\citenamefont {Steingasser}\ \emph {et~al.}(2024)\citenamefont
  {Steingasser}, \citenamefont {K{\"o}nig},\ and\ \citenamefont
  {Kaiser}}]{kaisertemp24}%
  \BibitemOpen
  \bibfield  {author} {\bibinfo {author} {\bibfnamefont {T.}~\bibnamefont
  {Steingasser}}, \bibinfo {author} {\bibfnamefont {M.}~\bibnamefont
  {K{\"o}nig}},\ and\ \bibinfo {author} {\bibfnamefont {D.~I.}\ \bibnamefont
  {Kaiser}},\ }\bibfield  {title} {\bibinfo {title} {Finite-temperature
  instantons from first principles},\ }\href
  {https://doi.org/10.1103/PhysRevD.110.L111902} {\bibfield  {journal}
  {\bibinfo  {journal} {Phys. Rev. D}\ }\textbf {\bibinfo {volume} {110}},\
  \bibinfo {pages} {L111902} (\bibinfo {year} {2024})}\BibitemShut {NoStop}%
\bibitem [{\citenamefont {Feldbrugge}\ \emph {et~al.}(2023)\citenamefont
  {Feldbrugge}, \citenamefont {Jow},\ and\ \citenamefont {Pen}}]{pen23}%
  \BibitemOpen
  \bibfield  {author} {\bibinfo {author} {\bibfnamefont {J.}~\bibnamefont
  {Feldbrugge}}, \bibinfo {author} {\bibfnamefont {D.~L.}\ \bibnamefont
  {Jow}},\ and\ \bibinfo {author} {\bibfnamefont {U.-L.}\ \bibnamefont {Pen}},\
  }\href {https://arxiv.org/abs/2309.12427} {\bibinfo {title} {Crossing
  singularities in the saddle point approximation}} (\bibinfo {year} {2023}),\
  \Eprint {https://arxiv.org/abs/2309.12427} {arXiv:2309.12427 [quant-ph]}
  \BibitemShut {NoStop}%
\bibitem [{\citenamefont {Feldbrugge}(2026)}]{feldbrugge26}%
  \BibitemOpen
  \bibfield  {author} {\bibinfo {author} {\bibfnamefont {J.}~\bibnamefont
  {Feldbrugge}},\ }\href {https://arxiv.org/abs/2611.12510} {\bibinfo {title}
  {Real-time path integral resurgence: Which classical path contributes?}}
  (\bibinfo {year} {2026}),\ \Eprint {https://arxiv.org/abs/2611.12510}
  {arXiv:2611.12510 [math-ph]} \BibitemShut {NoStop}%
\bibitem [{\citenamefont {Garc{\'i}a-Calder{\'o}n}\ and\ \citenamefont
  {Mendoza-Luna}(2011)}]{garciamendoza11}%
  \BibitemOpen
  \bibfield  {author} {\bibinfo {author} {\bibfnamefont {G.}~\bibnamefont
  {Garc{\'i}a-Calder{\'o}n}}\ and\ \bibinfo {author} {\bibfnamefont {L.~G.}\
  \bibnamefont {Mendoza-Luna}},\ }\bibfield  {title} {\bibinfo {title} {Time
  evolution of decay of two identical quantum particles},\ }\href
  {https://doi.org/10.1103/PhysRevA.84.032106} {\bibfield  {journal} {\bibinfo
  {journal} {Phys. Rev. A}\ }\textbf {\bibinfo {volume} {84}},\ \bibinfo
  {pages} {032106} (\bibinfo {year} {2011})}\BibitemShut {NoStop}%
\end{thebibliography}%

\clearpage
\onecolumngrid
\microtypesetup{activate=false}
\hypersetup{bookmarksnumbered=true,linkcolor=blue!35!black,citecolor=blue!35!black,urlcolor=blue!35!black}
\setcounter{section}{0}
\setcounter{equation}{0}
\setcounter{figure}{0}
\setcounter{table}{0}
\renewcommand{\theHsection}{S\arabic{section}}
\renewcommand{\theHequation}{S\arabic{equation}}
\renewcommand{\theHfigure}{S\arabic{figure}}
\renewcommand{\theHtable}{S\arabic{table}}
\renewcommand{\norm}[1]{\lVert#1\rVert}
\newcommand{\Leq}[1]{\hyperref[eq:#1]{L\ref*{eq:#1}}}
\renewcommand{\theequation}{S\arabic{equation}}
\renewcommand{\thefigure}{S\arabic{figure}}
\renewcommand{\thetable}{S\arabic{table}}
\renewcommand{\thesection}{S\arabic{section}}
\setcounter{secnumdepth}{2}

\pdfbookmark[0]{Supplemental Material}{supplement}
\begin{center}
  {\large\bfseries \hypertarget{smstart}{Supplemental Material for}\\[2pt]
  ``Predicting the Power-Law Tail of Tunneling Decay from the Resonance Width''\par}
  \vspace{10pt}
  Tinglong Feng\\
  \textit{Institute of Science and Technology Austria (ISTA), Am Campus 1, 3400 Klosterneuburg, Austria}
\end{center}
\vspace{10pt}
\setlength{\abovedisplayskip}{7pt plus 2pt minus 2pt}
\setlength{\belowdisplayskip}{7pt plus 2pt minus 2pt}
\setlength{\intextsep}{9pt plus 2pt minus 2pt}
\setlength{\textfloatsep}{10pt plus 2pt minus 2pt}

We follow the order of the Letter. Section~\ref{sec:numerics-sm} describes the numerical methods and experimental protocols. The companion mathematical paper~\cite{mathpaper} proves the ground-state and diagonal-ensemble estimates. Section~\ref{sec:formal-map} explains how the mirror picture follows from the AI-assisted analysis and identifies the results in the Lean~4 formalization~\cite{leanrepo}. We prefix equation numbers from the Letter with L, as in Eq.~(\Leq{actions}). The stationary Schr\"odinger equation and the endpoint integral preceding Eq.~(\Leq{threshold-tail}) are unnumbered.

Unless we display physical units, $\hbar=2m=1$, so $E=k^2$, $H_q=-\partial_x^2+V_q$ and time evolution is $\ee^{-\ii H_qt}$. The Letter uses $V(a+\xi)=V_0U(\xi)$. We write $q=\sqrt{2mV_0}/\hbar$ and take $q\to\infty$ at fixed $a$, $\ell$ and $U$. The scale $V_0$ can differ from the peak potential.

The index $q$ records the barrier height. The Letter's $T$, $K$, $c$, $F(0)$, $\mathcal U_n$, $R_n$, $M_n$ and $I_{\rm cross}$ become $T_q$, $K_q$, $c_q$, $F_q(0)$, $\mathcal U_{q,n}$, $R_{q,n}$, $M_{q,n}$ and $I_q$. We write $z_q$, $\Gamma_q$ and $\tau_q$ for $z_1$, $\Gamma_1$ and $\tau_1$, and $d^2$ for the tail coefficient $C=\norm{\mathcal U}^2$. The norm $\norm{\cdot}$ is that of $L^2(0,a)$. We retain $T_{ij}$ and $\mathcal D$ for the transfer entries and transmission probability. Reference~\cite{mathpaper} uses $D_{q,n}$ for $\mathcal U_{q,n}$, $d$ for $\ell$, and $p$ for the wave number $k$.

\section{Model, preparations, observable, and limits}
\label{sec:scope}
On the half-line the potential is $V_q(x)=q^2U(x-a)$ on $[a,b]$, with $b=a+\ell$, and zero elsewhere. In physical units the barrier is $V_0U(x-a)$. A Dirichlet wall closes the well at the origin. We hold the well width $a$, barrier width $\ell$, and profile $U$ fixed as $q\to\infty$. The rate of convergence may depend on the shape and width. The profile is bounded, nonnegative, and piecewise continuous on a finite partition. We require $\int_s^tU(\xi)\,\dd\xi>0$ for every $0\le s<t\le\ell$~\cite[Assumption~4.1]{mathpaper}. The profile may have zeros and turning points. Any gap of positive length would violate this condition. These assumptions suffice to derive the scattering and semiclassical properties used below.

The Hamiltonian $H_q=-\partial_x^2+V_q$ is self-adjoint on $\{u\in H^2(0,\infty):u(0)=0\}$~\cite[Lemma~1.4]{mathpaper}, with continuous spectrum starting at zero. Set $k_n=n\pi/a$, $E_n=k_n^2$, and $\phi_n=\mathbf1_{(0,a)}\sqrt{2/a}\,\sin(k_nx)$. Each orbital evolves unitarily on the half-line. Its restriction to the well is $u_{q,n}(t)=\mathbf1_{(0,a)}\ee^{-\ii H_qt}\phi_n$. Extending an orbital by zero puts it in the quadratic-form domain of $H_q$. The derivative jumps at $a$, so the orbital generally lies outside the operator domain. We therefore make no assumption of finite energy variance and draw no conclusion about the quadratic short-time law.

We identify the first well resonance by following the outgoing pole $P_q\to k_1$ in the complex wave number plane~\cite[Theorems~4.7 and 4.8]{mathpaper}. This selects the branch approaching the lowest level of the closed well, with complex energy $z_q=P_q^2=E_R-\ii\Gamma_q/2$, without ordering all the poles. The probability envelope of this resonance has lifetime $\tau_q=1/\Gamma_q$ and the amplitude envelope has lifetime $2/\Gamma_q$. The exact probability can deviate from exponential decay. In physical units $z_q=\hbar^2P_q^2/(2m)$ and $\tau_q=\hbar/\Gamma_q$. The width is an energy, so the probability decays at rate $\Gamma_q/\hbar$ and the amplitude at $\Gamma_q/(2\hbar)$ for this resonance alone. The Letter uses $z_1$, $\Gamma_1$, and $\tau_1$. The two dimensionless actions are
\begin{equation}
 S_0=q\int_0^\ell\sqrt U\,\dd\xi,\qquad
 S_R=\int_0^\ell\sqrt{[q^2U(\xi)-E_R]_+}\,\dd\xi .
 \label{eq:actions-sm}
\end{equation}
Since $E_R\to E_1>0$, we eventually have $0\le q\sqrt U-\sqrt{[q^2U-E_R]_+}\le\sqrt{E_R}$, and the upper bound stays finite as the barrier rises. The difference tends to zero pointwise, even at zeros of $U$. Dominated convergence therefore gives $S_0-S_R\to0$~\cite[Theorem~4.8]{mathpaper}, and hence $S_R/S_0\to1$. In physical units these two actions are $S(0)$ and $S(E_R)$, with $S(E)=\hbar^{-1}\int_a^b\sqrt{2m[V(x)-E]_+}\,\dd x$ as in Eq.~(\Leq{actions}).

We distinguish four regimes throughout the analysis.
\begin{itemize}
\item[(i)] The late-time limit $t\to\infty$ at a fixed barrier.
\item[(ii)] The opaque limit $q\to\infty$ at fixed shape, width, and preparation.
\item[(iii)] The crossover in the moving time window $8S_0\le\Gamma_qt\le12S_0$ as $q\to\infty$.
\item[(iv)] Numerical scans at finite opacity.
\end{itemize}
Increasing $\ell$ at fixed height leads to a different limit from (ii). For an ensemble we hold the occupations fixed as $q\to\infty$. In particular, we fix the number of filled levels for a degenerate gas, or the temperature and chemical potential for a grand-canonical thermal gas.

We also consider a second way to prepare a single particle. Before release, a constant potential beyond $b$ forms a cap of height $q^2v_c$ with fixed $v_c>0$. For sufficiently large $q$ the capped system has a normalized positive ground state $\psi_q^{\rm cap}$~\cite[Proposition~4.10]{mathpaper}. Removing the cap releases the particle. The initial wave extends into and beyond the barrier, so its overlap with the threshold wave includes a contribution from outside the well (Sec.~\ref{sec:cap}). The ensemble results use the box orbitals.

\section{The barrier as a mirror}
\label{sec:transfer-sm}
\paragraph{Spatial Hamiltonian and transfer matrix.}
For a real stationary solution, take the wave $\psi$ and its slope $\psi'$ as independent coordinates. The Schr\"odinger equation then takes Hamiltonian form with $x$ as the evolution variable,
\begin{equation}
 \mathcal H_x(\psi,\psi')=\tfrac12(\psi')^2+\tfrac12(E-V)\psi^2,
 \qquad \frac{\dd}{\dd x}\binom{\psi}{\psi'}
 =\begin{pmatrix}0&1\\V-E&0\end{pmatrix}\binom{\psi}{\psi'} ,
 \label{eq:hamilton-sm}
\end{equation}
where $\psi'$ plays the role of conjugate momentum. Hamilton's equations are $\dd\psi/\dd x=\partial\mathcal H_x/\partial\psi'$ and $\dd\psi'/\dd x=-\partial\mathcal H_x/\partial\psi$. They reproduce the stationary Schr\"odinger equation $-\psi''+V\psi=E\psi$ in the first-order form of Eq.~(\Leq{spatial-flow}). In physical units the lower-left entry is $2m(V-E)/\hbar^2$ and $\mathcal H_x=(\psi')^2/2+m(E-V)\psi^2/\hbar^2$. The auxiliary Hamiltonian $\mathcal H_x$ generates the spatial evolution in $x$, while the physical Hamiltonian generates time evolution. Complex solutions obey the same linear system. Its fundamental matrix is symplectic, which in two dimensions means that its determinant is one. Let $n_E$ and $\sigma_E$ be the solutions with initial data at $a$ given by $(1,0)$ and $(0,1)$, respectively. Then
\begin{equation}
 T_q(E)=\begin{pmatrix}n_E(b)&\sigma_E(b)\\n_E'(b)&\sigma_E'(b)\end{pmatrix}
 =\begin{pmatrix}T_{11}&T_{12}\\T_{21}&T_{22}\end{pmatrix},\qquad \det T_q=1 .
 \label{eq:T-sm}
\end{equation}
The entries are entire functions of $E$ and are real for real $E$. Matching $\psi$ and $\psi'$ across each jump preserves the Wronskian. At real energy the Wronskian of $\psi$ and $\overline\psi$ is proportional to the probability current.

\paragraph{Optical picture.}
Consider a layer of width $w$ and constant potential. For $E>V$, let $k_\mathrm{loc}=\sqrt{E-V}$. In the coordinates $(\psi,\psi'/k_\mathrm{loc})$ the wave rotates through an angle $k_\mathrm{loc}w$ as it crosses the layer. For $V>E$, with $\kappa=\sqrt{V-E}$, the transfer matrix has eigenvalues $\ee^{\pm\kappa w}$ corresponding to the growing and decaying solutions. At $E=V$ the matrix reduces to the shear $\bigl(\begin{smallmatrix}1&w\\0&1\end{smallmatrix}\bigr)$. The matrix thus stays regular even where the local semiclassical basis degenerates.

For a smooth barrier the corresponding short-wavelength picture uses the eikonal and its continuation to imaginary wave number, as in optics~\cite{landaufields,landau}. The proof below is independent of this optical interpretation. Attenuation inside a real barrier comes from evanescence. The growing and decaying solutions together carry the conserved current through the barrier. The entries of $T_q$ have different dimensions. In the variables $(\psi,a\psi')$ the matrix is dimensionless and has unit determinant.

\paragraph{Common transfer factor.}
Let $K_q=T_{21}(0)$. The zero-energy solution $c_q=n_0$ stays positive, with nondecreasing slope, so $K_q>0$~\cite[Lemma~4.2]{mathpaper}. The assumptions on the barrier profile imply
\begin{equation}
 K_q\to\infty,\qquad \frac{\ln(aK_q)}{S_0}\to1,\qquad
 (T_{11},T_{12},T_{21},T_{22})/K_q\longrightarrow(0,0,1,0)
 \label{eq:common-sm}
\end{equation}
uniformly on bounded sets of complex energies~\cite[Propositions~4.4 and 4.6]{mathpaper}. This is Eq.~(\Leq{common-transfer}). The length $a$ makes the argument of $\ln(aK_q)$ dimensionless. Two steps explain why the same scale controls both the threshold and the resonance.

First, we bound the growth of the positive zero-energy solution from above and below on each interval of the partition~\cite[Lemma~4.3]{mathpaper}. On a continuous piece let $\nu=\sqrt U$, $h=1/q$, and $w_+=\nu c_q+hc_q'$. Wherever $\nu$ is positive and differentiable,
\begin{equation}
 w_+'=q\nu w_++\nu' c_q .
\end{equation}
This combination measures the locally growing component because $(\nu,1)$ is a left eigenvector of $\bigl(\begin{smallmatrix}0&1\\U&0\end{smallmatrix}\bigr)$ with eigenvalue $\nu$. To handle zeros and limited regularity, the proof replaces $\nu$ on each interval by a strictly positive polynomial $k_\varepsilon$ and bounds $(\ln(k_\varepsilon c_q+hc_q'))'-q\nu$ by $O_\varepsilon(1)+O(q\varepsilon)$. Positivity prevents cancellation inside the logarithm. Integrating, matching across the partition, and letting $\varepsilon\downarrow0$ gives the action law without assuming a simple turning point or constructing an Airy solution.

Second, we compare solutions at bounded energies with the zero-energy solution~\cite[Lemma~4.5]{mathpaper}. Writing $n_E=c_qr_E$ gives $(c_q^2r_E')'=-Ec_q^2r_E$. In coordinates measured from the left edge of the barrier, the integral of $(c_q(u)/c_q(v))^2$ over $0<u<v<\ell$ tends to zero. It follows that $r_E\to1$ uniformly for bounded $E$. Reduction of order controls the second column. The potential thus fixes the common normalization $K_q$ throughout any bounded energy range.

\paragraph{Scattering amplitudes.}
First isolate the barrier between two free regions at zero potential. For incidence from the left, the wave on the left is $\ee^{\ii k(x-a)}+r_L\ee^{-\ii k(x-a)}$. Applying $T_q$ and using $\det T_q=1$ gives the transmitted wave. Repeating the matching for incidence from the right gives the second reflection amplitude,
\begin{equation}
 \psi(x>b)=\frac{2\ii k}{\Delta}\,\ee^{\ii k(x-b)},\qquad
 r_L=\frac{T_{21}+k^2T_{12}+\ii k(T_{22}-T_{11})}{\Delta},\qquad
 r_R=\frac{T_{21}+k^2T_{12}+\ii k(T_{11}-T_{22})}{\Delta} ,
 \label{eq:rt-sm}
\end{equation}
with $\Delta=\ii k(T_{11}+T_{22})+k^2T_{12}-T_{21}$. The transmission amplitude $2\ii k/\Delta$ is the same in both directions, giving transmission probability $\mathcal D(E)=4k^2/|\Delta|^2$. For real $k>0$ the matrix entries are real and $|r_L|^2+\mathcal D=|r_R|^2+\mathcal D=1$. For an asymmetric barrier, such as the two-step profile in Sec.~\ref{sec:numerics-sm}, the reflection phases can differ. The amplitude $r$ in Eq.~(\Leq{mirror-scattering}) is $r_L$ for incidence from inside the well. We measure its phase at $a$ and the transmitted phase at $b$. In physical units $k=\sqrt{2mE}/\hbar$.

Now restore the wall and send a wave of unit amplitude toward the well from outside. Let $\psi_\rightarrow$ and $\psi_\leftarrow$ be the right- and left-moving amplitudes at $a$ inside the well. Reflection at the wall gives $\psi_\rightarrow=-\ee^{2\ii ka}\psi_\leftarrow$. Scattering at the barrier gives $\psi_\leftarrow=r_L\psi_\rightarrow+2\ii k/\Delta$. Combining the two relations yields
\begin{equation}
 \psi_\leftarrow=\frac{2\ii k}{\Delta\,(1+r_L\ee^{2\ii ka})},\qquad
 \psi_E(x)=-2\ii\,\ee^{\ii ka}\psi_\leftarrow\sin(kx)\quad(0<x<a).
 \label{eq:roundtrip-sm}
\end{equation}
For normalization per unit energy the incoming amplitude is $(4\pi k)^{-1/2}$ in our units and $(2\pi\hbar^2k/m)^{-1/2}$ in physical units. Restoring physical units gives the exact spectral kernel for two points in the well,
\begin{equation}
 \chi_E(x)\overline{\chi_E(y)}=\frac{2m}{\pi\hbar^2k}\,
 \frac{\mathcal D(E)\sin(kx)\sin(ky)}
 {|1+r_L(E)\ee^{2\ii ka}|^2},\qquad E=\frac{\hbar^2k^2}{2m}.
 \label{eq:FP-sm}
\end{equation}
Equation~(\Leq{spectral-kernel}) gives this same kernel. Its diagonal is the Fabry--P\'erot intensity. In our units the prefactor is $1/(\pi k)$. Shifting the reference plane changes the reflection and propagation phases by compensating amounts.

\paragraph{Reflection phase at long wavelength.}
The outgoing wave to the right of the barrier obeys $\psi'(b)=\ii k\psi(b)$. Transferring this condition back to $a$ gives
\begin{equation}
 \psi(a)+\lambda_q(k)\psi'(a)=0,\qquad
 \lambda_q(k)=\frac{T_{22}-\ii kT_{12}}{T_{21}-\ii kT_{11}},\qquad
 \operatorname{Im}\lambda_q(k)=\frac{k}{T_{21}^2+k^2T_{11}^2},
 \label{eq:robin-sm}
\end{equation}
for real $k$ wherever the denominator is nonzero. The imaginary part measures leakage through the barrier. In our units the transmitted current is $2\operatorname{Im}\lambda_q(k)\,|\psi'(a)|^2$. Setting $\ell_0=T_{22}(0)/K_q$ gives
\begin{equation}
 r_L=-\frac{1+\ii k\lambda_q(k)}{1-\ii k\lambda_q(k)}
 =-1-2\ii k\ell_0+O(k^2),\qquad
 \mathcal D(E)=\frac{4k^2}{K_q^2}[1+o(1)]\quad(k\downarrow0)
 \label{eq:phase-edge-sm}
\end{equation}
at fixed barrier height. To this order the reflection phase is that of a hard wall at $a+\ell_0$. It follows that
\begin{equation}
 \frac{\mathcal D(E)}{|1+r_L\ee^{2\ii ka}|^2}\longrightarrow
 \frac{1}{K_q^2(a+\ell_0)^2}=\frac1{F_q(0)^2},
 \label{eq:edge-FP-sm}
\end{equation}
as in Eq.~(\Leq{threshold-mirror}). At $k=0$ the zeros of the transmission probability and the squared round-trip denominator cancel. The threshold is regular. Both the reflection phase and the small transmission matter here, so a mirror of constant reflectivity would miss this limit. The energy-dependent boundary condition~(\ref{eq:robin-sm}) applies to stationary waves. A time-local non-Hermitian evolution would require additional input.

\paragraph{Jost function and resonances.}
The outgoing Jost solution $f(k,x)$ equals $\ee^{\ii k(x-b)}$ beyond the barrier. Define $F_q(k)=f(k,0)$. Propagating the well solution $\sin(kx)$ across the barrier gives
\begin{equation}
 \binom{Y_q(k)}{Z_q(k)}=T_q(k^2)\binom{\sin(ka)}{k\cos(ka)},\qquad
 L_q(k)=Z_q(k)-\ii kY_q(k),\qquad F_q(k)=L_q(k)/k .
 \label{eq:jost-sm}
\end{equation}
For $k\ne0$ the outgoing resonances are the zeros of $L_q$~\cite[Sec.~4.3]{mathpaper}. Substituting into Eq.~(\ref{eq:rt-sm}) gives
\begin{equation}
 1+r_L\ee^{2\ii ka}=\frac{2\ii\,\ee^{\ii ka}kF_q(k)}{\Delta},\qquad
 \frac{|1+r_L\ee^{2\ii ka}|^2}{\mathcal D(E)}=|F_q(k)|^2 .
 \label{eq:FP-Jost-sm}
\end{equation}
Near the first resonance, $\Delta/K_q\to-1$ locally uniformly. Thus $\Delta\ne0$ there for sufficiently large $q$, and the zeros of the round-trip denominator coincide with those of $F_q$. On the real axis the second identity expresses the intensity in Eq.~(\ref{eq:FP-sm}) in terms of the Jost function and checks the normalization.

Locally uniformly near $k_1$ we have $L_q/K_q\to\sin(ka)$. The simple zero of the limiting function at $k_1$ selects the pole $P_q\to k_1$~\cite[Theorem~4.7]{mathpaper}. The identities
\begin{equation}
 (\ii P_qT_{11}-T_{21})Y_q(P_q)=P_q\cos(aP_q),\qquad
 L_q(\overline{P_q})=-2\ii\,\overline{P_qY_q(P_q)},
 \label{eq:width-identities-sm}
\end{equation}
with the transfer matrix evaluated at $P_q^2$, together with the locally uniform limit of the derivative $L_q'/K_q$, give
\begin{equation}
 K_q^2\Gamma_q\to\frac{4k_1^3}{a},\qquad
 \mathcal D(E_1)\sim\frac{4k_1^2}{K_q^2},\qquad
 \frac{\Gamma_1}{E_1}=\frac{\mathcal D(E_1)}{\pi}[1+o(1)] .
 \label{eq:width-sm}
\end{equation}
This is Eq.~(\Leq{width-transmission}). The last relation is unchanged in physical units, while the first becomes $K_q^2\Gamma_1\to2\hbar^2k_1^3/(ma)$. The time between successive encounters with the barrier is $2a/v_1=2ma/(\hbar k_1)$. Thus $\Gamma_1=\hbar\mathcal D(E_1)/(2a/v_1)\,[1+o(1)]$, so the decay rate is the attempt frequency times the transmission probability to leading order. This fixes the prefactor of the width. The action law $\ln\mathcal D(E_1)=-2S_R+o(S_R)$ fixes its exponential dependence~\cite[Proposition~4.4 and Theorem~4.8]{mathpaper}.

\section{Regular threshold and the whole-well count}
\label{sec:threshold-sm}
\paragraph{Spectral integral.}
Let $s_E$ be the regular solution with $s_E(0)=0$ and $s_E'(0)=1$. Inside the well $s_E(x)=\sin(kx)/k$. For real $k>0$ the amplitude beyond the barrier is $|F_q(k)|/k$. Equation~(\ref{eq:FP-Jost-sm}) then puts the spectral kernel~(\ref{eq:FP-sm}) in the form~\cite[Lemma~1.2]{mathpaper}
\begin{equation}
 \chi_E(x)\overline{\chi_E(y)}=
 \frac{k\,s_E(x)s_E(y)}{\pi|F_q(k)|^2} .
 \label{eq:kernel-sm}
\end{equation}
For an initial wave $\psi$ confined to the well, define its overlap with the regular solution by $J(E)=\int_0^as_E(y)\psi(y)\,\dd y$. Applying Stone's formula to the jump of the resolvent across the continuum~\cite[Lemmas~1.1--1.3]{mathpaper} gives the exact wave in the well,
\begin{equation}
 u_q(t,x)=\int_0^\infty\ee^{-\ii Et}\sqrt E\,
 \frac{s_E(x)J(E)}{\pi F_q(\sqrt E)F_q(-\sqrt E)}\,\dd E .
 \label{eq:spectral-sm}
\end{equation}
Using Eq.~(\ref{eq:kernel-sm}) and the identity $F_q(-k)=\overline{F_q(k)}$ for real $k$, we recover Eq.~(\Leq{spectral-evolution}) of the Letter,
\[
 u_q(t,x)=\int_0^\infty\dd E\,\ee^{-\ii Et}\chi_E(x)\int_0^a\dd y\,\overline{\chi_E(y)}\,\psi(y) ,
\]
with the phase factor $\ee^{-\ii Et/\hbar}$ in physical units. To continue the integrand off the real axis we use the analytic product $F_q(\sqrt E)F_q(-\sqrt E)$ in Eq.~(\ref{eq:spectral-sm}). The squared modulus in Eq.~(\ref{eq:kernel-sm}) would involve complex conjugation of the argument. The nonnegative barrier supports no bound states, so the continuum accounts for the entire unitary evolution. We restrict the resulting wave to the well. Continuing the integrand below the real axis exposes the pole $z_q$, while the self-adjoint operator $H_q$ has real spectrum.

For box orbitals and their finite superpositions, the overlap estimates of Sec.~\ref{sec:gas-sm} ensure integrability and justify the contour deformation below~\cite[Propositions~5.6 and~9.1]{mathpaper}. Separate estimates cover the capped ground state~\cite[Proposition~5.6]{mathpaper}. For general $L^2$ initial data, the threshold expansion alone gives no control over contributions from the rest of the spectrum.

\paragraph{Threshold wave.}
At zero energy the regular solution in the well reduces to $s_0(x)=x$ and
\begin{equation}
 F_q(0)=aT_{21}(0)+T_{22}(0)>0,\qquad
 F_q(0)/K_q\to a .
 \label{eq:F0-sm}
\end{equation}
Thus the threshold is regular. There is no zero-energy resonance. For $J(0)\ne0$ the leading term of the spectral density is proportional to $\sqrt E$ near $E=0$. Its time dependence follows from
\begin{equation}
 \int_0^\infty \ee^{-\ii Et}E^{1/2}\,\dd E
 =\ee^{-3\pi\ii/4}\,\Gamma(3/2)\,t^{-3/2},
 \label{eq:endpoint-sm}
\end{equation}
with an Abel regulator. The remainder estimates justify retaining this endpoint term for the late-time asymptotics~\cite[Theorem~2.1 and Lemma~2.2]{mathpaper}. With $E=k^2$ the integral on the left becomes $2\int_0^\infty k^2\ee^{-\ii k^2t}\,\dd k$. Restoring physical units, $E=\hbar^2k^2/(2m)$, we obtain the wave number integral just before Eq.~(\Leq{threshold-tail}) in the Letter,
\[
 \lim_{\epsilon\downarrow0}\int_0^\infty k^2\ee^{-(\epsilon+\ii\hbar t/2m)k^2}\,\dd k
 =\frac{\sqrt\pi}4\,\ee^{-3\pi\ii/4}\left(\frac{2m}{\hbar t}\right)^{3/2},\qquad t>0 .
\]
Near threshold the spectral weight in Eq.~(\Leq{spectral-evolution}) per unit wave number is $(2/\pi)k^2xJ(0)/F_q(0)^2$ to leading order. This approximation is local. The remainder estimates control the error from the rest of the integral and give
\begin{equation}
 \mathcal U_{q,\psi}(x)=\frac{\ee^{-3\pi\ii/4}xJ(0)}{2\sqrt\pi F_q(0)^2},\qquad
 u_q(t)=t^{-3/2}\,\mathcal U_{q,\psi}+o_{L^2}(t^{-3/2}),\qquad
 P(t)\sim\frac{a^3|J(0)|^2}{12\pi F_q(0)^4}\,t^{-3} .
 \label{eq:tail-sm}
\end{equation}
This is Eq.~(\Leq{threshold-tail}) in our units. Restoring physical units multiplies $\mathcal U$ by $(2m/\hbar)^{3/2}$, giving the coefficient $C=\norm{\mathcal U}^2=a^3|J(0)|^2(2m/\hbar)^3/(12\pi F_q(0)^4)$ with dimensions of time cubed. The asymptotic equivalence for the probability requires $J(0)\ne0$. The wave expansion also holds for $J(0)=0$, in which case $P(t)=o(t^{-3})$ and the next power depends on the source (Sec.~\ref{sec:cap}). More generally, an endpoint density $E^\nu b(E)$ with $\nu>-1$ gives a wave contribution $\ee^{-\ii\pi(\nu+1)/2}\,\Gamma(\nu+1)\,b(0)\,t^{-\nu-1}$ under the corresponding regularity and remainder bounds. Long-range forces can change the threshold law and hence the decay exponent~\cite{wigner1948,martorell2008}.

\paragraph{Ground orbital.}
The ground orbital of the closed box has $J_1(0)=\sqrt2\,a^{3/2}/\pi$. The norm $d_{q,1}=\norm{\mathcal U_{q,1}}$ of its threshold wave satisfies~\cite[Proposition~4.12]{mathpaper}
\begin{equation}
 d_{q,1}^2=\frac{a^6}{6\pi^3F_q(0)^4},\qquad
 \frac{d_{q,1}}{\Gamma_q}\longrightarrow
 c_a=\frac{a^5}{4\sqrt{6\pi}\,\pi^4},\qquad E_1^5c_a^2=\frac\pi{96}.
 \label{eq:ca-sm}
\end{equation}
Restoring the factor $(2m/\hbar)^{3/2}$ in the wave gives $C_1=d_{q,1}^2=a^6(2m/\hbar)^3/(6\pi^3F_q(0)^4)$. With $E_1=\pi^2\hbar^2/(2ma^2)$ and $t_1=\hbar/E_1$, we obtain
\begin{equation}
 \frac{\norm{\mathcal U_{q,1}}}{\Gamma_1}\to
 \sqrt{\frac\pi{96}}\frac{\hbar^{3/2}}{E_1^{5/2}},\qquad
 \frac{C_1/t_1^3}{(\Gamma_1/E_1)^2}\to\frac\pi{96},\qquad
 B_V=\frac{(2m)^{3/2}}{\pi\hbar^3F_q(0)^2},
 \label{eq:units-sm}
\end{equation}
where $B_V=\lim_{E\downarrow0}|\chi_E'(0)|^2/\sqrt E$ is the scaled squared slope of the continuum wave at the wall. Squaring the first relation gives the second, which with $A_{q,1}\to1$ gives Eq.~(\Leq{matched-weights}). Both terms in the second ratio scale as $K_q^{-4}$. At any fixed height set $\mathcal D'_0=\lim_{E\downarrow0}\mathcal D(E)/E=8m/(\hbar^2K_q^2)$. Using $F_q(0)=K_q(a+\ell_0)$ gives the exact ground-orbital identity
\[
 \frac{C_1}{t_1^3}=\frac{\pi^3}{6F_q(0)^4}
 =\frac{(E_1\mathcal D'_0)^2}{96\pi(1+\ell_0/a)^4}.
\]
The low-energy transmission slope and the reflection phase measured from $a$ thus fix the coefficient of the late tail at any height. Locating the crossover also requires the width and weight of the resonance. Only in the opaque limit can we replace $E_1\mathcal D'_0$ by $\pi\Gamma_1/E_1$ and neglect $\ell_0/a$.

\paragraph{The long wave enters twice.}
Normalize the standing waves per unit wave number, $\chi_k=\sqrt{\dd E/\dd k}\,\chi_E=\sqrt{\hbar^2k/m}\,\chi_E$, and choose them real. Then $\chi_k(x)=\sqrt{2/\pi}\,kx/F_q(0)+o(k)$ at fixed $q$. Taking $k\downarrow0$ before $q\to\infty$, we obtain from the common transfer factor
\begin{equation}
 \frac{1}{\mathcal D_1}\lim_{k\downarrow0}\frac{\chi_k(x)\chi_k(y)}{k^2}
 \longrightarrow \frac{xy}{2\pi^3},\qquad \mathcal D_1=\mathcal D(E_1),
 \label{eq:kern-mirror-sm}
\end{equation}
as follows by applying Eq.~(\Leq{long-wave}) to both factors. The spectral density scales as $\sqrt E$ per unit energy and as $k^2$ per unit wave number. The Jacobian $\dd E/\dd k$ accounts for the difference. One long wave in the kernel describes the observation point and the other the projection of the initial state. Each supplies a mirror amplitude $\sqrt{\mathcal D_1}$ and a factor $kx$ or $ky$ from the node at the wall. With threshold overlap $J=\int_0^ay\,\psi(y)\,\dd y$, the leading wave is proportional to $\mathcal D_1xJ\int_0^\infty k^2\exp[-\ii\hbar k^2t/(2m)]\,\dd k$, with the regulator used above. For release from the ground orbital the resulting probability envelope is
\begin{equation}
 P_{\rm th,1}(t)=\norm{\mathcal U_{q,1}}^2t^{-3}
 =\frac{\mathcal D_1^2}{96\pi}\left(\frac{t_1}{t}\right)^3[1+o(1)],\qquad t_1=\hbar/E_1 .
 \label{eq:mirror-tail-sm}
\end{equation}
The error here concerns the tail coefficient as $q\to\infty$. To use the expansion at times that grow with $q$ we also need the uniform estimate in Sec.~\ref{sec:window-sm}.

\section{Envelope crossing, action costs, and readout}
\label{sec:crossing-sm}
\paragraph{Envelope equation.}
The spatial profile of the first pole contribution in the well is~\cite[Sec.~4.4]{mathpaper}
\begin{equation}
 R_{q,\psi}(x)=\beta_q\frac{\sin(P_qx)}{P_q}J(P_q^2),\quad
 \beta_q=-\frac{2P_q H_q^{\rm out}}{F_q'(P_q)},\quad
 H_q^{\rm out}=\partial_x f(P_q,0),\quad A_{q,\psi}=\norm{R_{q,\psi}} .
 \label{eq:residue-sm}
\end{equation}
For a wave initially confined to the box, $J(z)=\int_0^a s_z(y)\psi(y)\,\dd y$. For the capped ground state, we start from $\int_0^\infty s_z(y)\psi_q^{\rm cap}(y)\,\dd y$ where the integral converges and continue it analytically to the pole. In the outgoing continuation of $(H_q-z)^{-1}\psi$ restricted to the well, $R_{q,\psi}$ is the coefficient of $(z_q-z)^{-1}$. The residue in $z$ is therefore $-R_{q,\psi}$. The clockwise contour deformation supplies the second minus sign, giving Eq.~(\ref{eq:residue-sm}).

Both ground-state preparations give $A_{q,\psi}\to1$~\cite[Proposition~4.12]{mathpaper}. At finite height $A_{q,\psi}^2$ is the exponential envelope extrapolated to zero time and can differ from the initial population. We locate the crossover by equating the two envelopes. The oscillating population may cross a fitted power law elsewhere. With $X=\Gamma_qt_\times$, $A=A_{q,\psi}$, and $d=\norm{\mathcal U_{q,\psi}}$, the late crossing satisfies
\begin{equation}
 A^2\ee^{-X}=d^2\Gamma_q^3X^{-3},\qquad
 X-3\ln X=\mathcal C_q,\qquad
 \mathcal C_q=\ln\frac{A^2}{d^2\Gamma_q^3},\qquad X>3.
 \label{eq:balance-sm}
\end{equation}
The function $X-3\ln X$ is strictly increasing for $X>3$. Thus for $\mathcal C_q>3-3\ln3$ there is exactly one late root~\cite[Lemma~3.1]{mathpaper},
\begin{equation}
 X=-3W_{-1}\!\left(-\frac{\ee^{-\mathcal C_q/3}}3\right)
 =\mathcal C_q+3\ln\mathcal C_q+o(1),
 \label{eq:lambert-sm}
\end{equation}
where $W_{-1}$ is the lower real branch of the Lambert function~\cite{corless1996}. The other branch $W_0$ gives a root below $X=3$, where the late-time expansion may fail. At $\mathcal C_q=3-3\ln3$ the two roots merge at $X=3$. Below that critical value there is no crossing. In physical units the envelope equation is $X^3\ee^{-X}=(d^2/A^2)(\Gamma_1/\hbar)^3$, the first equality in Eq.~(\Leq{ground-crossing}) for $C_1=d^2$. The squared threshold amplitude supplies two more powers of the width. Solving for the time in lifetimes then recovers the logarithmic dependence in earlier estimates~\cite{krauss2008}. For a count over the whole well, Eq.~(\ref{eq:ca-sm}) fixes the constant,
\begin{equation}
 X^3\ee^{-X}=\frac\pi{96}(\Gamma_1/E_1)^5[1+o(1)],\qquad
 X=5L+3\ln(5L)+\ln(96/\pi)+o(1),\quad L=\ln(E_1/\Gamma_1).
 \label{eq:five-sm}
\end{equation}
This gives the asymptotic relation in Eq.~(\Leq{ground-crossing}) and the expansion following it. Substituting $\Gamma_1/E_1=\mathcal D(E_1)/\pi\,[1+o(1)]$ yields the coefficient $1/(96\pi^4)$ when the result is expressed in terms of transmission.

\paragraph{Counting the five powers.}
Equation~(\ref{eq:kern-mirror-sm}) shows where the five powers of the transmission come from. Near threshold the phase varies by order unity over a wave number interval of order $k_t=\sqrt{2m/(\hbar t)}$. At $t=X\tau_1$, using $ak_1=\pi$, we have
\begin{equation}
 (ak_t)^2=\frac{\pi^2}{X}\frac{\Gamma_1}{E_1}
 \sim\frac{\pi\mathcal D_1}{X}.
\end{equation}
The node at the wall supplies a factor of $ak_t$ in each standing wave. The integration measure gives a third such factor. The two transmission amplitudes supply $\mathcal D_1$. Thus the wave scales as $\mathcal D_1^{5/2}X^{-3/2}$ and the probability as $\mathcal D_1^5X^{-3}$. In the negative logarithm of the probability, the squared threshold coupling contributes $4S_R$ and the inverse-cube decay in lifetime units contributes $6S_R$ to leading order. All five powers come from the same spectral integral. The scale $k_t$ reflects phase cancellation in the propagator. The energy distribution remains fixed.

This argument illustrates a general criterion~\cite[Theorem~3.2 and Corollary~3.3]{mathpaper}. Let $t_1=\hbar/E_1$. If
\begin{equation}
 \Gamma_1/E_1=\ee^{-2S_R+o(S_R)},\qquad
 \frac{\norm{\mathcal U_q}}{A\,t_1^{3/2}}
 =\ee^{-2\eta S_R+o(S_R)}
 \label{eq:two-costs-sm}
\end{equation}
with $\eta\ge0$, then $X/S_R\to6+4\eta$, as quoted in the Discussion. Reference~\cite{mathpaper} uses $r$ for the exponent $\eta$. In the Letter the former symbol denotes the reflection amplitude. The $o(S_R)$ terms in the exponents allow for algebraic prefactors. Conversely, given the width law, $X/S_R\to10$ requires the threshold wave relative to the pole to scale as $\ee^{-2S_R+o(S_R)}$, or $\eta=1$. For both ground-state preparations we derive $\eta=1$ from the barrier profile. The criterion assumes a pole, a nonzero inverse-cube coefficient, and two probability envelopes. Applying it to another family would still require an independent estimate of the evolution through the crossing (Sec.~\ref{sec:window-sm}). The slope ten results from matching the two exponential suppressions. Cavalcanti and de Carvalho~\cite{cavalcanti1999} found this slope for a point barrier.

Now consider widening a square barrier at fixed height $V_0$, with the resonance energy tending to a value $0<E_R<V_0$. The actions then separate, with $S_0/S_R\to\sqrt{V_0/(V_0-E_R)}>1$. The linewidth is governed by $S_R$, while the threshold coupling $F_q(0)^{-2}$ is governed by $S_0$. If the pole and envelope estimates extend to this limit, then $\eta=\lim S_0/S_R$ and $X/S_R\to6+4\sqrt{V_0/(V_0-E_R)}$, which exceeds ten. This example is conditional. Our proof applies to increasing height at fixed width.

\paragraph{Return and whole-well counting.}
The survival probability measures return to the initial state, while the nonescape probability counts the particle anywhere in the well~\cite{gc95,comment98}. For states of finite energy variance the return probability initially decreases quadratically~\cite{chiu1977}. A lower spectral bound excludes exponential return at arbitrarily late times~\cite{khalfin1958}. A detector projecting onto a mode $f$ samples $\langle f,\mathcal U_{q,\psi}\rangle$. For return to the ground orbital,
\begin{equation}
 \frac{|\langle\phi_1,x\rangle|^2}{\norm{x}^2}=\frac6{\pi^2},\qquad
 X_{\rm ret}^3\ee^{-X_{\rm ret}}=
 \frac1{16\pi}(\Gamma_1/E_1)^5[1+o(1)],\qquad
 X_{\rm ret}-X_{\rm well}\to\ln(\pi^2/6).
 \label{eq:return-sm}
\end{equation}
The linear threshold wave gives $t^{-3}$ for both probabilities. Dicus \textit{et al.}~\cite{dicus02} found the same ratio $P_{\rm well}/P_{\rm ret}\to\pi^2/6$ for Winter's point barrier~\cite{winter1961}.

Garc\'ia-Calder\'on, Riquer, and Romo~\cite{garcia01} predicted the tail and its onset from the resonance energy and width in a single-level survival model. For a single resonance, Ram\'irez Jim\'enez and Kelkar~\cite{RamirezJimenez2019} found $X^3\ee^{-X}=(2/\pi)[x_r/\sqrt{1+x_r^2}]^5$, where $x_r=\Gamma/(2\varepsilon_r)$ and $\varepsilon_r$ is the resonance energy above threshold [their Eqs.~(91) and (94)]. For a narrow resonance the right-hand side reduces to $(\Gamma/\varepsilon_r)^5/(16\pi)$. This agrees with Eq.~(\ref{eq:return-sm}) since $E_R\to E_1$. Projection onto the initial orbital supplies the factor $6/\pi^2$ relative to the whole-well coefficient $\pi/96$. Destructive interference can cancel a scalar projection. In the well, however, the two spatial profiles are linearly independent. Section~\ref{sec:window-sm} uses this fact to bound the denominator of the relative error from below. In a lattice with two band edges, both threshold waves contribute~\cite{longhi06,crespi2019}.

\paragraph{Relation to earlier work.}
Lin \textit{et al.}~\cite{lin2026} used complex saddles (steadyons) of the real-time path integral to study escape from excited states. Their two-resonance fits in Figs.~3(b) and~4 of Ref.~\cite{linfull2026} reproduce transient oscillations at a beat frequency set by the difference in resonance energies [their Eq.~(4.3)]. At our late crossing the first pole interferes with the threshold wave. The continuum starts at zero, so the leading interference term oscillates at angular frequency $E_R/\hbar$ in physical units. Such interference appears in the integrated population for a point barrier~\cite{dicus02} and in resonant-state analyses of tunneling decay~\cite{garciaromo2016,garciaromo19}. It can also produce oscillations in the survival probability~\cite{ramirez21}.

Janssen, Kleban, and Norton~\cite{janssen26} estimate when a resonance expansion of the tunneling current breaks down [their Eq.~(17) and footnote~2]. The energy range of a Breit--Wigner profile gives a scale of $\ln(\beta^4)\sim8S_0/\hbar$ lifetimes in their notation. Their expansion omits the nonresonant continuum. Our crossing criterion compares two contributions to the population in the well. Including the continuum weight gives $X\sim10S_R$, with $S_R$ dimensionless.

N\"oth~\cite{noth2023} extended the wave-function method of van Dijk, Nogami, and Toyama~\cite{vandijk99,vandijk19} to potentials and initial states of noncompact support. He derived the late-time asymptotics and estimated the onset of nonexponential decay, with the Eckart potential as an example.

Krauss and Dent~\cite{krauss2008} found a scale of $5\ln(E_0/\Gamma)$ lifetimes in a different decay problem.

Jensen and Nenciu~\cite{JensenNenciu2006HalfLine} obtained the leading terms of the zero-energy resolvent expansion on the Dirichlet half-line. Dinu, Jensen, and Nenciu~\cite{DinuJensenNenciu2011} studied how tuning a resonance through threshold changes the decay law in a two-channel model. Here $E_R\to E_1>0$ as the width vanishes, so the resonance stays separated from threshold. The resonance expansion of Nakamura, Stefanov, and Zworski~\cite{NakamuraStefanovZworski2003} uses an energy cutoff away from zero. An absolute error of $O(h^\infty)$ in the semiclassical parameter $h$ alone gives no relative accuracy for an exponentially small population. For a waveguide with two delta barriers, Wolak \textit{et al.}~\cite{WolakSilvaKondejSlipko2026} equated fitted exponential and algebraic terms and asked how to derive the transition time. For our finite barriers we obtain both envelopes from spectral data and bound the relative error of the coherent prediction through their crossing as the barrier rises (Sec.~\ref{sec:window-sm}).

\paragraph{Point barrier and square barrier.}
For $V=(\lambda/a)\,\delta(x-a)$, $F(k)=\ee^{-\ii ka}+\lambda\sin(ka)/(ka)$ and $F(0)=1+\lambda$. The late wave of Dicus \textit{et al.}~\cite{dicus02} and the orbital populations of del Campo \textit{et al.}~\cite{delcampo2006} give $C_n/t_1^3=\pi^3/[6n^2(1+\lambda)^4]$ in our units. Combining the $n=1$ result with $\Gamma_1/E_1\sim4\pi/\lambda^2$ recovers $\pi/96$ in Eq.~(\Leq{matched-weights}) and $X=10\ln\lambda+O(\ln\ln\lambda)$~\cite{cavalcanti1999}. The delta potential lies outside our class. For bounded profiles the common transfer limit explains why the same coefficient survives changes in shape, and Sec.~\ref{sec:window-sm} controls the evolution through the moving crossing.

For a square barrier of width $\ell$, we obtain $K_q=q\sinh(q\ell)$ and $\Gamma\sim16k_1^3q^{-2}\ee^{-2q\ell}/a$~\cite[Corollary~6.1]{mathpaper}, in agreement with the narrow-width matching in Ref.~\cite{andreassen2017}. Reference~\cite{fmt2025} defines the twilight time for a propagator kernel before projection onto an initial state. Projecting onto occupied orbitals and integrating the density over the well gives the preparation factor in Sec.~\ref{sec:gas-sm}. The square-barrier estimate in Appendix~A of Ref.~\cite{fmt2025} treats the ratio of threshold and resonant coefficients as independent of opacity. Retaining this dependence adds $4S_R$ when the height increases at fixed shape and width~\cite[Sec.~6.2]{mathpaper}. This comparison concerns the leading exponential dependence and excludes widening the barrier at fixed height. The coefficient $\pi/96$ applies to the whole-well count for the specified preparations.

\section{Filled orbitals and thermal occupations}
\label{sec:gas-sm}
\paragraph{Filled orbitals.}
At zero temperature, $N$ noninteracting spin-polarized fermions in the ground state of the closed well fill the orbitals $1,\ldots,N$. The highest occupied energy is $E_F=N^2E_1$ and the total energy is $E_1N(N+1)(2N+1)/6$. Each orbital holds one fermion.

To identify the resonance associated with a given orbital, fix its index $n$. Eq.~(\ref{eq:common-sm}) gives $L_q(k)/K_q\to\sin(ka)$ near $k_n$. The simple zero of the limiting function selects a pole $P_{q,n}\to k_n$. Repeating the width calculation with $k_n$ in place of $k_1$ gives $K_q^2\Gamma_{q,n}\to4k_n^3/a$. The sign of the limiting derivative $L_q'/K_q\to a(-1)^n$ cancels the factor $(-1)^n$ in the Wronskian identity at the pole. Thus $\Gamma_{q,n}/\Gamma_{q,1}\to n^3$ for every fixed $n$. Physically, one power comes from the ratio of velocities $v_n/v_1=n$ and two from the ratio of transmission probabilities $\mathcal D(E_n)/\mathcal D(E_1)\to n^2$, by Eq.~(\ref{eq:common-sm}). This fixed-$n$ argument gives no uniform estimate in $n$. Predicting the decay of an orbital also requires its overlaps with the continuum threshold and, at finite opacity, the first resonance.

For a Slater determinant of $N$ orthonormal orbitals evolving under the same one-particle Hamiltonian, the one-body density matrix is $\gamma(t)=\sum_{n=1}^N|U(t)\phi_n\rangle\langle U(t)\phi_n|$ with $U(t)=\ee^{-\ii H_qt}$. The mean number in the well is $\operatorname{Tr}(\Pi_W\gamma(t))=\sum_{n=1}^N\norm{u_{q,n}}^2$, where $\Pi_W$ projects onto the well. The orbital contributions add directly in the mean. Exchange enters joint probabilities, such as the probability that all particles remain in the well~\cite{delcampo2011}. For a box opened through a delta barrier, del Campo \textit{et al.}~\cite{delcampo2006} obtained each orbital's squared overlap with the linear threshold profile and summed the inverse-cube tails to find the mean trapped population [their Eqs.~(16)--(18)]. Their bosonic Tonks--Girardeau gas has the same density as ideal spin-polarized fermions. We use these overlaps to determine how preparation shifts the crossover for a finite barrier.

\paragraph{General occupations.}
To include infinitely many occupied orbitals, consider a diagonal one-body density matrix
\begin{equation}
 \gamma_w=\sum_{n\ge1}w_n|\phi_n\rangle\langle\phi_n|,\qquad
 w_n\ge0,\quad w_1>0,\quad M_6=\sum_{n\ge1}n^6w_n<\infty ,
 \label{eq:occupations-sm}
\end{equation}
with weights fixed as the barrier rises. Since $\sum_nw_n<\infty$, the operator $\gamma_w$ is trace class. Truncating the sum at $n=L$ leaves a remainder of trace norm $\sum_{n>L}w_n$. The operator $U(t)^*\Pi_WU(t)$ has norm one, so we may take $L\to\infty$ inside the trace to obtain
\begin{equation}
 N_{q,w}(t)=\operatorname{Tr}[\gamma_w U(t)^*\Pi_WU(t)]
 =\sum_{n\ge1}w_n\norm{u_{q,n}(t)}^2 .
 \label{eq:trace-sm}
\end{equation}
For spin-polarized fermions $w_n\le1$. Our estimates require only Eq.~(\ref{eq:occupations-sm}) and thus also apply to spin multiplicity $g_s$ and more general nonnegative weights. In the grand-canonical ensemble~\cite{landaustat},
\begin{equation}
 w_n=\frac{g_s}{1+\exp[\beta(E_1n^2-\mu)]}
 \le g_s\ee^{\beta\mu}\ee^{-\beta E_1n^2},\qquad \beta>0,
 \label{eq:FD-sm}
\end{equation}
so all occupation moments are finite. A canonical ensemble at fixed particle number is also diagonal in the box basis. The same results apply whenever its occupations satisfy Eq.~(\ref{eq:occupations-sm}).

Steingasser, K\"onig, and Kaiser~\cite{kaisertemp24} derived a time-dependent thermal tunneling rate on a Schwinger--Keldysh contour. Here temperature enters only through the initial occupations in Eq.~(\ref{eq:FD-sm}). Each orbital evolves coherently after release. Although the initial density matrix is diagonal in the box basis, its continuum kernel $\sum_nw_n\langle E|\phi_n\rangle\langle\phi_n|E'\rangle$ has off-diagonal terms that acquire the phase $\exp[-\ii(E-E')t/\hbar]$. A rate equation would discard these phases. The redistribution of density inside the well requires no collisional cooling.

\paragraph{Source overlaps.}
The overlap $J_n(z)=\int_0^as_z(y)\phi_n(y)\,\dd y$, with $s_z(y)=\sin(\sqrt z\,y)/\sqrt z$, is entire in the complex energy $z$. Integrating $(s_z'\phi_n-s_z\phi_n')'=(E_n-z)s_z\phi_n$ across the well gives~\cite[Proposition~9.1]{mathpaper}
\begin{equation}\begin{aligned}
 (E_n-z)J_n(z)&=(-1)^{n+1}\sqrt{2/a}\,k_n s_z(a),\\
 J_n(0)&=b_nJ_1(0),\qquad b_n=(-1)^{n+1}/n,\\
 J_1(E_1)&=\sqrt{a/2}/k_1,\qquad J_n(E_1)=0\quad(n>1).
 \end{aligned}
 \label{eq:source-sm}
\end{equation}
At $z=E_n$ the apparent singularity is removable, with the value fixed by the overlap integral. For $n>1$ and $z$ near the first resonance,
\begin{equation}
 J_n(z)=b_n\frac{1-z/E_1}{1-z/E_n}J_1(z),\qquad
 R_{q,n}=b_n\frac{1-z_q/E_1}{1-z_q/E_n}R_{q,1},\qquad
 \mathcal U_{q,n}=b_n\,\mathcal U_{q,1} .
 \label{eq:source-ratio-sm}
\end{equation}
The second relation isolates the contribution of the first pole to the decay of an excited orbital. This contribution is nonzero at finite opacity. The first two lines of Eq.~(\ref{eq:source-sm}) and the third relation above give the threshold overlap in Eq.~(\Leq{filled-tail}).

\paragraph{Tail and resonant weight.}
Write $W=\sum_nw_n/n^2$ and $\mathcal B=W/w_1$. The Letter uses $W_w$ for $W$. At each fixed $q$, the late-time limits are~\cite[Proposition~9.2]{mathpaper}
\begin{equation}
 \sum_nw_n\norm{t^{3/2}u_{q,n}(t)-\mathcal U_{q,n}}^2\to0,\qquad
 t^3N_{q,w}(t)\to d_{q,1}^2\,W .
 \label{eq:fixed-gas-sm}
\end{equation}
The second limit gives the population law in Eq.~(\Leq{filled-tail}) for a filled box. An infinite sum requires justification for taking the time limit term by term. At fixed height choose a pole-free strip just below the real axis. The overlap estimate
\begin{equation}
 |J_n(E-\ii\delta)|\le Cn^3(1+E)^{-3/2},\qquad E\ge0,\quad0\le\delta\le1,
 \label{eq:source-bound-sm}
\end{equation}
together with the Jost function bounds gives $t^{3/2}|u_{q,n}(t,x)|\le C_qn^3$ for every $n$ and all sufficiently large $t$. The sixth-moment condition makes $aC_q^2w_nn^6$ summable, so dominated convergence yields Eq.~(\ref{eq:fixed-gas-sm}). A finite mean particle number alone leaves the sixth moment uncontrolled.

The residue factor $\beta_q$ in Eq.~(\ref{eq:residue-sm}) is common to all orbitals. The overlaps $J_n(z)$ are bounded uniformly in $n$ on compact sets. Since $\sum_nw_n<\infty$, the sum $\sum_nw_n|J_n(z)|^2$ is continuous in $z$. Equation~(\ref{eq:source-sm}) then gives~\cite[Corollary~9.4]{mathpaper}
\begin{equation}
 A_{q,w}^2=\sum_nw_n\norm{R_{q,n}}^2\to w_1,\qquad
 d_{q,w}^2=\sum_nw_n\norm{\mathcal U_{q,n}}^2=d_{q,1}^2\,W .
 \label{eq:weights-sm}
\end{equation}
At the limiting resonance energy $E_1$, orthogonality selects the first orbital. At zero energy every occupied orbital contributes its squared threshold overlap. Thus the leading tail measures just one combination of occupations, $W$. At a given barrier any two preparations with the same $W$ have the same leading tail. Combining $C_w=\lim_{t\to\infty}t^3N_{q,w}(t)=d_{q,1}^2W$ with Eq.~(\ref{eq:ca-sm}) gives $C_w/\Gamma_q^2\to c_a^2W$. In physical units this becomes $(C_w/t_1^3)/(\Gamma_1/E_1)^2\to(\pi/96)W$, the prediction tested in Eq.~(\Leq{width-tail-test}).

\paragraph{Crossing.}
Equating the two envelopes, $A_{q,w}^2\ee^{-X_w}=d_{q,1}^2W\Gamma_q^3X_w^{-3}$, gives~\cite[Corollary~9.4]{mathpaper}
\begin{equation}
 \frac{X_w^3\ee^{-X_w}}{(\Gamma_q/E_1)^5}\to\frac\pi{96}\mathcal B,
 \qquad X_w/S_R\to10,\qquad X_w-X_1\to-\ln\mathcal B ,
 \label{eq:gas-cross-sm}
\end{equation}
which yields Eq.~(\Leq{ensemble-crossing}). The pole selects the first orbital and the tail samples $W$. Subtracting $\mathcal C_q$ in Eq.~(\ref{eq:balance-sm}) for the two preparations gives $-\ln\mathcal B+o(1)$. Their ratio tends to one, so the $3\ln\mathcal C_q$ terms in Eq.~(\ref{eq:lambert-sm}) differ by $o(1)$. Thus $X_1-X_w\to\ln\mathcal B\ge0$. For a filled box $\mathcal B=\sum_{n=1}^Nn^{-2}$. More generally, if $w_n\le w_1$,
\begin{equation}
 1\le\mathcal B\le\sum_{n=1}^\infty n^{-2}=\frac{\pi^2}{6},\qquad
 -\ln(\pi^2/6)\le\lim_{q\to\infty}(X_w-X_1)\le0 .
 \label{eq:shift-sm}
\end{equation}
The bound requires control of $w_n/w_1$. For instance, $w_1=0.01$ and $w_2=1$ with all other weights zero satisfy the moment condition and give $\mathcal B=26$. The bound can also fail at finite height. The spin multiplicity $g_s$ cancels from $\mathcal B$. At fixed $\mu$ and $\beta>0$,
\begin{equation}
 \mathcal B(T,\mu)=\sum_{n\ge1}\frac{1+\exp[\beta(E_1-\mu)]}{n^2\{1+\exp[\beta(n^2E_1-\mu)]\}},
 \label{eq:thermalB-sm}
\end{equation}
as in Eq.~(\Leq{thermal-factor}). As $T\to0$ with $E_N<\mu<E_{N+1}$, the sum approaches $H_N^{(2)}=\sum_{n=1}^Nn^{-2}$. Thus filling additional orbitals can increase the late count per spin species by at most $\pi^2/6-1\simeq64.5\%$ relative to a single occupied ground orbital. The advance $\ln H_N^{(2)}$ approaches $\ln(\pi^2/6)$ when we first take the opaque limit at each $N$ and then let $N$ increase.

At fixed $\mu$, $w_n/w_1\to1$ for each fixed $n$ as $\beta\downarrow0$. Dominated convergence with majorant $1/n^2$ in Eq.~(\ref{eq:thermalB-sm}) gives $\mathcal B\to\pi^2/6$ [Fig.~\ref{fig:crossing}(c) of the Letter]. We take the opaque limit first. Equal occupations at infinite temperature would violate Eq.~(\ref{eq:occupations-sm}). For one particle with Gibbs weights $w_n\propto\exp(-\beta E_n)$, the factor $\sum_{n\ge1}\exp[-\beta E_1(n^2-1)]/n^2$ satisfies the same bounds.

With two filled orbitals, Eq.~(\ref{eq:fixed-gas-sm}) gives $N_W^{(2)}(t)/N_W^{(1)}(t)\to5/4$ at fixed height, or $5/8$ per particle. Both preparations have $w_1=1$, so their pole weights have ratio tending to one and Eq.~(\ref{eq:gas-cross-sm}) gives $X^{(2)}-X^{(1)}\to-\ln(5/4)$.

\paragraph{Density profile at late times.}
Equation~(\ref{eq:fixed-gas-sm}) also gives convergence of the scaled density in $L^1$. Setting $v_n=t^{3/2}u_{q,n}$ and applying Cauchy--Schwarz gives
\begin{equation}
 \left\|\sum_nw_n(|v_n|^2-|\mathcal U_{q,n}|^2)\right\|_{L^1}
 \le\left(\sum_nw_n\norm{v_n-\mathcal U_{q,n}}^2\right)^{1/2}
 \left[\left(\sum_nw_n\norm{v_n}^2\right)^{1/2}
 +\left(\sum_nw_n\norm{\mathcal U_{q,n}}^2\right)^{1/2}\right]\to0.
 \label{eq:density-proof-sm}
\end{equation}
All orbitals share the linear threshold profile $x$, with $\int_0^ax^2\,\dd x=a^3/3$. Writing $n_W(x,t)$ for the particle density in the well, we obtain
\begin{equation}
 \frac{n_W(x,t)}{N_{q,w}(t)}\longrightarrow\frac{3x^2}{a^3}\quad\hbox{in }L^1(0,a),\qquad
 |\langle\phi_n,\sqrt{3/a^3}\,x\rangle|^2=\frac6{\pi^2n^2}.
 \label{eq:density-sm}
\end{equation}
The limiting density differs from that of the ground orbital. The normalized threshold wave $\sqrt{3/a^3}\,x$ has squared overlap $6/\pi^2$ with that orbital. The distribution of projections onto box modes has no associated temperature.

\section{Uniform control through the crossover}
\label{sec:window-sm}
\paragraph{Statement.}
At the crossing both probability envelopes are exponentially small in the action. An expansion at fixed height alone gives no error bound at a time that grows with $q$. To predict the population we must also retain the relative phase of the pole and threshold waves within each orbital. Define
\begin{equation}
 I_q=\{t:8S_0\le\Gamma_qt\le12S_0\},\qquad
 M_{q,n}(t)=\ee^{-\ii z_qt}R_{q,n}+t^{-3/2}\,\mathcal U_{q,n},\qquad
 Q_q(t)=\sum_nw_n\norm{u_{q,n}(t)-M_{q,n}(t)}^2 .
 \label{eq:model-sm}
\end{equation}
Under the assumptions on the barrier in Sec.~\ref{sec:scope} and the occupations in Sec.~\ref{sec:gas-sm}, the wave and population errors satisfy~\cite[Theorem~9.3]{mathpaper}
\begin{align}
 \sup_{t\in I_q}\frac{Q_q(t)}{d_{q,1}^2Wt^{-3}}&\longrightarrow0,\label{eq:wave-relative-sm}\\
 \sup_{t\in I_q}\frac{|N_{q,w}(t)-N^{\rm lead}_{q,w}(t)|}{N^{\rm lead}_{q,w}(t)}&\longrightarrow0,
 \qquad N^{\rm lead}_{q,w}(t)=\sum_nw_n\norm{M_{q,n}(t)}^2 .
 \label{eq:relative-sm}
\end{align}
Equation~(\ref{eq:relative-sm}) gives Eq.~(\Leq{moving-window}) with $I_{\rm cross}=I_q$, $t/\tau_1=\Gamma_1t/\hbar$ and $N_{\rm lead}=N^{\rm lead}_{q,w}$. For sufficiently large $q$ all series converge, all denominators are positive on the window and the window contains the crossing~\cite[Corollary~9.4]{mathpaper}. One height bound suffices for all orbitals and times in the window. The theorem supplies neither a numerical onset height nor a finite-height error bar.

\paragraph{Mechanism.}
Continue the integrand in Eq.~(\ref{eq:spectral-sm}) below the real axis and lower the contour to $\operatorname{Im}z=-2\Gamma_q$. The deformation crosses only the first resonance. At bounded energies this is the only zero of the Jost function in the strip, while at high energies the function stays bounded away from zero~\cite[Lemmas~5.4 and~5.5]{mathpaper}. Each orbital then has three contributions. The pole gives $\ee^{-\ii z_qt}R_{q,n}$. The integral $V_{q,n}$ runs down the segment from $0$ to $-2\ii\Gamma_q$, and the integral $H_{q,n}$ runs along the horizontal line~\cite[Proposition~5.8]{mathpaper}. Their sum is the exact evolution generated by $H_q$.

On the descending segment, divide out the threshold overlap by writing $j_n(z)=J_n(z)/J_n(0)$. Equation~(\ref{eq:source-sm}) gives
\begin{equation}
 (1-z/E_n)j_n(z)=s_z(a)/a .
 \label{eq:uniform-source-sm}
\end{equation}
Since $E_n\ge E_1$, we have $j_n(z)\to1$ as $z\to0$ uniformly in $n$. Substituting $v=st$ along $z=-\ii s$ bounds the rescaled integrand by a multiple of $\ee^{-v}\sqrt v$~\cite[Lemma~5.9]{mathpaper}. Restoring $|J_n(0)|=|J_1(0)|/n$ shows that $t^{3/2}V_{q,n}$ approaches $\mathcal U_{q,n}$ with an error small compared with $d_{q,1}/n$, uniformly in $n$. On the horizontal line we combine Eq.~(\ref{eq:source-bound-sm}) with the orbital estimate in the proof of Theorem~9.3 of Ref.~\cite{mathpaper} to obtain
\begin{equation}
 |H_{q,n}(t,x)|\le Cn^3K_q^4\ee^{-2\Gamma_qt}.
 \label{eq:horizontal-sm}
\end{equation}
Throughout the window $t\le CS_0K_q^2$ and $\Gamma_qt\ge8S_0$. We can therefore bound $\norm{H_{q,n}}^2/(n^6 d_{q,1}^2 t^{-3})$ by
\begin{equation}
 C K_q^{12}t^3\ee^{-4\Gamma_qt}
 \le C S_0^3K_q^{18}\ee^{-32S_0}
 =\ee^{-14S_0+o(S_0)}\longrightarrow0 .
 \label{eq:small-sm}
\end{equation}
This exponential bound concerns only the horizontal contour. Combining both estimates, for any $\varepsilon>0$ we can choose a single height above which
\begin{equation}
 \norm{u_{q,n}-M_{q,n}}\le\varepsilon\,d_{q,1}t^{-3/2}(n^{-1}+n^3)
 \quad\hbox{for all } n\ge1,\ t\in I_q.
 \label{eq:orbital-error-sm}
\end{equation}
Squaring and summing with the occupation weights bounds $Q_q/(d_{q,1}^2Wt^{-3})$ by $2\varepsilon^2(1+M_6/W)$ and proves Eq.~(\ref{eq:wave-relative-sm}).

To control the relative error in the count we must also rule out complete destructive interference. Each $M_{q,n}$ is a linear combination of $\sin(P_qx)/P_q$ and $x$. Their Gram matrix in $L^2(0,a)$ stays uniformly positive definite as $P_q\to\pi/a$ because the limiting profiles are linearly independent. Applying this bound to each orbital before summing gives $N^{\rm lead}_{q,w}\ge c\,d_{q,1}^2Wt^{-3}$ for some fixed $c>0$. Thus the denominator in Eq.~(\ref{eq:relative-sm}) stays above a fixed fraction of the threshold envelope even as that envelope tends to zero. Cauchy--Schwarz applied to the weighted sum gives
\begin{equation}
 |N_{q,w}-N^{\rm lead}_{q,w}|
 \le2\sqrt{N^{\rm lead}_{q,w}Q_q}+Q_q,
 \label{eq:number-bound-sm}
\end{equation}
proving Eq.~(\ref{eq:relative-sm}). Pole and threshold waves interfere within each orbital. The diagonal ensemble adds populations from different orbitals incoherently.

For the box and capped ground states, the one-particle proof uses the weaker horizontal bound $K_q^8\ee^{-2\Gamma_qt}$ up to a constant~\cite[Lemma~5.7]{mathpaper}. In both cases $d^2$ is of order $K_q^{-4}$, so the squared horizontal contribution divided by $d^2t^{-3}$ is bounded by $C S_0^3K_q^{26}\ee^{-32S_0}=\ee^{-6S_0+o(S_0)}$.

\paragraph{Oscillation at the crossing.}
Let $t_w=X_w/\Gamma_q$ be the exact late envelope crossing and $P_\times=A_{q,w}^2\ee^{-X_w}$ the common envelope value. Consider one period $|t-t_w|\le\pi/E_R$ in our units. Since $X_w/S_0\to10$, $E_R\to E_1>0$ and $\Gamma_q\to0$, this interval eventually lies in $I_q$ and both envelopes are $P_\times[1+o(1)]$ uniformly. With $\widehat h(x)=\sqrt{3/a^3}\,x$ and $b_n=(-1)^{n+1}/n$, expanding the squared norms and using Eq.~(\ref{eq:relative-sm}) gives, for some phase $\alpha_q$,
\[
 \frac{N_{q,w}(t)}{2P_\times}=1+v_{q,w}\cos(E_Rt+\alpha_q)+o(1),\qquad
 v_{q,w}=\frac{\big|\sum_nw_nb_n\langle R_{q,n},\widehat h\rangle\big|}{A_{q,w}\sqrt W}
 \longrightarrow \frac{\sqrt6}{\pi\sqrt{\mathcal B}} .
\]
Indeed, the sum over $n>1$ has modulus at most $\sqrt{(A_{q,w}^2-w_1A_{q,1}^2)(W-w_1)}\to0$ by Cauchy--Schwarz and Eq.~(\ref{eq:weights-sm}). The ground term tends in modulus to $w_1\sqrt6/\pi$ by the pole profile and Eq.~(\ref{eq:density-sm}). Uniform control on a full period bounds both extrema. Thus the count visibility $\mathcal V_w=(N_{\max}-N_{\min})/(N_{\max}+N_{\min})$ has the same limit as $v_{q,w}$, and $\mathcal V_w/\mathcal V_1=\exp[-(X_1-X_w)/2]+o(1)$. Each preparation is sampled around its own crossing. No derivative bound follows. The current can reverse~\cite{vandijk19}.

\section{Capped release and phase cancellation}
\label{sec:cap}
\paragraph{Capped ground state.}
For the capped ground state we need the regular zero-energy solution $s_0$ on the entire half-line. The threshold overlap is
\begin{equation}
 J_{0,q}^{\rm cap}=\int_0^\infty s_0(y)\psi_q^{\rm cap}(y)\,\dd y ,
 \label{eq:cap-source-sm}
\end{equation}
so at finite height even the part of the wave function inside and beyond the barrier contributes. The companion paper constructs this state, derives its spectral representation and proves that $J_{0,q}^{\rm cap}\to J_1(0)$ and $A_q^{\rm cap}\to1$~\cite[Propositions~4.10, 4.12 and~5.6]{mathpaper}. Thus Eq.~(\ref{eq:units-sm}) holds with the same constant $\pi/96$. The same window controls the relative error~\cite[Theorem~5.1]{mathpaper}. The coefficient is nonzero for sufficiently high barriers and for the box ground state at every height~\cite[Remark~5.10]{mathpaper}.

\paragraph{Two-mode phase scan.}
For the coherent superposition
\begin{equation}
 \psi_\theta=\frac{\phi_1+2\ee^{\ii\theta}\phi_2}{\sqrt5},\qquad
 J(\theta)=\frac{J_1(0)}{\sqrt5}(1-\ee^{\ii\theta}),\qquad
 |J(\theta)|^2=\frac45|J_1(0)|^2\sin^2(\theta/2),
 \label{eq:phase-sm}
\end{equation}
let $C(\theta)=\lim_{t\to\infty}t^3P_\theta(t)$ denote the coefficient of the inverse-cube tail of $P_\theta$ and $C_1$ the corresponding coefficient for the ground orbital. At a fixed barrier this coefficient is proportional to $|J|^2$ by Eq.~(\ref{eq:tail-sm}), giving
\[
 \frac{C(\theta)}{C_1}=\frac{|J(\theta)|^2}{|J_1(0)|^2}=\frac45\sin^2\frac\theta2 ,
\]
as in Eq.~(\Leq{phase-scan}) and Fig.~\ref{fig:mirror}(c) of the Letter. The ratio vanishes at $\theta=0$, equals $2/5$ at $\theta=\pm\pi/2$ and peaks at $4/5$ for $\theta=\pi$. For an incoherent mixture with probabilities $1/5$ and $4/5$, $C_{\rm inc}/C_1=1/5+(4/5)(1/4)=2/5$. This mixture describes one particle. Filling both orbitals as in Sec.~\ref{sec:gas-sm} describes two.

A mode analyzer orthogonal to $x$ suppresses the leading wave in that channel. At $\theta=0$ the preparation suppresses it throughout the well~\cite{miyamoto04}. For return to $\psi_\theta$, the source and detector each supply an overlap, so the $t^{-3}$ coefficient is proportional to $\sin^4(\theta/2)$.

\subsection*{Higher-order threshold cancellation}

At zero phase the leading threshold wave cancels, leaving a nonzero contribution from the first pole. This extension of Sec.~\ref{sec:window-sm} lies outside the published Lean~4 formalization.

For $\psi_\star=(\phi_1+2\phi_2)/\sqrt5$, let $P_\star=\norm{u_\star}^2$ be the well population. With $t_1=1/E_1$, Eq.~(\ref{eq:source-sm}) gives
\[
 J_\star(z)=\frac{J_1(z)+2J_2(z)}{\sqrt5}=\frac{3zJ_1(z)}{\sqrt5(4E_1-z)},\qquad
 R_\star=\frac{3z_qR_{q,1}}{\sqrt5(4E_1-z_q)},\qquad A_\star^2=\norm{R_\star}^2\to\frac15 .
\]
The apparent singularity of $J_\star$ at $4E_1$ is removable. Its simple zero at threshold changes the power of energy in Eq.~(\ref{eq:spectral-sm}) from $1/2$ to $3/2$. Relative to Eq.~(\ref{eq:endpoint-sm}) the endpoint integral gains a factor $-\ii\Gamma(5/2)/[t\Gamma(3/2)]=-3\ii/(2t)$. Thus at fixed height
\[
 u_\star(t)=t^{-5/2}\mathcal U_\star+O_q(t^{-7/2}),\qquad
 \mathcal U_\star=-\frac{9\ii t_1}{8\sqrt5}\mathcal U_{q,1},\qquad
 P_\star(t)\sim C_\star t^{-5},\qquad C_\star=\frac{81}{320}t_1^2 C_1 .
\]
In the pole-free strip of Sec.~\ref{sec:gas-sm}, Eq.~(\ref{eq:source-bound-sm}) and the Jost bounds give $O_q(\ee^{-\delta_qt})$ for the horizontal integral at depth $\delta_q$. On $z=-\ii s$ the density is $z^{3/2}$ times a function analytic at zero. The remainder after the leading term is $O_q(s^{5/2})$ uniformly in the well. Integrating against $\ee^{-st}$ gives the stated error. For return to the real state $\psi_\star$ the density contains $J_\star(z)^2$, hence starts at $z^{5/2}$. The return probability decays as $t^{-7}$, with ratio to ground-state return asymptotic to $(27/64)^2(t_1/t)^4$.

Put $g=\Gamma_q/E_1$ and $X=\Gamma_qt$. The envelopes cross when $A_\star^2\ee^{-X}=C_\star t^{-5}$. Since $X^5\ee^{-X}$ decreases for $X>5$, Eq.~(\ref{eq:units-sm}) gives a unique late root there for sufficiently large $q$,
\[
 X_\star^5\ee^{-X_\star}=\frac{C_\star/t_1^5}{A_\star^2}g^5
 \sim\frac{27\pi}{2048}g^7,\qquad X_\star\sim7\ln(1/g)\sim14S_R .
\]
The new crossing eventually lies beyond $I_q$. Extend the window to $8S_0\le X\le16S_0$ and put $M_\star=\ee^{-\ii z_qt}R_\star+t^{-5/2}\mathcal U_\star$. Lowering both contours to $\operatorname{Im}z=-2\Gamma_q$ crosses only the first pole. Denote the vertical and horizontal contributions by $V_\star$ and $H_\star$. On the vertical segment $J_\star(z)/z$ is regular and $K_q^2/[F_q(\sqrt z)F_q(-\sqrt z)]\to a^{-2}$ uniformly. With $v=st$, the integrand of $K_q^2t^{5/2}V_\star$ is bounded by $C\ee^{-v}v^{3/2}$ and the upper limit $2X$ diverges uniformly. Dominated convergence gives $K_q^2\norm{t^{5/2}V_\star-\mathcal U_\star}=o(1)$. For the horizontal ray, Eq.~(\ref{eq:horizontal-sm}) and $t\le CS_0K_q^2$ give
\[
 K_q^4t^5\norm{H_\star}^2\le C S_0^5K_q^{22}\ee^{-32S_0}\to0 .
\]
Since $K_q^2\norm{\mathcal U_\star}$ has a positive limit, the Gram bound of Sec.~\ref{sec:window-sm} gives $\norm{M_\star}^2\ge c_0K_q^{-4}t^{-5}$ with $c_0>0$. Thus $P_\star/\norm{M_\star}^2\to1$ uniformly. The orbital bounds of Sec.~\ref{sec:window-sm} apply here too, as they need only $X\ge8S_0$ and $X=O(S_0)$.

\paragraph{Sensitivity to preparation.}
For a density matrix $\rho$ on the two modes, put $\phi_\perp=(2\phi_1-\phi_2)/\sqrt5$ and $p_\perp=\langle\phi_\perp|\rho|\phi_\perp\rangle$. Since $J_2(0)=-J_1(0)/2$, the residual $t^{-3}$ coefficient is $5p_\perp C_1/4$. For fixed $\rho$ with $p_\perp,\rho_{11}>0$, the pole weight tends to $\rho_{11}$, so the late crossing obeys $X_\rho/S_R\to10$. For bounded $X-X_\star$ the pole amplitudes for $\phi_\perp$ and $\psi_\star$ are comparable, while the threshold amplitudes differ by a factor of order $t/t_1=X/g$. The Gram bound gives $d_\perp=\sqrt{P_\perp/P_\star}=O(X_\star/g)$. Positivity of $\rho$ and Cauchy--Schwarz give
\[
 |P_\rho/P_\star-1|\le p_\perp(1+d_\perp^2)+2d_\perp\sqrt{p_\perp(1-p_\perp)} .
\]
Thus $p_\perp=o((g/X_\star)^2)$ suffices for relative agreement even for coherent errors.

For symmetric phase errors about zero let $c=\langle\cos\theta\rangle\in[0,1]$ and $\delta=1-c$. Then $p_\perp=8\delta/25$ and $P_c=cP_\star+\delta P_{\rm inc}$ at every time. Both pole weights tend to $1/5$. The combined leading tail envelope is
\[
 \frac{C_1}{t_1^3}\left(\frac gX\right)^3
 \left[\frac{2\delta}{5}+\frac{81c}{320}\left(\frac gX\right)^2\right].
\]
The pole-to-tail ratio decreases for $X>5$. Thus the late crossing $X_c$ lies between the component crossings and is of order $\ln(1/g)$. If $\delta>0$ and $-\ln\delta/\ln(1/g)\to\nu\ge0$, the bracket at $X_c$ scales as $g^{\min(\nu,2)+o(1)}$. With $C_1/t_1^3\sim(\pi/96)g^2$ this gives $X_c/S_R\to10+2\min(\nu,2)$ for the envelopes. The count retains interference within each component. Its relative error is bounded by the larger component error, uniformly in $c$.

In the eight-profile stationary scan of Sec.~\ref{sec:numerics-sm}, $X_\star/S_0$ ranges from $14.26$ to $14.41$ at $S_0=300$. For the Gaussian in Table~\ref{tab:phase-sm} at $\widetilde t=t/t_a=48$, spectral quadrature gives $P_\star/P_1$ and the return ratio within $0.1\%$ of their leading values. Here $P_\star$ is only $2.47\times10^{-15}$. The phase comparison at $\pi$ and $\pm\pi/2$ in the Letter avoids resolving this small signal.

\section{Numerical methods and experimental use}
\label{sec:numerics-sm}
The illustrative barrier in Fig.~\ref{fig:mirror}(a) of the Letter is proportional to $\exp[4-1/(s(1-s))+0.65(2s-1)]$ with $s=(x-a)/\ell$. We omit it from the scans. The filenames below identify the data and scripts used to generate the figures. These files are not included in this preprint. Calculations use $a=\hbar=2m=1$. The CSV column \texttt{q} represents $Q=aq=a\sqrt{2mV_0}/\hbar$ and time is $\widetilde t=t/t_a$ with $t_a=2ma^2/\hbar$. In the shape scans \texttt{L} denotes $\ell/a$ (the Letter uses $L$ for a logarithm). Thus $V_0/E_1=Q^2/\pi^2$. Full-spectrum quadratures illustrate the results without certifying finite-height errors.

For a square barrier of height $q^2$ and width $\ell$, the transfer matrix is
\begin{equation}
 T_q(E)=\begin{pmatrix}
 \cosh(\kappa\ell)&\sinh(\kappa\ell)/\kappa\\
 \kappa\sinh(\kappa\ell)&\cosh(\kappa\ell)
 \end{pmatrix},\qquad \kappa^2=q^2-E ,
 \label{eq:square-sm}
\end{equation}
with entries analytic at $\kappa=0$. We locate the resonance by solving $L_q(k)=0$ in Eq.~(\ref{eq:jost-sm}) near $\pi/a$ and obtain its weight from Eq.~(\ref{eq:residue-sm}). At zero energy, $F_q(0)=aq\sinh(q\ell)+\cosh(q\ell)$. We use the first equality in Eq.~(\ref{eq:ca-sm}) for the threshold norm, retaining its full height dependence. The later root of Eq.~(\ref{eq:balance-sm}) with these weights gives the numerical crossing. The fifth-power prediction uses only the computed width and the limiting constant $\pi/96$. The two envelopes have the common value $P_\times=A^2\ee^{-X}$ at the crossing.

\begin{figure}[ht]
\centering\includegraphics[width=0.95\textwidth]{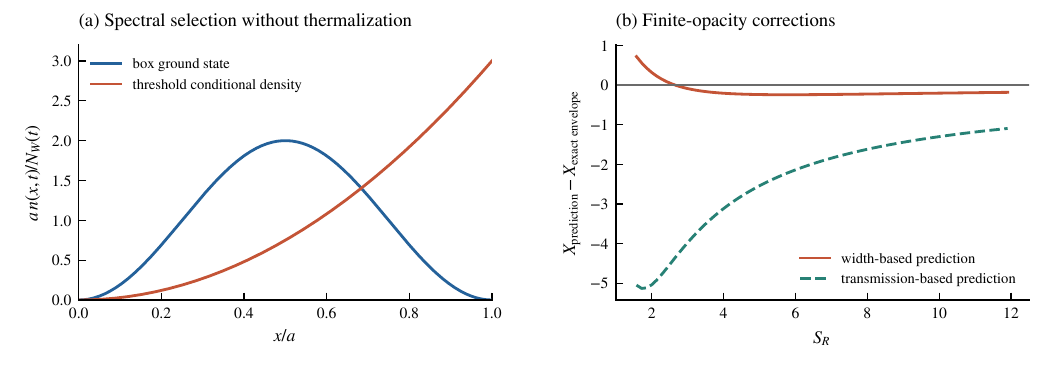}
\caption{(a) Limiting density $3x^2/a^3$ at late times and density of the box ground state. Both curves are analytic. (b) Errors in the crossing time predicted by the two forms of the fifth-power law for the square barrier. We use the crossing of the computed envelopes as a reference. At these heights the computed width gives a smaller error than the transmission of the isolated barrier.}
\label{fig:sm-profiles}
\end{figure}

\paragraph{Square-barrier scan.}
We fix $a=1$ and $\ell=1/2$ and take 81 equally spaced samples over $4\le q\le24$ for Fig.~\ref{fig:sm-profiles}. To resolve the small imaginary part of the pole, we eliminate the growing exponentials before finding the root. We write
\begin{equation}
 \kappa=(q^2-p^2)^{1/2},\quad
 v=\frac{\kappa+\ii p}{\kappa-\ii p}\ee^{-2\kappa\ell},\quad
 h=\frac{1-v}{1+v},\quad
 f_{\rm red}(p)=\cos p+\kappa h\frac{\sin p}{p} ,
 \label{eq:reduced-sm}
\end{equation}
where $p$ is the complex wave number. We choose the branch of $\kappa$ with positive real part near the pole. The reduced determinant $f_{\rm red}$ and $F_q(p)$ differ by an analytic factor that is nonzero there. Newton iteration with the analytic derivative gives the root $P$. The residue and its contribution to the well population then follow from
\begin{equation}
 \beta=\frac{2P\kappa(P)h(P)}{\cos P\,f_{\rm red}'(P)},\qquad
 J_1(P^2)=\frac{\sqrt2\,\pi\sin P}{P(\pi^2-P^2)},\qquad
 A^2=|\beta J_1(P^2)|^2\int_0^1\left|\frac{\sin(Px)}P\right|^2\dd x .
 \label{eq:numerical-residue-sm}
\end{equation}
The threshold norm is $d_{q,1}=[\sqrt6\,\pi^{3/2}(\cosh(q\ell)+q\sinh(q\ell))^2]^{-1}$. We solve the envelope equation by bisection on $X>3$, taking logarithms to avoid underflow. For the prediction based on transmission we use
\begin{equation}
 \mathcal D(E)=\left[1+\frac{q^4\sinh^2(\ell\sqrt{q^2-E})}{4E(q^2-E)}\right]^{-1}
 \quad(0<E<q^2).
 \label{eq:square-trans-sm}
\end{equation}
These formulas allow the entire scan to run in double precision. The script saves the data and a machine-readable record of the checks. The layered-barrier and time-domain calculations below also use mpmath and SciPy.

\paragraph{Checks and an example at finite opacity.}
Across the 81 heights, the residuals of the reduced pole equation and the logarithmic envelope equation stay below $1.7\times10^{-15}$ and $2.9\times10^{-14}$, respectively. A centered five-point difference reproduces the analytic derivative at the pole to relative accuracy $1.5\times10^{-11}$. Independent 256-point Gauss--Legendre quadratures reproduce the source integral and spatial norm to $3\times10^{-15}$. Varying the initial guess for the pole changes the results by less than $2.3\times10^{-16}$ in the normalized measure used by the script. The flux residual from the scattering amplitudes stays below $8\times10^{-16}$. These tests check floating-point consistency.

At $q=8$ ($V_0/E_1=64/\pi^2$, $\ell/a=1/2$) we find $S_R=3.7496698$ and $\Gamma_1/E_1=2.3509071\times10^{-4}$. The envelopes cross at $X=57.5309525$ lifetimes. Using the width in the fifth-power law gives $57.3445471$ lifetimes. The asymptotically equivalent form using $\mathcal D(E_1)$ gives $54.2316298$. Each envelope has fallen to $9.69\times10^{-26}$ at the crossing. Across the 81 heights the width prediction is within $0.722$ lifetimes of the computed crossing (Fig.~\ref{fig:sm-profiles}). All 81 ground-orbital crossings lie above $12S_0$, the upper edge of the moving window. The scan tests the stationary relation between the width and the tail. The uniform estimate in Sec.~\ref{sec:window-sm} controls the time evolution as $q\to\infty$.

\begin{figure}[ht]
\centering\includegraphics[width=0.98\textwidth]{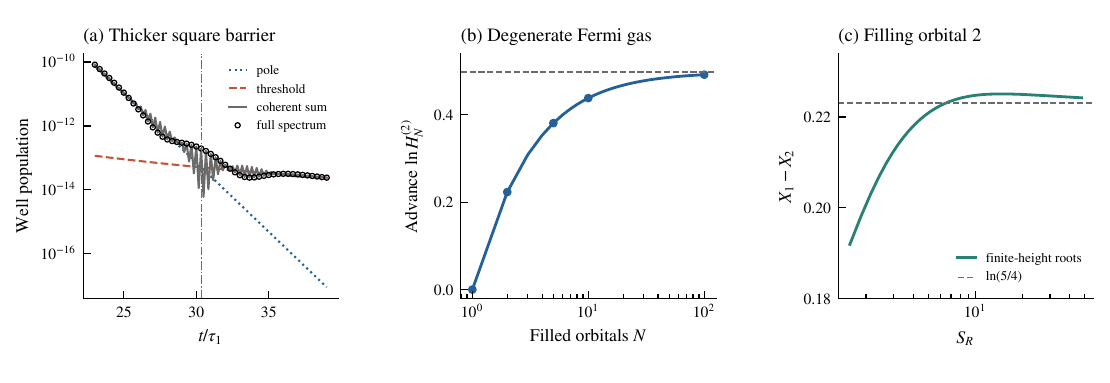}
\caption{(a) Well population for the thicker square barrier, $q=4$ and $\ell=1/2$, from integration over the full spectrum. The vertical line marks the envelope crossing. The coherent curve includes interference between the two waves. (b) Limiting advance $\ln H_N^{(2)}$ of the crossing for $N$ filled orbitals. (c) Advance $X_1-X_2$ on filling the second orbital, plotted against $S_R$. The advance follows from the envelope roots at finite height. Only panel (a) shows time evolution.}
\label{fig:sm-dynamics}
\end{figure}

\paragraph{Changing the preparation behind the same barrier.}
Figure~\ref{fig:sm-dynamics}(c) shows how filling the second orbital shifts the crossing. We repeat the calculation at the 81 heights and extend it to integer $q=25,\ldots,96$. The threshold weight increases by exactly $5/4$. At finite height the weight of the first resonance also increases, by a factor
\begin{equation}
 g_q=1+\left|\frac{J_2(z_q)}{J_1(z_q)}\right|^2,
 \qquad \frac{J_2(z_q)}{J_1(z_q)}=-\frac{1-z_q/E_1}{2(1-z_q/E_2)},
 \qquad E_2=4E_1 .
\end{equation}
Thus $X^3\ee^{-X}$ changes by a factor $(5/4)/g_q$. The two late roots give advances of $X_1-X_2=0.19192$, $0.21694$ and $0.22423$ lifetimes at $q=4$, $8$ and $96$, respectively. The limit $\ln(5/4)=0.22314$ follows from $g_q\to1$. Both crossings fall inside the window at all sampled integers $36\le q\le96$. Locating the crossings alone gives no error bound for the two-wave approximation. To check the shift independently, we evaluated both source integrals by quadrature and solved $\delta+3\ln(1-\delta/X_1)=\ln[(5/4)/g_q]$ directly for the advance $\delta$. It agrees with the difference of the roots to within $1.4\times10^{-13}$ lifetimes across all 153 samples.

\begin{figure}[!htb]
\centering
\includegraphics[width=6.7in]{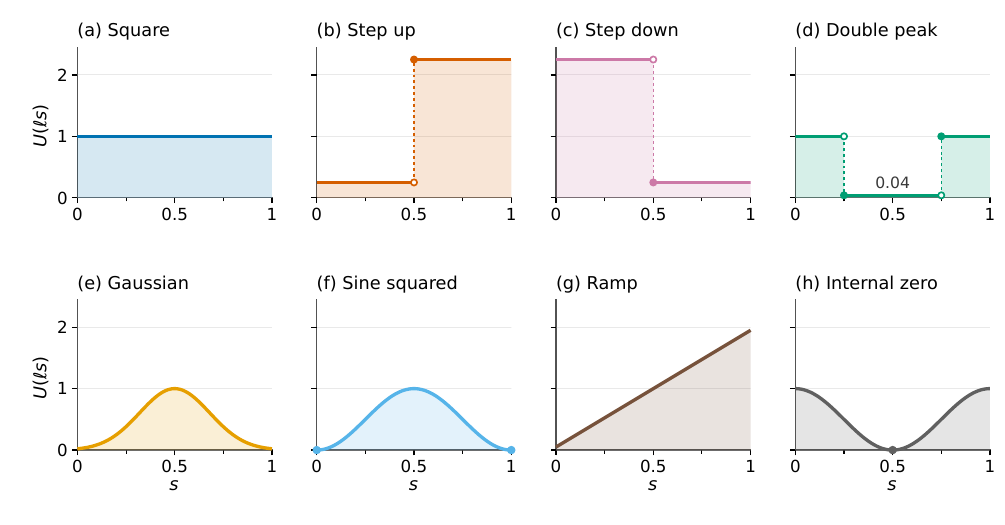}
\par\medskip
\begingroup
\renewcommand{\arraystretch}{1.48}
\begin{tabular*}{0.96\textwidth}{@{\extracolsep{\fill}}llc@{}}
\toprule
Profile & $U(\ell s)$ & $I_U$\\
\midrule
(a) Square & $1$ & $1$\\
(b) Step up & $1/4$ for $s<1/2$, \ $9/4$ otherwise & $1$\\
(c) Step down & $9/4$ for $s<1/2$, \ $1/4$ otherwise & $1$\\
(d) Double peak & $1/25$ for $1/4\le s<3/4$, \ $1$ otherwise & $3/5$\\
(e) Gaussian & $\exp[-(s-1/2)^2/(2\sigma^2)]$, \ $\sigma=0.18$ & $2\sigma\sqrt{\pi}\,\operatorname{erf}[1/(4\sigma)]$\\
(f) Sine squared & $\sin^2(\pi s)$ & $2/\pi$\\
(g) Ramp & $0.05+1.9s$ & $2(1.95^{3/2}-0.05^{3/2})/(3\cdot1.9)$\\
(h) Internal zero & $\cos^2(\pi s)$ & $2/\pi$\\
\bottomrule
\end{tabular*}
\endgroup
\caption{Barrier profiles on common axes, with their analytic forms and zero-energy action factors. At a jump, open and filled circles give the left limit and the assigned value, respectively. Filled circles in (f) and (h) mark zeros. The middle layer in (d) has height $0.04V_0$.}
\label{fig:profile-gallery}
\end{figure}

\paragraph{The three barrier profiles of Fig.~\ref{fig:crossing}(a).}
At $\ell/a=1/2$ we compare the square, double peak and truncated Gaussian [Fig.~\ref{fig:profile-gallery}(a),(d),(e)]. Write $q=\sqrt{2mV_0}/\hbar$ and set $a=1$. The square gives $S_0=q\ell$. For the double peak, the middle half has $U=1/25$, so $S_0=3q\ell/5$. At $S_0=2$ this layer is classically allowed at the resonance energy, with $0<V(x)<E_R$. The Gaussian has the same width parameter $\sigma=0.18$ as in the phase test. The ascending step provides a further check at $S_0=q\ell$. We multiply the layer matrices~(\ref{eq:square-sm}) with the layer nearest the well on the right. At complex wave number $p$ this gives
\begin{equation}
 F_q(p)=(T_{21}-\ii pT_{11})\frac{\sin p}{p}+(T_{22}-\ii pT_{12})\cos p,
 \qquad H_q^{\rm out}=p\sin p\,(T_{22}-\ii pT_{12})+\cos p\,(-T_{21}+\ii pT_{11}).
\end{equation}
For the square and ascending step, \texttt{layered\_barrier.py} samples 41 heights $4\le q\le24$ at 60 decimal digits (\texttt{layered\_barrier\_scan.csv}). We locate the first well pole by secant iteration, check the normalized Jost residual, differentiate $F_q$ and integrate the squared modulus of the resonant wave. We obtain the threshold weight from $F_q(0)$ and the crossing from Eq.~(\ref{eq:balance-sm}). For the square, the two methods agree to $3\times10^{-15}$ in relative width and $6\times10^{-14}$ lifetimes in crossing time.

\paragraph{Extended scan.}
\texttt{plot\_revision.py} adds 15 heights up to $q=600$ (\texttt{layered\_barrier\_extended\_scan.csv}). For the double peak we use the same 56 actions, $2\le S_0\le300$, with $q=10S_0/3$ (\texttt{double\_peak\_scan.csv}). We solve each added piecewise-constant case at $\lceil 2S_0/\ln10\rceil+55$ digits and repeat with 25 extra digits. We require agreement to $10^{-10}$ in $\ln(\Gamma_1/E_1)$ and to $10^{-9}$ lifetimes in $X$, with $|F_q/K_q|$ below $10^{-25}$ times the width in our units. As an independent check we track the double-peak pole from large to small $S_0$ using a scaled determinant. The largest difference is below $1.6\times10^{-12}$ lifetimes in $X$.

For the Gaussian we track the first pole from $S_0=300$ down to 2 with the scaled determinant described below (\texttt{gaussian\_scan.csv}). We represent the barrier by 4096 equal layers with midpoint heights, adjusting $q$ to match the discrete action at each point. At fixed $S_0$ we double the number of layers. For both the envelope crossing and the width prediction, the change after division by $S_0$ stays below $3.5\times10^{-7}$ across all 56 samples.

In Fig.~\ref{fig:crossing}(a), symbols mark selected crossings of the finite-height envelopes. The curves use the computed widths at all sampled heights. At $S_0=2$, $12$, $20$, $48$, $96$ and $300$, the values of $X/S_0$ are $15.17$, $12.57$, $11.86$, $11.01$, $10.60$ and $10.24$ for the square, $17.91$, $13.45$, $12.40$, $11.23$, $10.71$ and $10.28$ for the double peak, and $15.97$, $12.10$, $11.47$, $10.78$, $10.47$ and $10.19$ for the Gaussian. The first sampled actions for which $8S_0\le X\le12S_0$ are 20, 32 and 14, respectively. These stationary calculations give no error bound on the time evolution at finite height. The 81-point square scan is separate.

\paragraph{Logarithmic correction for piecewise-constant barriers.}
Across a layer of width $w$, the two zero-energy solutions grow and decay exponentially with inverse length $\kappa>0$. The transfer matrix is
\begin{equation}
 M(\kappa,w)=\begin{pmatrix}
 \cosh(\kappa w)&\sinh(\kappa w)/\kappa\\
 \kappa\sinh(\kappa w)&\cosh(\kappa w)
 \end{pmatrix}.
\end{equation}
For the square barrier, $T_q(0)=M(q,\ell)$ and
\begin{equation}
 K_q^{\rm sq}=q\sinh(q\ell)\sim\frac q2\,\ee^{S_0}.
\end{equation}
For the ascending step, $T_q(0)=M(3q/2,\ell/2)\,M(q/2,\ell/2)$. The rightmost matrix describes the layer next to the well. The lower-left entry is
\begin{equation}
 K_q^{\rm step}=\frac{3q}{2}\sinh\frac{3q\ell}4\cosh\frac{q\ell}4
 +\frac q2\cosh\frac{3q\ell}4\sinh\frac{q\ell}4
 \sim\frac q2\,\ee^{S_0}.
\end{equation}
Thus the square and the ascending step have the same leading prefactor. In physical units both satisfy $q=S_0/\ell$. Equation~(\ref{eq:width-sm}) then gives
\begin{equation}
 \frac{\Gamma_1}{E_1}\sim\frac{4\pi}{(aK_q)^2}
 \sim\frac{16\pi\ell^2}{a^2S_0^2}\,\ee^{-2S_0},\qquad
 L=\ln\frac{E_1}{\Gamma_1}=2S_0+2\ln S_0+\ln\frac{a^2}{16\pi\ell^2}+o(1).
 \label{eq:L-profiles-sm}
\end{equation}
Substituting this expression into the expansion of the late root, Eq.~(\ref{eq:five-sm}), gives
\begin{equation}
 X=10S_0+13\ln S_0+c+o(1),\qquad
 c=5\ln\frac{a^2}{16\pi\ell^2}+3\ln10+\ln\frac{96}{\pi},\qquad
 \frac{X}{S_0}=10+\frac{13\ln S_0}{S_0}+O(S_0^{-1}).
 \label{eq:thirteen-sm}
\end{equation}
For the double peak, the outer and central layers have matrices $M_o=M(q,\ell/4)$ and $M_c=M(q/5,\ell/2)$. Their product gives
\[
 K_q^{\rm peak}=(M_oM_cM_o)_{21}
 \sim \frac{q}{8}(1+5)(1+1/5)\,\ee^{S_0}
 =\frac{3S_0}{2\ell}\,\ee^{S_0},\qquad S_0=3q\ell/5 .
\]
At equal $S_0$ the exit slope for the double peak approaches three times that for the square. The width ratio tends to $1/9$, increasing $L$ by $2\ln3+o(1)$ and the constant in Eq.~(\ref{eq:thirteen-sm}) by $10\ln3$. At $\ell/a=1/2$ the predicted constants for the square and double peak are $-2.33$ and $8.66$. At $S_0=300$ we find $X-10S_0-13\ln S_0$ equal to $-2.25$ and $8.71$, respectively. The width prefactor supplies $10\ln S_0$ of the logarithmic correction and the inverse-cube tail supplies $3\ln S_0$. We use only the leading limit $X/S_0\to10$ for the Gaussian and the general class in Sec.~\ref{sec:scope}.

\paragraph{Time evolution on the real continuum.}
To check the time evolution independently of the pole and threshold calculations, \texttt{spectral\_dynamics.py} integrates Eq.~(\ref{eq:spectral-sm}) directly for square barriers. In units with $a=\hbar=2m=1$, the wave from orbital $n$ is
\begin{equation}
 u_n(t,x)=\int_0^\infty \ee^{-\ii Et}
 \frac{\sin(kx)\,I_n(k)}{\pi k [Z^2+E Y^2]}\,\dd E,
 \qquad I_n(k)=\frac{\sqrt2\,k_n}{k_n+k}\operatorname{sinc}\!\left(\frac{k-k_n}{\pi}\right),
 \label{eq:full-numerical-sm}
\end{equation}
where $\operatorname{sinc}(y)=\sin(\pi y)/(\pi y)$. The pair $(Y,Z)=T_q(E)(\sin k/k,\cos k)^{\rm T}$ gives the value and slope of the regular solution at the exit, with $Z^2+EY^2=|F_q(k)|^2$. The sinc form removes the apparent singularity at the box energy. We compute the cosine and sine transforms by weighted adaptive quadrature (QUADPACK in SciPy), splitting the range at $E=0,2,4,6,8,10,14,20,30,50,80$ and using Fourier quadrature on the remaining infinite interval. If convergence acceleration fails, we integrate one more finite interval before retrying the tail. Gauss--Legendre integration over $x$ gives the well population.

To test convergence we raise the spatial order from 16 to 24 and tighten the absolute tolerance per finite segment from $10^{-10}$ to $10^{-11}$ for the thin barrier and from $10^{-11}$ to $10^{-12}$ for the thicker one. The tolerance on the infinite interval is four times that on a finite segment. The scripts reject unresolved integration warnings. The largest relative changes are $2.3\times10^{-7}$ and $1.4\times10^{-4}$, respectively. These empirical checks give no certified bound on the oscillatory integral.

For the thin barrier in Fig.~\ref{fig:crossing}(b) of the Letter ($q=4$, $\ell=0.1$), $\Gamma_1/E_1=0.467746$ and $\mathcal D(E_1)=0.937927$. With $F_q(0)=\cosh(0.4)+4\sinh(0.4)$, Sec.~\ref{sec:threshold-sm} gives $C_1/t_1^3=0.09385$, or $13.1$ times the linewidth estimate $0.00716$. The envelopes meet at $X=12.49031$ with a common value of $4.93\times10^{-6}$, well beyond $8S_0\le X\le12S_0$ ($3.2$ to $4.8$). The transmission and linewidth estimates give $18.16$ and $15.43$ lifetimes, respectively. Of the 117 quadrature samples, Fig.~\ref{fig:crossing}(b) shows every third point. At the 69 times after equality, the largest $|P_{\rm coh}/P_{\rm full}-1|$ is $13.05\%$ for the coherent sum relative to quadrature.

The thicker barrier ($q=4$, $\ell=1/2$) illustrates the loss of signal as the resonance narrows. The envelopes cross at $30.34321$ with a common value of $5.04\times10^{-14}$. Over $23\le X\le39$ the largest sampled relative difference between the coherent sum and the full integral is about $1.68\%$. Both crossings lie outside the window of the theorem. The oscillations in the computed population arise from interference between the two waves.

\paragraph{Thermal factor.}
For Fig.~\ref{fig:crossing}(c) of the Letter we evaluate Eq.~(\ref{eq:thermalB-sm}) with 1000 orbitals, holding the chemical potential fixed at each of $\mu/E_1=2,6,20,50$ while varying the temperature over $0.1\le k_BT/E_1\le1000$. The omitted contribution to $\mathcal B$ is bounded by $\sum_{n>1000}n^{-2}<10^{-3}$. The curves connect the filled-box values in Fig.~\ref{fig:sm-dynamics}(b) to the high-temperature limit $\ln(\pi^2/6)$ of Sec.~\ref{sec:gas-sm}. The approach can be nonmonotonic.

\paragraph{A test of the tail at a nearly transparent barrier.}
A square barrier with $q^2=12$ and $\ell=0.1$ ($V_0/E_1=12/\pi^2$, $\ell/a=0.1$) has transmission $\mathcal D(E_1)\simeq0.965$ and exact threshold coefficient $d_{q,1}^2=1.9726353\times10^{-4}$. Table~\ref{tab:tail-test} compares release from the ground orbital with release from two filled orbitals, using real-axis integration (\texttt{weak\_barrier\_tail\_test.csv}).
At $\widetilde t=6$ the ratio of the two populations is within $0.001$ of $5/4$, although fewer than one in a million atoms from the ground orbital remain.
\begin{table}[!ht]
\caption{Tail at fixed height for $a=\hbar=2m=1$, $q^2=12$ and $\ell=0.1$. The populations $P_1$ and $N^{(2)}$ refer to the ground orbital alone and to the first two filled orbitals, respectively. The last two columns approach $1$ and $5/4$.}
\label{tab:tail-test}
\setlength{\tabcolsep}{8pt}
\begin{tabular}{rrrr}
\toprule
$\widetilde t$ & $P_1(t)$ & $t^3P_1/d_{q,1}^2$ & $N^{(2)}/P_1$\\
\midrule
4 & $2.98233\times10^{-6}$ & 0.96758 & 1.25239\\
6 & $9.06826\times10^{-7}$ & 0.99296 & 1.25067\\
8 & $3.83724\times10^{-7}$ & 0.99596 & 1.25038\\
12 & $1.13952\times10^{-7}$ & 0.99820 & 1.25017\\
\bottomrule
\end{tabular}
\end{table}

\FloatBarrier
\paragraph{Phase scan at fixed height.}
Calibrate the $1:4$ populations and relative phase in the closed well on separate shots. At each hold time interleave releases from $\phi_1$ and the state in Eq.~(\ref{eq:phase-sm}). Subtract backgrounds and normalize by input number. A common efficiency cancels. Linearity gives
\[
 P_{\rm inc}(t)=\frac{P_1(t)+4P_2(t)}5
 =\frac{P_\theta(t)+P_{\theta+\pi}(t)}2 .
\]
Averaging equal samples at $\pm\pi/2$ avoids resolving the weak signal at zero phase. The two probabilities have mean $P_{\rm inc}$ at every time, even when they differ. Two filled fermion orbitals give $P_1+P_2$. Section~\ref{sec:scope-controls} treats the barrier-free control and the cost of resolving the contrast.

\begin{table}[!htb]
\caption{Phase test of Fig.~\ref{fig:mirror}(c) of the Letter at finite times. All three profiles have $Q=2$ and $\ell/a=1/2$. The ratio $D=t^3P_1/C_1$ measures how closely the ground-orbital probability $P_1$ follows its asymptotic tail at the same barrier. The last row gives the long-time limits at fixed height.}
\label{tab:phase-sm}
\setlength{\tabcolsep}{5pt}
\begin{tabular}{lrrrrrrr}
\toprule
Profile & $\widetilde t$ & $P_1$ & $D$ & $P_{\theta=0}/P_1$ & $P_{\theta=\pi}/P_1$ & $P_{\rm inc}/P_1$ & $(P_1+P_2)/P_1$ \\
\midrule
Gaussian & 4 & $3.209\times10^{-6}$ & 0.8466 & $1.89\times10^{-5}$ & 0.8035 & 0.4018 & 1.2522 \\
Gaussian & 6 & $1.101\times10^{-6}$ & 0.9799 & $6.47\times10^{-5}$ & 0.8016 & 0.4008 & 1.2510 \\
Sine squared & 6 & $8.564\times10^{-7}$ & 0.9824 & $5.77\times10^{-5}$ & 0.8006 & 0.4003 & 1.2504 \\
Square & 6 & $4.983\times10^{-8}$ & 0.4602 & 0.1409 & 0.3414 & 0.2411 & 1.0514 \\
\midrule
Limit & $\infty$ & 0 & 1 & 0 & $4/5$ & $2/5$ & $5/4$ \\
\bottomrule
\end{tabular}
\end{table}

Figure~\ref{fig:profile-gallery}(a),(e),(f) shows the profiles in Table~\ref{tab:phase-sm}.

We integrate Eq.~(\ref{eq:full-numerical-sm}) for each orbital with the appropriate transfer matrix and add the complex waves before squaring. In \texttt{phase\_wide.csv}, raising the spatial order from 12 to 18 and tightening the segment tolerance from $2\times10^{-10}$ to $2\times10^{-11}$ changes $P_\theta/P_1$ by less than $3.6\times10^{-8}$ over 36 samples. Neither run produced a quadrature warning.

At $\widetilde t=4$ the Gaussian phase ratios are within $0.5\%$ of their limits even though $t^3P_1$ is $15\%$ low. At $\widetilde t=6$, $P_{\pi/4}/P_1=0.1225$, $P_{\pi/2}/P_1=0.4080$ and $P_{-\pi/2}/P_1=0.3937$ by the identity above. Averaging the opposite phases brings the ratio closer to $2/5$. At the same $V_0$ the square barrier has a different linewidth.

\paragraph{Counting requirements.}
For $^{39}$K at $a=10\,\mu{\rm m}$, $t_a=2ma^2/\hbar=0.1227$~s and $V_0/h=Q^2/(2\pi t_a)$. The Gaussian in Table~\ref{tab:phase-sm} has full width at half maximum $2\sqrt{2\ln2}\,(0.18\ell)=2.12\,\mu{\rm m}$. At $\widetilde t=6$ we predict $P_\pi=8.82\times10^{-7}$ and $P_{\theta=0}=7.12\times10^{-11}$. Small phase and amplitude errors can mask this suppression.

For $N$ ideal bosons in one orbital, product evolution gives the count generating function $(1-P+uP)^N$, mean $NP$ and variance $NP(1-P)$. For ground-state release both envelopes scale by $N$, leaving their crossing unchanged. All particles remain with probability $P_1^N$. With efficiency $\eta$ and $M$ independent releases per setting, linear error propagation for $\widehat r=\widehat P_\pi/\widehat P_1$ gives
\[
 \frac{\operatorname{var}(\widehat r)}{r^2}\simeq
 \frac{1}{MN}\left(\frac{1}{\eta P_\pi}+\frac{1}{\eta P_1}-2\right),\qquad r=P_\pi/P_1 .
\]
With $N=10^5$ atoms in total, $\eta=1$ and negligible background, $10\%$ relative precision requires about 700 releases per setting at $\widetilde t=4$ or 2042 at $\widetilde t=6$. At the latter time $P_\pi$ alone takes about 1130 releases. Each control needs its own sample.

Reducing $\ell/a$ to $0.1$ at $Q=2$ raises $P_1$ to $4.26\times10^{-5}$ at $\widetilde t=4$, with $r=0.8008$, $P_{\rm inc}/P_1=0.4005$ and $D=1.0123$. About 53 releases per setting now suffice. The Gaussian full width at half maximum falls to $0.424\,\mu{\rm m}$. For these four phase samples in \texttt{phase\_scan.csv}, the same refinement changes the ratios by less than $1.4\times10^{-9}$.

Raising $Q$ to $\sqrt{12}$ at this width and time gives $D=0.9991$, $r=0.8018$ and $P_1=1.39\times10^{-5}$. The ground-orbital population is closer to its asymptotic tail. The phase contrast changes little as the count falls by a factor of three.

Filling a second fermion orbital increases the mean count by $P_1/4$ asymptotically. Each rare count has variance equal to its mean to leading order, giving a signal-to-noise ratio of $\sqrt{MP_1}/6$ for equal independent samples. At $P_1=10^{-6}$ a three-standard-deviation separation requires about $3.24\times10^8$ releases per sample even with ideal detection.

\paragraph{Constraints on the atomic implementation.}
Few-fermion preparations~\cite{serwane2011,zurn2012} and tunable optical barriers for a nearly noninteracting $^{39}$K condensate~\cite{eid2024} supply individual elements of the protocol. Attractive interactions modify few-fermion escape~\cite{zurn2012,zurn13}. In a condensate, a population-dependent rate can itself produce nonexponential decay~\cite{potnis17}. Thermal and interaction energies should lie well below the transverse spacing. Check sensitivity to the opening time, transverse excitation, three-body loss, longitudinal gradients, phase drift and leakage through the wall.

Far from a confinement-induced resonance, a weakly interacting gas has $g_{\rm 1D}\simeq2\hbar\omega_\perp a_s$~\cite{Olshanii1998}. The peak density $2N/a$ in the ground orbital gives an interaction scale $4\hbar\omega_\perp |a_s|N/a$. For $\omega_\perp/(2\pi)=120$~Hz, $\Gamma_1/E_1=0.3$ and $a=10\,\mu{\rm m}$, keeping this scale below $0.1\Gamma_1$ requires $|a_s|\lesssim0.0015$ Bohr radii for $10^5$ atoms per well. For $10^3$, $10^4$ and $10^6$ atoms the corresponding values are $0.15$, $0.015$ and $0.00015$ Bohr radii. This contact estimate favors dilute, independently calibrated wells. It gives no bound on the linewidth shift. Near the $^{39}$K zero crossing, magnetic dipoles can still cause dephasing~\cite{fattori08,eid2024}. Check how the linewidth and phase contrast vary with density and field orientation.

\clearpage
\paragraph{Barrier shapes and action calibration.}
Figure~\ref{fig:profile-gallery} shows the eight profiles. With $s=(x-a)/\ell$ increasing toward the exterior, $V(x)=V_0 U(\ell s)$ on $0\le s\le1$ and vanishes elsewhere. The scale $V_0$ can differ from the peak. We define
\[
 I_U=\int_0^1\!\sqrt{U(\ell s)}\,\dd s,\qquad
 S_0=Q\,\frac{\ell}{a}\,I_U,\qquad Q=\frac{a\sqrt{2mV_0}}{\hbar}.
\]

Each profile has positive integral on every subinterval of nonzero length. We use exact layers for (a)--(d) and midpoint layers for (e)--(h), including in $I_U$. In Fig.~\ref{fig:crossing}(a) of the Letter we match $S_0$ at fixed width, so $V_0\propto I_U^{-2}$. The double peak and Gaussian require $25/9$ and about $2.72$ times the square height. Table~\ref{tab:phase-sm} fixes $V_0$ and Table~\ref{tab:robust-sm} matches linewidths.

Reversing (b) into (c) at fixed $Q$ gives $T_{\rm rev}=\Sigma T^{-1}\Sigma$ with $\Sigma=\operatorname{diag}(1,-1)$, since reflection reverses derivatives. This swaps $T_{11}$ and $T_{22}$ while preserving both off-diagonal entries and $\mathcal D(E)$ at every energy. The tail coefficients satisfy $C_\uparrow/C_\downarrow=[(aK+T_{11})/(aK+T_{22})]^4=0.5741$ at $Q=4$, $\ell/a=1/2$, using the ascending matrix at zero energy. The corresponding $\Gamma_1/E_1$ values are $0.01497$ and $0.02812$. This isolates the reflection phase at fixed transmission.
\clearpage
\paragraph{Robustness to barrier shape at matched linewidth.}
How well does matching the linewidth suppress the dependence on barrier shape? For each profile we tune $Q$ on the first well branch to the same $g=\Gamma_1/E_1$. For the ground orbital define
\[
 \mathcal R=\frac{96C_1}{\pi t_1^3g^2},\qquad
 X_\times^3\ee^{-X_\times}=\frac\pi{96}g^5\frac{\mathcal R}{A_1^2},
 \qquad H(X_{\rm width})-H(X_\times)=\ln(\mathcal R/A_1^2),\quad H(X)=X-3\ln X.
\]
Here $A_1$ is the norm of the ground-orbital pole contribution. We take both roots above three. The width prediction sets $\mathcal R/A_1^2=1$. Subtracting the two logarithmic equations gives the last identity. By the mean value theorem,
\[
 \Delta X=X_{\rm width}-X_\times
 =\frac{\ln(\mathcal R/A_1^2)}{1-3/\xi},
 \qquad \min(X_\times,X_{\rm width})\le\xi\le\max(X_\times,X_{\rm width}).
\]
When both late roots are well above three, the shift in lifetimes is close to $\ln(\mathcal R/A_1^2)$. Sensitivity to the envelope weights increases as the roots merge at three.

\begin{table}[!htb]
\caption{Robustness at $g=0.3$ and $\ell/a=0.1$. We adjust $Q$ separately for each profile. The width predicts the same crossing $X_{\rm width}=18.133$ for all eight. Each envelope has value $P_\times$ at the computed crossing.}
\label{tab:robust-sm}
\setlength{\tabcolsep}{9pt}
\begin{tabular}{lrrrr}
\toprule
Profile & $Q$ & $\mathcal R$ & $X_\times$ & $10^7P_\times$ \\
\midrule
Square & 5.254 & 6.652 & 15.916 & 1.312 \\
Ascending step & 4.583 & 7.645 & 15.708 & 1.569 \\
Descending step & 4.863 & 5.937 & 16.093 & 1.133 \\
Double peak & 7.274 & 6.527 & 15.937 & 1.282 \\
Gaussian & 7.888 & 6.770 & 15.897 & 1.340 \\
Sine squared & 7.469 & 6.766 & 15.897 & 1.339 \\
Ramp & 5.145 & 7.412 & 15.754 & 1.508 \\
Internal zero & 7.416 & 6.542 & 15.934 & 1.286 \\
\bottomrule
\end{tabular}
\end{table}

The crossings in Table~\ref{tab:robust-sm} span only $0.385$ lifetimes despite $\mathcal R=5.94$--$7.65$. The logarithmic dependence on $\mathcal R/A_1^2$ narrows the spread, masking a common timing bias. At $g=0.01$ and the same $\ell/a$, all eight timing errors fall below $0.46$ lifetimes. At this linewidth $P_\times<10^{-16}$.

\begin{figure}[!htb]
\centering\includegraphics[width=0.93\textwidth]{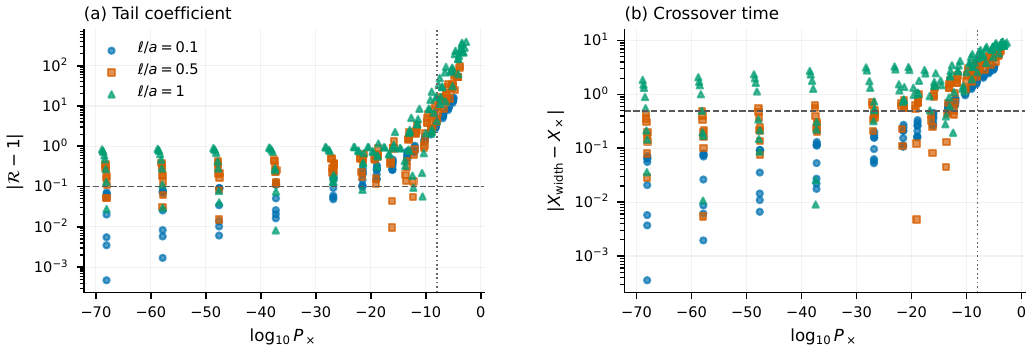}
\caption{Barrier shape, prediction error and available signal. For 381 cases with positive resonance energy we compare the linewidth predictions with (a) the tail coefficient and (b) the crossing time. The horizontal axis gives the value of one envelope at the crossing. Points come from stationary calculations. Dotted and dashed lines mark illustrative signal and error levels.}
\label{fig:sm-tradeoff}
\end{figure}

Figure~\ref{fig:sm-tradeoff} uses 16 target widths from $10^{-12}$ to $0.5$ per profile at $\ell/a=0.1,0.5,1$. Three of 384 cases reach $E_R\le0$ at $\ell/a=1$, $g=0.5$ (ascending step, double peak and internal zero). We retain these cases in \texttt{matched\_scan.csv} and exclude them from the figure. None of the 84 cases with $P_\times\ge10^{-8}$ satisfies $|\mathcal R-1|\le0.1$ or $|\Delta X|\le0.5$. These illustrative cuts impose no detection limit.

Among those 84 cases the smallest $|\Delta X|$ is 2.040. Even the brightest case meeting the tail criterion in Table~\ref{tab:signal-cuts} misses the crossing by 1.433 lifetimes because the pole weight also matters.

\begin{table}[!htb]
\centering
\caption{Largest value of one envelope at the crossing for each accuracy criterion. The sample comprises 381 cases with positive resonance energy, each specified by a profile, barrier width and linewidth.}
\label{tab:signal-cuts}
\setlength{\tabcolsep}{8pt}
\begin{tabular}{lrrlrr}
\toprule
Criterion & Cases & Maximum $P_\times$ & Profile & $\ell/a$ & $g$\\
\midrule
$|\mathcal R-1|\le0.1$ & 51 & $2.504\times10^{-11}$ & Internal zero & 1 & 0.1\\
$|\Delta X|\le1$ & 182 & $5.704\times10^{-11}$ & Descending step & 0.1 & 0.1\\
$|\Delta X|\le0.5$ & 132 & $4.911\times10^{-13}$ & Double peak & 0.5 & 0.05\\
\bottomrule
\end{tabular}
\end{table}

\begin{figure}[!htb]
\centering
\includegraphics[width=6.4in]{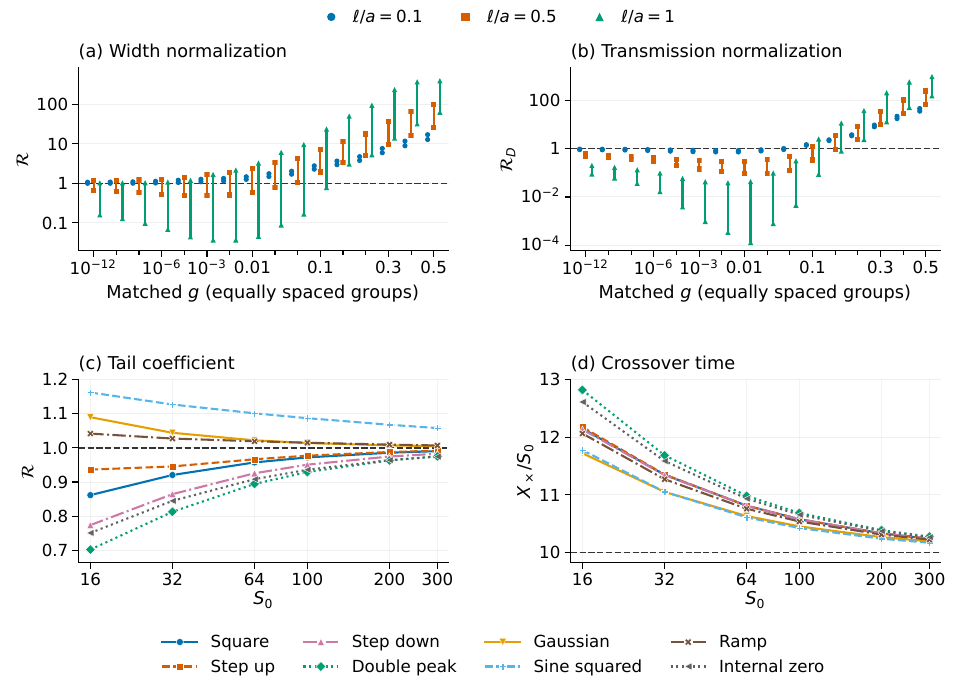}
\caption{Finite-height corrections and approach to the opaque limit. (a),(b) Vertical segments span the profiles at each matched $g$. The 16 groups are equally spaced, with offsets to distinguish the three widths. Each range covers eight profiles except at $g=0.5$, $\ell/a=1$, where five have $E_R>0$. (c),(d) First-order calculations for narrow resonances at $\ell/a=0.5$ for each fixed profile. Lines connect sampled actions. Black dashed lines indicate the limits.}
\label{fig:profile-tests}
\end{figure}

\paragraph{Changing the barrier width.}
For the ground orbital, compare the exact result in Sec.~\ref{sec:threshold-sm} with estimates from the width and transmission,
\[
 \frac{C_1}{t_1^3}=\frac{\pi^3}{6 F_q(0)^4},\qquad
 \mathcal R=\frac{16\pi^2}{g^2 F_q(0)^4},\qquad
 \mathcal R_D=\frac{96\pi C_1}{t_1^3\mathcal D_1^2}
 =\mathcal R\left(\frac{\pi g}{\mathcal D_1}\right)^2 .
\]
Both ratios tend to unity at fixed geometry as the barrier rises. At finite height they test the accuracy of $g\simeq\mathcal D_1/\pi$ [Fig.~\ref{fig:profile-tests}(a),(b)].

At $g=0.3$, increasing $\ell/a$ from 0.1 to 0.5 and 1 broadens the range of $\mathcal R$ from $5.94$--$7.65$ to $9.55$--$36.48$ and $13.99$--$235.03$. At $\ell/a=1$ the crossings span $9.16$--$14.26$ lifetimes. Even $g=10^{-12}$ gives $\mathcal R=0.160$--$1.028$ and $\mathcal R_D=0.089$--$0.202$ here. For the double peak, with the smallest $\mathcal R$, the width prediction is early by 1.86 lifetimes. A small linewidth alone gives no uniform accuracy.

\paragraph{Raising each fixed profile.}
At $\ell/a=0.5$ we compare profiles at equal $S_0$ [Fig.~\ref{fig:profile-tests}(c),(d)]. From $S_0=16$ to 300, the range of $\mathcal R$ contracts from $0.702$--$1.162$ to $0.974$--$1.058$ and that of $X_\times/S_0$ from $11.72$--$12.82$ to $10.17$--$10.28$. These estimates use stationary data.

\paragraph{Stationary calculation and checks.}
Set $a=1$ and write $A,B,C,D$ for the entries of $\ee^{-S_0}T(p^2)$ in row order. For each layer of dimensionless width $h_j$ we scale its matrix by $\exp(-Q\sqrt{U_j}h_j)$, with $S_0=Q\sum_j\sqrt{U_j}h_j$. Using the exact determinant $\ee^{-2S_0}$ for $AD-BC$ avoids subtracting two nearly equal terms. Near the first branch the outgoing condition reduces to
\[
 f(p)=\frac{\sin p}{p}+
 \frac{DC+p^2BA+\ii p\,\ee^{-2S_0}}{C^2+p^2 A^2}\cos p=0,
 \qquad \beta=\frac{2P}{\cos P\, f'(P)} .
\]
Here $P$ is the chosen root and $C^2+p^2A^2\ne0$ near $P$. The normalization of $f$ differs from that in Eq.~(\ref{eq:reduced-sm}). With this choice of $\beta$ we evaluate the norm in Eq.~(\ref{eq:numerical-residue-sm}) using
\[
  \int_0^1|\sin(Px)|^2\,\dd x=\frac12\left[\frac{\sinh(2v)}{2v}-\frac{\sin(2r)}{2r}\right],
  \qquad P=r+\ii v .
\]
Starting at large $Q$, we track the first pole by Newton iteration with a finite-difference derivative. Bracketing the target $g$ fixes $Q$. We use $H$ to find the late root without underflow.

We treat piecewise-constant barriers layer by layer and approximate the four smooth profiles by 256 midpoint layers. The maximum relative linewidth mismatch is $4.55\times10^{-12}$ and the largest absolute residual in the logarithmic balance is $2.31\times10^{-13}$. At fixed $Q$, refining to 1024 layers changes $X_\times$ by at most $0.00133$ lifetimes over 192 cases. In 36 checks by direct integration of the transfer equation, the relative changes in $g$ and $\mathcal R$ stayed below $4.1\times10^{-5}$ and $6.6\times10^{-5}$. Checks with 75-digit transfer matrices for 48 piecewise-constant cases gave differences below $1.1\times10^{-13}$. Establishing whether a broad resonance is isolated requires a separate analysis.

In a separate scan of all eight profiles at large action, let $f_r(p)=\operatorname{Re}f(p)$ for real $p$. We expand about the last real zero $p_0$ of $f_r$ below $\pi$. The first-order imaginary shift gives
\[
 \ln g\simeq -2S_0+
 \ln\!\left[\frac{4p_0^2|\cos p_0|}
 {\pi^2 |f_r'(p_0)| (C^2+p_0^2 A^2)}\right] ,
\]
where we evaluate the matrix at $p_0$. We use $f_r'$ for the pole weight at the real root. In 24 comparisons with complex roots at $S_0=16,32,64$, the largest absolute differences in $X_\times$ and $\ln g$ are about $7.33\times10^{-12}$ and $2.40\times10^{-12}$. The 48-point scan uses 1024 layers for smooth profiles. Refining those 24 points to 4096 layers at fixed $S_0$ changes $\mathcal R$ by less than $7.5\times10^{-6}$ in relative terms and $X_\times$ by less than 0.00252 lifetimes. For all three profiles in Fig.~\ref{fig:crossing}(a) of the Letter we solve for complex poles at all 56 actions.

\paragraph{A distinct limit for thin barriers.}
With $y=x/a$, decrease $d=\ell/a$ at fixed integrated strength $\lambda=Q^2 d\int_0^1 U(\ell s)\,\dd s$ and fixed shape as a function of $s=(y-1)/d$. Write $v=\partial_y\psi$. The scaled equation gives $\partial_s\psi=d\,v$ and $\partial_sv=d[Q^2U(\ell s)-p^2]\psi$ for bounded $p$. The integral of the matrix norm stays bounded, so bounded initial data give $\psi(s)=\psi_{\rm in}+O(d)$, where $\psi_{\rm in}$ is the value at $x=a$. Integrating across the layer gives a derivative jump of $\lambda\psi_{\rm in}+O(d)$, recovering the point barrier of Sec.~\ref{sec:crossing-sm}. In this limit $S_0\propto\sqrt d\to0$.

In a separate test at matched $g=0.3$, reducing $d$ from 0.1 to 0.01 narrows the range of $\mathcal R$ to $5.074$--$5.206$ and that of $X_\times$ to $16.292$--$16.329$. On the matched branch the point barrier gives $\mathcal R_\delta=16\pi^2/[g^2(1+\lambda)^4]\simeq4.978$ and $X_\times\simeq16.356$. Agreement among profiles can thus reflect the thin-barrier limit at finite strength.

\paragraph{Real-axis checks for the eight profiles.}
For each of the 32 cases, we evaluate Eq.~(\ref{eq:full-numerical-sm}) at $4\tau_1$ and $8\tau_1$ as well as at the three times in Table~\ref{tab:two-wave-check}. The three traces use 50 times each. We split the integral at $0,0.1,1,2,4,6,8,10,14,20,30,50$ and, within the finite range, at the real resonance energy, the first three box levels and the barrier maximum. Beyond $\max(80,Q^2\max U+20)$ we integrate the Fourier tail to infinity. The two runs use weighted sine and cosine quadratures with absolute tolerances per segment of $2\times10^{-10}$ and $2\times10^{-11}$ and spatial Gauss--Legendre orders of 12 and 18, respectively.

Repeating the flagged sparse samples with 24 nodes and tolerance $8\times10^{-12}$ resolves two warnings from the coarse run. We omit the ascending step at the crossing in the first row of Table~\ref{tab:two-wave-check} and the dense square sample at $t/\tau_1=9.655079$, both at $\ell/a=0.1$, $g=0.3$. Their stationary envelopes are unaffected. Of the 160 sparse pairs, 157 have no warnings in either run. For these pairs the largest relative changes in $P_1$ and $P_f$ are $7.02\times10^{-6}$ and $3.01\times10^{-5}$. For the 168 narrow and 36 wide phase samples the corresponding changes in $P_\theta$ are below $2.01\times10^{-5}$ and $2.06\times10^{-6}$. The check accompanying Table~\ref{tab:phase-sm} concerns ratios to $P_1$.

\begin{figure}[!htb]
\centering
\includegraphics[width=6.75in]{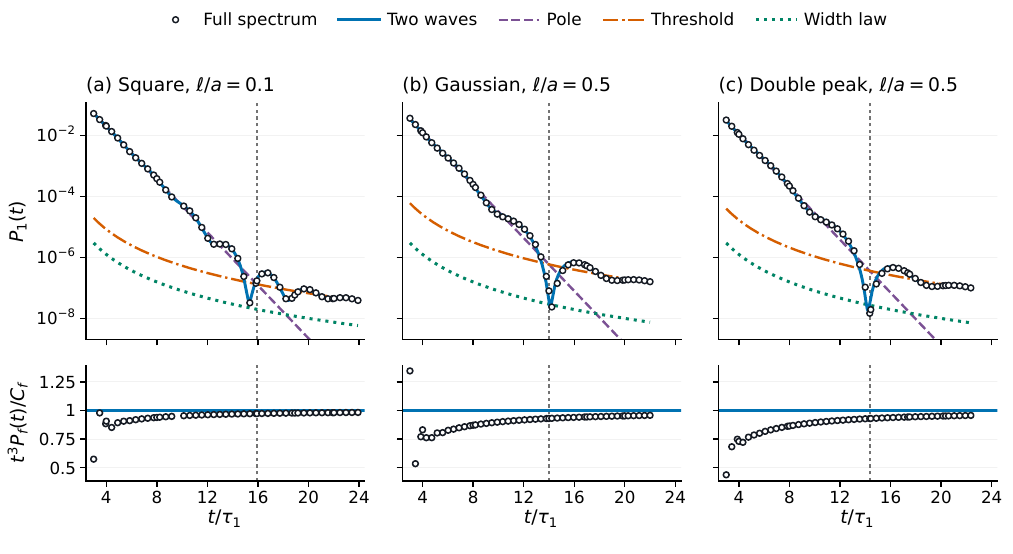}
\caption{Ground-state release at $g=0.3$. The top row compares full-spectrum quadrature (circles), the coherent two-wave sum, the separate finite-height envelopes and the width prediction for the threshold term alone. Vertical lines mark envelope crossings in the whole well. The bottom row projects the same integrals onto the mode $f$ orthogonal to the first pole, defined below. The horizontal line marks the fixed-height limit $t^3P_f/C_f\to1$. Both rows omit one flagged point in (a).}
\label{fig:time-traces}
\end{figure}

\paragraph{Counts near envelope equality.}
The minima in Fig.~\ref{fig:time-traces} depend on phase. At equality the count can fall below either envelope.

At equality for the sine-squared barrier in the last row of Table~\ref{tab:two-wave-check}, $P_{\rm full}=1.974\times10^{-6}$ and $P_{\rm lead}=1.248\times10^{-5}$. The discrepancy is $532\%$ relative to $P_{\rm full}$ or $84.2\%$ relative to $P_{\rm lead}$ as in Eq.~(\ref{eq:relative-sm}). The sampled maxima give no bound between samples.
\clearpage

\begin{table}[!htb]
\caption{Largest relative difference $|P_{\rm lead}-P_{\rm full}|/P_{\rm full}$ across profiles, with time measured from each profile's own envelope crossing. Here $P_{\rm full}$ is the full-spectrum quadrature and $P_{\rm lead}$ the coherent two-wave sum. The theorem in Eq.~(\ref{eq:relative-sm}) uses $P_{\rm lead}$ in the denominator. The first entry covers seven profiles and all others cover eight.}
\label{tab:two-wave-check}
\centering
\setlength{\tabcolsep}{12pt}
\begin{tabular}{rrrrr}
\toprule
$\ell/a$ & $g$ & $t_\times$ & $t_\times+3\tau_1$ & $t_\times+6\tau_1$\\
\midrule
0.1 & 0.3 & 22.605\% & 5.542\% & 1.416\%\\
0.5 & 0.1 & 11.117\% & 1.308\% & 0.398\%\\
0.5 & 0.3 & 109.216\% & 6.917\% & 5.450\%\\
0.5 & 0.5 & 532.346\% & 33.419\% & 10.287\%\\
\bottomrule
\end{tabular}
\end{table}

\paragraph{Independent calibration and a test at matched linewidth.}
Calibrate the energy scale from the closed well, where ideally $E_2-E_1=3E_1$. Check that the exterior threshold coincides with the well floor and that the barrier retains its shape and width as its height changes. Measure $\Gamma_1$ by spectroscopy or from ground-state decay dominated by the first pole, correcting for extra broadening. A mixed gas can give a different decay slope. Before inspecting the late counts, record the predicted coefficient and its first-order calibration error,
\[
 C_{\rm width}=\frac{\pi\hbar^3\Gamma_1^2}{96E_1^5},\qquad
 \frac{\delta C_{\rm width}}{C_{\rm width}}\simeq
 2\frac{\delta\Gamma_1}{\Gamma_1}-5\frac{\delta E_1}{E_1}.
\]
A $1\%$ bias in $E_1$ alone shifts the prediction by about $5\%$. Extract $C_1$ from a plateau in $t^3P_1(t)$ measured at several hold times. Vary the fit interval and monitor background, losses and reflected waves. For each profile, test whether $\mathcal R$ tends to unity as $g$ decreases. Comparing profiles at only one $g$ can miss a common bias (Table~\ref{tab:robust-sm}). To predict the finite-height crossing, determine $A_1^2$ from the pole regime and $C_1$ from the low-energy scattering data in Sec.~\ref{sec:threshold-sm}. Testing $X/S_R\to10$ also requires the potential and the resonance energy.

\paragraph{Choosing a well size and a counting time.}
For rare independent counts the signal-to-noise ratio $\sqrt{MN\eta P(t)}$ grows as $\sqrt N$. Halving $a$ at fixed $Q$ and $\ell/a$ cuts $t_\times$ by a factor of four and quadruples $V_0$, leaving $P_\times$ unchanged (Table~\ref{tab:atomic-cost}).

\begin{table}[!ht]
\caption{Ground-state release of $^{39}$K at matched linewidth, with $t_\times=X_\times t_1/g$. The last column estimates the number of independent releases needed to measure a single fraction to $10\%$ relative precision, assuming $10^5$ atoms per release, unit efficiency, negligible background and $P=P_\times$.}
\label{tab:atomic-cost}
\centering
\setlength{\tabcolsep}{6pt}
\begin{tabular}{lrrrrrrr}
\toprule
Profile & $\ell/a$ & $g$ & $a$ ($\mu$m) & $V_0/h$ (Hz) & $t_\times$ (s) & $P_\times$ & Releases \\
\midrule
Square & 0.1 & 0.3 & 10 & 35.80 & 0.660 & $1.312\times10^{-7}$ & $7.62\times10^3$\\
Gaussian & 0.5 & 0.3 & 5 & 35.38 & 0.145 & $5.856\times10^{-7}$ & $1.71\times10^3$\\
Gaussian & 0.5 & 0.3 & 10 & 8.85 & 0.580 & $5.856\times10^{-7}$ & $1.71\times10^3$\\
Square & 0.5 & 0.1 & 5 & 45.17 & 0.707 & $8.755\times10^{-11}$ & $1.14\times10^7$\\
\bottomrule
\end{tabular}
\end{table}

For the Gaussian, quadrature gives $P_1(t_\times)=7.96\times10^{-8}$ [Fig.~\ref{fig:time-traces}(b)]. At either well size, interference raises the estimate from 1708 to about $1.26\times10^4$ releases. Resolving both envelopes requires several hold times.

Waiting longer can improve the count. At $a=10\,\mu{\rm m}$ the Gaussian envelopes cross at $0.580$~s. Three lifetimes later, at $0.704$~s, the calculated fraction rises to $5.27\times10^{-7}$, requiring about 1900 releases under the same assumptions. By $0.829$~s it falls to $1.81\times10^{-7}$. Sampling these times probes interference near the crossing. Finding the threshold plateau requires a separate scan at later times.

\paragraph{Continuous optical realization.}
For a weak index modulation independent of propagation distance, the scalar paraxial field obeys~\cite{MarteStenholm1997}
\[
 \ii\partial_z\mathcal E=
 \left[-\frac{1}{2k_b}\partial_x^2-k_0\Delta n(x)\right]\mathcal E,
 \qquad k_0=2\pi/\lambda_{\rm vac},\quad k_b=n_bk_0 .
\]
Two mirror-symmetric index depressions form an even potential. Launch the odd field $\mathcal E(x,0)=\operatorname{sgn}(x)\psi(|x|)/\sqrt2$. This extension preserves the norm and maps the Dirichlet operator domain onto the odd full-line domain. The field is continuous at the origin because it vanishes there, and the derivatives from the two sides agree. Reflection symmetry preserves the node. In this scalar model, the fraction of input power in $[-a,a]$ therefore equals the well probability. The continuous transverse spectrum avoids the upper band edge of a tight-binding array~\cite{crespi2019}.

The optical scales are $z=2k_ba^2\widetilde t$ and $|\Delta n|_0=Q^2/(2k_bk_0a^2)$. For $a=10\,\mu{\rm m}$, $n_b=1.45$ and $\lambda_{\rm vac}=780$~nm, the Gaussian phase test at $Q=2$ requires $|\Delta n|_0=2.13\times10^{-4}$ and propagation lengths of $9.34$ and $14.02$~mm. Compare devices of calibrated length, correct independently for uniform attenuation and monitor parity leakage, stray light and reflections from finite boundaries.

Raising the Gaussian to $Q=2.612$ at $\ell/a=0.5$ gives $g=0.3$ and $|\Delta n|_0=3.62\times10^{-4}$. At $z_\times=11.04$~mm each envelope accounts for $5.86\times10^{-7}$ of the input power, corresponding to $-10\log_{10}P_\times=62.32$~dB. For square barriers at $(\ell/a,g)=(0.1,0.3)$ and $(0.5,0.1)$ the crossing lengths are $12.56$ and $53.85$~mm, with single-envelope ratios of $68.82$ and $100.58$~dB, respectively.

With $1$~mW at 780~nm, about $3.93\times10^4$ photons would be detected in 1~s at a fractional signal of $10^{-10}$ and an efficiency of $10\%$. For $10\%$ accuracy the residual background should then be well below $10^{-11}$ of the input. Mode-dependent losses and parity errors can limit contrast even at high photon counts.

\paragraph{Coherent rejection of the first pole.}
A coherent detector can reject the first pole if its complex profile $v_R=R_1/\norm{R_1}$ is calibrated independently. In the well $0<x<a$, set $h(x)=x$ and choose $f$ as the normalized component of $h$ orthogonal to $v_R$. This projection removes the pole from $P_f(t)=|\langle f,\psi(t)\rangle_W|^2$. Since the threshold wave in Eq.~(\ref{eq:tail-sm}) is proportional to $h$,
\[
 C_f=\lim_{t\to\infty}t^3P_f(t),\qquad
 \frac{C_f}{C_1}=1-\frac{|\langle v_R,h\rangle_W|^2}{\norm{h}^2}
 \longrightarrow 1-\frac{6}{\pi^2}.
\]
In the last step we used $v_R\to\phi_1$ up to a phase as the barrier rises. This projection requires coherent detection because the overlap depends on the relative phase across the well.

For the eight barriers of Table~\ref{tab:robust-sm}, the retained fractions $C_f/C_1$ range from $0.104$ to $0.131$. At $8\tau_1$, before any of the eight crossings, quadrature gives $10^7P_f$ between $1.116$ and $1.158$, with $P_f/(C_f/t^3)$ between $0.9344$ and $0.9448$. Refinement changes $P_f$ by less than $2.1\times10^{-7}$ in relative terms and produces no warnings.

A residual overlap $\delta$ with $v_R$ leaks an amplitude $\delta\sqrt{P_{\rm pole}}$ into the detector. In the worst case the leakage interferes constructively. To keep the resulting intensity bias below $10\%$ of $C_f/t^3$ requires $\delta\le(\sqrt{1.1}-1)\sqrt{C_f/(t^3P_{\rm pole})}$, or $8.94\times10^{-4}$ for the square barrier. At $4\tau_1$ the same barrier gives $P_f=8.76\times10^{-7}$, with a tighter tolerance of $\delta\le3.42\times10^{-4}$. The eight ratios $t^3P_f/C_f$ then span $0.811$ to $0.916$. The larger signal at earlier times requires tighter mode control. The moving-window theorem gives no early-time guarantee for this projection.

\clearpage
\paragraph{Locating the crossing with two spatial regions.}
The count can oscillate many times as the envelopes pass through equality. Its period uses the pole energy measured from threshold. The replacement $E_R\mapsto E_1$ in the phase incurs an accumulated error $|E_1-E_R|t_w$, which can be appreciable. The two profiles in Fig.~\ref{fig:mirror}(b) of the Letter let us locate the crossing without an absolute phase reference. For the fixed diagonal occupations of Sec.~\ref{sec:window-sm}, set $D=(a/2,a)$ and average the mean count $N_D$ over a period $T_b=2\pi/E_R$ centered on $t$. Use the same times and weights for the full well. In our units,
\[
 \overline N_D(t)=\frac{1}{T_b}\int_{-T_b/2}^{T_b/2}
 \sum_n w_n\norm{\mathbf1_D u_{q,n}(t+s)}^2\,\dd s,\qquad
 f_D(t)=\frac{\overline N_D(t)}{\overline N_W(t)} .
\]
This prescription pools counts before division. Averaging the instantaneous fractions would give disproportionate weight to times of destructive interference.

Write $u=\Gamma_q(t-t_w)$ for the offset in lifetimes. Uniformly for bounded $u$, the entire averaging interval eventually lies in $I_q$. Since restriction to $D$ is a contraction, Eqs.~(\ref{eq:wave-relative-sm}) and~(\ref{eq:number-bound-sm}) give an absolute error $o(P_\times)$ for either count. Indeed, the squared wave error is $o(P_\times)$ and both leading norms squared, summed with weights, are $O(P_\times)$. The pole and threshold envelopes at $t$ in units of $P_\times$ are $\ee^{-u}$ and $(1+u/X_w)^{-3}$. They vary by $o(1)$ in these units over $T_b$ since $\Gamma_q T_b\to0$. Freezing them leaves a cross term whose integral over the period vanishes. All first-pole profiles are proportional to $\sin(P_q x)$ and all threshold profiles to $x$. Thus
\[
 p_D=\frac{\int_D|\sin(P_qx)|^2\,\dd x}{\int_W|\sin(P_qx)|^2\,\dd x}\longrightarrow\frac12,
 \qquad f_D(t)=\frac{p_D\,r+7/8}{r+1}+o(1),\qquad
 r=\ee^{-u}(1+u/X_w)^3 .
\]
The limiting curve rises strictly from $1/2$ to $7/8$. By continuity there is a solution of $f_D=11/16$ in any fixed interval of offsets straddling zero for sufficiently large $q$. Every such solution lies within $o(\tau_q)$ of $t_w$ by uniform convergence on that interval. This local statement requires neither global monotonicity nor a bound on the derivative.

\paragraph{Finite-height check.}
At finite height the intermediate exponential regime can calibrate $p_D$ if a single pole dominates. The midpoint $(p_D+7/8)/2$ still assumes nearly constant envelopes over $T_b$. For ground-state release at $Q=4$, the following values use exact pole and threshold weights to set the central time and real-energy quadrature to compute the counts.
\[
\begin{array}{c c c c c c}
 \ell/a&T_b/\tau_q&p_D&(p_D+7/8)/2& f_D(t_w)&\overline N_W(t_w)\\ \hline
 0.5&0.318&0.68849&0.78175&0.78148&1.01\times10^{-13}\\
 0.1&5.712&0.74062&0.80781&0.75612&1.30\times10^{-5}
\end{array}
\]
For the wider barrier [Fig.~\ref{fig:sm-dynamics}(a)] the pole alone already exceeds $11/16$. The calibrated midpoint works well there. The thinner barrier [Fig.~\ref{fig:crossing}(b) of the Letter] gives a brighter signal with rapidly varying envelopes. We repeated the calculation for two filled orbitals at each width. For both preparations at $u=0,\pm1,\pm2$, increasing the Gauss orders from 8 to 14 per half well and 10 to 18 per period and tightening the energy tolerance tenfold changed $f_D$ by less than $2.1\times10^{-8}$.

For the optical parameters above, the wider barrier requires a scan over $2.41$~mm around $z_\times=230$~mm at a mean signal about $130$~dB below the input. The thinner barrier requires $2.89$~mm around $6.32$~mm at $49$~dB. Sum both bands $a/2<|x|<a$ in the numerator. A common constant efficiency cancels. Relative gains, nonuniform loss and additive backgrounds require independent calibration.

\paragraph{Two optical ports resolve the crossing without averaging.}
The pole mode $v_R$ and the threshold mode $\widehat h=h/\norm{h}$, $h(x)=x$, are nonorthogonal. Let $\Pi_R,\Pi_h$ be their projectors and $d_\perp=(1-|\langle v_R,\widehat h\rangle|^2)^{1/2}$. The operator $Z=(\Pi_R-\Pi_h)/d_\perp$ has eigenvalues $+1,-1$ on their span and vanishes on its orthogonal complement. Sort the two orthogonal eigenmodes into separate ports. Let $N_\pm$ be their powers in units of incident power, or the corresponding mean particle counts. Since $\langle v_R,Z\widehat h\rangle=0$ and the expectations in $v_R,\widehat h$ are $d_\perp,-d_\perp$, respectively,
\[
 \frac{N_+(t)-N_-(t)}{P_\times}
 =d_\perp\big[\ee^{-u}-(1+u/X_w)^{-3}\big]+o(1).
\]
Subtracting the powers cancels the identical interference terms. The difference changes sign at envelope equality even if the envelopes vary appreciably during a period. In the two-wave model the remainder is zero at any height admitting a late crossing. For the exact evolution Eq.~(\ref{eq:wave-relative-sm}) controls it uniformly for bounded $u$ as the barrier rises, since $\|Z\|=1$.

For each barrier, measure the amplitude and phase of the field where one pole dominates, or infer $v_R$ from an independently measured complex resonance energy. Program a coherent mode sorter~\cite{defienne20} for the odd extensions of the two eigenmodes on $[-a,a]$. Use each eigenmode in turn to check gains and leakage. Label the port favored by $v_R$ as $+$. An intensity mask alone is insufficient. Section~\ref{sec:scope-controls} tests the sign change numerically.

\FloatBarrier
\clearpage
\section{From the results to their proofs and Lean declarations}
\label{sec:formal-map}

\subsection*{AI-assisted mathematics for physics}
\label{sec:ai-method}
The square-barrier calculation in Ref.~\cite{fmt2025} compared the pole and threshold contributions to a propagator. As the barrier rises at fixed width, the threshold amplitude relative to the pole is exponentially small in the action. Keeping this factor changes the leading estimate for the crossing from $6S_R$ to $10S_R$ lifetimes (Sec.~\ref{sec:crossing-sm}). This suggested a conjecture for ground-state release. As the height increases at fixed shape and width, the linewidth and closed-well energy alone should determine the absolute tail of the well population for every profile in Sec.~\ref{sec:scope}.

We used AI assistance to develop the spectral argument in Ref.~\cite{mathpaper}. Claude Fable~5.2 and GPT-6.2 Astra assisted in constructing and compiling the Lean~4 formalization~\cite{leanrepo}. The proof starts with a self-adjoint Hamiltonian, identifies the spectral integral with its unitary evolution and controls the error as the crossing recedes. The choice of state, detector and order of limits determines what this theorem predicts for a measurement~\cite{krippendorf2026}.

\paragraph{From a transfer estimate to a matter-wave mirror.}
The action estimate $\ln(aK_q)=S_0+o(S_0)$ leaves the prefactor undetermined. The proof normalizes the transfer matrix at the resonance and at threshold by the \emph{same} exit slope $K_q$ [Eq.~(\ref{eq:common-sm})]. We can read off the mirror picture from the resulting pair of limits,
\[
  K_q^2\Gamma_q\longrightarrow4k_1^3/a,\qquad
  F_q(0)/K_q\longrightarrow a .
\]
The first limit gives the decay rate as the transmission probability divided by the round-trip time [Eq.~(\ref{eq:width-sm})]. The second fixes the long wave in the well via the round-trip denominator [Eq.~(\ref{eq:FP-Jost-sm})]. The spectral kernel samples this wave twice, once in the initial overlap and once at the detector. Each factor $1/F_q(0)$ is proportional to the transmission amplitude at $E_1$ in the opaque limit. Together they supply one transmission probability to the late-time amplitude. This explains why the \emph{population} coefficient scales as the square of the linewidth.

\paragraph{A check on the detector.}
Eliminating $K_q$ and inserting the ground-state overlap gives the absolute coefficient in Eq.~(\Leq{matched-weights}). The leading threshold wave is proportional to $x$. Projecting it onto $\phi_1$ retains the fraction $|\langle\phi_1,x\rangle|^2/\norm{x}^2=6/\pi^2$ of its squared norm. The two detectors therefore give different dimensionless coefficients,
\[
 \frac{\pi}{96}\quad\text{(whole well)},\qquad
 \frac{6}{\pi^2}\,\frac{\pi}{96}=\frac{1}{16\pi}\quad\text{(return to $\phi_1$)} .
\]
The return coefficient agrees with earlier work [Eq.~(\ref{eq:return-sm})]. The same profile places $7/8$ of the tail in the half nearest the barrier, where the pole fraction tends to $1/2$. This gives the cycle-averaged fraction $11/16$ at equality. When averaging fails, the two distinct profiles suggest measuring the power difference between two orthogonal modes (Sec.~\ref{sec:numerics-sm}).

\paragraph{Which limit does the measurement probe?}
The phase scan tests the initial overlap at one barrier height. For the Gaussian at $\widetilde t=4$ in Table~\ref{tab:phase-sm}, $P_\pi/P_1$ and $P_{\rm inc}/P_1$ are within $0.5\%$ of their limits while $t^3P_1$ is still $15\%$ low. Testing the absolute linewidth law requires independent linewidth measurements and a height scan [Eq.~(\Leq{width-tail-test})]. For a thermal gas, Eq.~(\ref{eq:orbital-error-sm}) controls all occupied modes together. The pole selects the ground orbital while every occupied orbital feeds the tail. This difference links the advance of the crossing to the beat visibility (Sec.~\ref{sec:window-sm}).

\paragraph{Proof record.}
The proofs in the companion paper~\cite{mathpaper} correspond to the public Lean~4 release v1.0.0~\cite{leanrepo} at commit
\begin{center}\texttt{cb969c1abb0673578c8ce93bce79f38ae1bfc7a8}.\end{center}
Table~\ref{tab:lean-map} links the proofs to selected declarations in \texttt{ABCFormal/}. The \texttt{verification/} directory in this release contains the full map and compiled types. Table~\ref{tab:derived} lists the additional analytic steps, physical interpretations and numerical calculations outside the formalization.

\clearpage
\begin{table}[!ht]
\caption{Results used in the Letter, proofs in Ref.~\cite{mathpaper} and representative Lean declarations (module\,$\cdot$\,declaration).}
\label{tab:lean-map}
\renewcommand{\arraystretch}{0.96}
\small
\begin{ruledtabular}
\begin{tabular}{lll}
\SMcell{0.30}{Result} & \SMcell{0.14}{Ref.~\cite{mathpaper}} & \SMcell{0.50}{Lean declarations}\\ \hline
\SMcell{0.30}{Spectral representation of the evolution, Eq.~(\ref{eq:spectral-sm})} & \SMcell{0.14}{Lemmas~1.1--1.3, Prop.~5.6} & \SMcell{0.50}{\texttt{PaperPhysicalResolvent\,$\cdot$\,physical\_kernel\_jump}; \texttt{AbstractStone\,$\cdot$\,evolution\_eq\_boundary\_jump}, \texttt{PaperEvolutionSupplement\,$\cdot$\,\allowbreak boxed\_spectral\_representation}, \texttt{capped\_spectral\_representation}}\\
\SMcell{0.30}{Threshold wave at a fixed barrier, Eq.~(\ref{eq:tail-sm})} & \SMcell{0.14}{Thm.~2.1, Lemma~2.2, Remark~5.10} & \SMcell{0.50}{\texttt{WholeRay\,$\cdot$\,whole\_cut\_of\_local\_continuity}; \texttt{StripFourier\,$\cdot$\,fullFourier\_strip\_endpoint}, \texttt{PaperThresholdSupplement\,$\cdot$\,\allowbreak local\_rank\_one\_threshold}, \texttt{PaperEvolution\,$\cdot$\,boxed\_unitary\_strong}}\\
\SMcell{0.30}{Late root and action criterion, Eqs.~(\ref{eq:lambert-sm}) and (\ref{eq:two-costs-sm})} & \SMcell{0.14}{Lemma~3.1, Thm.~3.2, Cor.~3.3} & \SMcell{0.50}{\texttt{Action\,$\cdot$\,lateRoot\_refined}, \texttt{coefficient\_of\_two\_actions}, \texttt{coefficient\_ten\_iff}; \texttt{ProfileUniversality\,$\cdot$\,action\_matching\_iff}}\\
\SMcell{0.30}{Common transfer factor, Eq.~(\Leq{common-transfer})} & \SMcell{0.14}{Props.~4.4, 4.6} & \SMcell{0.50}{\texttt{ProfileTerminal\,$\cdot$\,slope\_profile\_action}; \texttt{ProfilePropagation\,$\cdot$\,actual\_asymptotic}}\\
\SMcell{0.30}{First well resonance and its width, $K_q^2\Gamma_q\to4k_1^3/a$} & \SMcell{0.14}{Thm.~4.7} & \SMcell{0.50}{\texttt{ProfilePole\,$\cdot$\,select\_first}, \texttt{secant\_limit}, \texttt{width\_limit}}\\
\SMcell{0.30}{Resonance of the given profile; $S_0-S_R\to0$} & \SMcell{0.14}{Thm.~4.8} & \SMcell{0.50}{\texttt{ProfileModel\,$\cdot$\,Barrier.exists\_ground\_pole}; \texttt{ProfileResonanceAction\,$\cdot$\,action\_gap}}\\
\SMcell{0.30}{Weights of the boxed and capped ground states, Eq.~(\Leq{matched-weights})} & \SMcell{0.14}{Prop.~4.12} & \SMcell{0.50}{\texttt{ProfileCapExact\,$\cdot$\,matched\_prefactors}}\\
\SMcell{0.30}{One-orbital relative error on the window} & \SMcell{0.14}{Thm.~5.1} & \SMcell{0.50}{\texttt{MovingTwilight\,$\cdot$\,exact\_unitary\_twilight}, \texttt{PaperProfileRealization\,$\cdot$\,unitary\_twilight\_of\_cells}}\\
\SMcell{0.30}{Source overlaps of the box orbitals, Eq.~(\ref{eq:source-sm})} & \SMcell{0.14}{Prop.~9.1} & \SMcell{0.50}{\texttt{FermiGas\,$\cdot$\,modeSource\_wronskian}, \texttt{modeSource\_zero}, \texttt{modeSource\_ratio}, \texttt{modeSource\_first\_energy}}\\
\SMcell{0.30}{Tail of the count at fixed height, Eq.~(\ref{eq:fixed-gas-sm})} & \SMcell{0.14}{Prop.~9.2} & \SMcell{0.50}{\texttt{FermiGas\,$\cdot$\,weighted\_fixed\_height\_wave}, \texttt{weighted\_fixed\_height}}\\
\SMcell{0.30}{Relative error of the count on the window, Eqs.~(\ref{eq:wave-relative-sm}) and (\ref{eq:relative-sm})} & \SMcell{0.14}{Thm.~9.3} & \SMcell{0.50}{\texttt{FermiGas\,$\cdot$\,mode\_evolution\_eq\_green}, \texttt{uniform\_orbital\_window}, \texttt{weighted\_window\_wave}, \texttt{weighted\_model\_lower}, \texttt{weighted\_window\_number}}\\
\SMcell{0.30}{Crossing for given occupations, Eqs.~(\ref{eq:weights-sm})--(\ref{eq:shift-sm})} & \SMcell{0.14}{Cor.~9.4} & \SMcell{0.50}{\texttt{FermiGas\,$\cdot$\,weighted\_pole\_limit}, \texttt{weighted\_tail}, \texttt{fifth\_power\_crossing}, \texttt{weighted\_twilight}, \texttt{filled\_box\_twilight}, \texttt{fermi\_dirac\_twilight}}\\
\end{tabular}
\end{ruledtabular}
\end{table}

\paragraph{What the formal statements assume.}
The structure \texttt{ProfileModel.Barrier} specifies fixed $a,\ell>0$ (with $d$ denoting the barrier width), a bounded nonnegative profile made of finitely many continuous pieces, and $\int_s^tU>0$ on every subinterval of the barrier. These assumptions imply both the limit~(\ref{eq:common-sm}) and $\ln K_q/S_0\to1$. They impose no semiclassical approximation, pole structure or transfer-matrix asymptotics. The abstract pole theorem assumes a holomorphic family of unimodular transfer matrices, real at real energies, with the normalized limit. For the concrete profile, \texttt{Barrier.exists\_ground\_pole} establishes the existence of the pole.

For the gas, \texttt{IsOccupation} requires exactly $w_n\ge0$, $w_1>0$ and $\sum_nn^6w_n<\infty$. Lean numbers the orbitals from zero, $k=n-1$. We fix the weights before taking $q\to\infty$. The declarations \texttt{weighted\_window\_wave} and \texttt{weighted\_window\_number} state Eqs.~(\ref{eq:wave-relative-sm}) and (\ref{eq:relative-sm}) for the model and window in Eq.~(\ref{eq:model-sm}). The accompanying declarations establish convergence of the series, a nonempty window and positive denominators for large $q$. In particular, the denominator of Eq.~(\ref{eq:relative-sm}) retains interference between the pole and threshold waves within each orbital. Above a single barrier height, the bound~(\ref{eq:orbital-error-sm}) holds for every orbital throughout the window. Squaring and summing this bound explains the sixth-moment condition.

For sufficiently large $q$, \texttt{GasCrossing} gives a unique late root. It establishes $X_q/S_0\to10$, places the root in $I_q$, and gives both the shift $X_{q,w}-X_{q,1}\to-\ln(W/w_1)$ and the fifth-power limit with coefficient $\pi/96$. The Fermi--Dirac statements assume fixed $\beta>0$, real $\mu$ and $g_s>0$. They establish the moment condition, the bounds $1\le W/w_1\le\pi^2/6$ and both estimates on the window. The filled-box result holds for each fixed $N$.

\clearpage
\FloatBarrier
\begin{table}[!ht]
\caption{Additional derivations and numerical results in this Supplemental Material. The last column gives the basis for each step outside the formalization.}
\label{tab:derived}
\renewcommand{\arraystretch}{0.96}
\small
\begin{ruledtabular}
\begin{tabular}{lll}
\SMcell{0.44}{Statement} & \SMcell{0.13}{Status} & \SMcell{0.37}{Basis}\\ \hline
\SMcell{0.44}{Scattering amplitudes, round-trip response, long-wave reflection phase and Jost identities, Eqs.~(\ref{eq:rt-sm})--(\ref{eq:FP-Jost-sm})} & \SMcell{0.13}{consequence} & \SMcell{0.37}{Matching, $\det T_q=1$. Reversal exchanges the diagonal entries}\\
\SMcell{0.44}{$\Gamma_1/E_1\sim\mathcal D(E_1)/\pi$ and the transmission form $\mathcal D(E_1)^5/(96\pi^4)$} & \SMcell{0.13}{consequence} & \SMcell{0.37}{Props.~4.4, 4.6 and Thm.~4.7}\\
\SMcell{0.44}{Physical units; the coefficient $B_V$} & \SMcell{0.13}{consequence} & \SMcell{0.37}{Prop.~4.12}\\
\SMcell{0.44}{Widths of the higher resonances, $\Gamma_{q,n}/\Gamma_{q,1}\to n^3$ at fixed $n$} & \SMcell{0.13}{consequence} & \SMcell{0.37}{argument of Thm.~4.7 at $k_n$}\\
\SMcell{0.44}{Mean number as the trace~(\ref{eq:trace-sm}) and two-fermion probability near the crossing} & \SMcell{0.13}{consequence} & \SMcell{0.37}{Slater determinant and Thm.~9.3 (Secs.~\ref{sec:gas-sm} and~\ref{sec:scope-controls}). Ref.~\cite{mathpaper}, Sec.~9 formalizes the diagonal sum, without Fock space}\\
\SMcell{0.44}{Late density $3x^2/a^3$, visibility and limiting half-well fraction $f_D$} & \SMcell{0.13}{consequence} & \SMcell{0.37}{Prop.~9.2, Thm.~9.3 and Cor.~9.4, Secs.~\ref{sec:window-sm} and~\ref{sec:numerics-sm}}\\
\SMcell{0.44}{Calibration target, Eq.~(\Leq{width-tail-test}), and finite-height phase correction} & \SMcell{0.13}{consequence} & \SMcell{0.37}{Props.~4.12 and 9.2, low-energy matching}\\
\SMcell{0.44}{Kernel, evolution and endpoint integral of the Letter in physical units, Eqs.~(\Leq{spectral-kernel}), (\Leq{spectral-evolution}) and the display before Eq.~(\Leq{threshold-tail})} & \SMcell{0.13}{consequence} & \SMcell{0.37}{Lemmas~1.2 and 1.3, Thm.~2.1, with physical units restored outside Lean}\\
\SMcell{0.44}{Increasing width at fixed height, $X/S_R\to6+4\sqrt{V_0/(V_0-E_R)}$} & \SMcell{0.13}{conditional illustration} & \SMcell{0.37}{Cor.~3.3, with pole and envelope estimates assumed here for this limit}\\
\SMcell{0.44}{Return constant $1/(16\pi)$, Eq.~(\ref{eq:return-sm})} & \SMcell{0.13}{consequence} & \SMcell{0.37}{Prop.~4.12; Ref.~\cite{RamirezJimenez2019}}\\
\SMcell{0.44}{Two-mode phase scan, higher-order cancellation, extended window and preparation errors} & \SMcell{0.13}{derivation} & \SMcell{0.37}{Sec.~\ref{sec:cap}, source identity~(\ref{eq:source-sm}) and contour bounds of Sec.~\ref{sec:window-sm}}\\
\SMcell{0.44}{Point barrier and thin-barrier limit} & \SMcell{0.13}{consequence} & \SMcell{0.37}{direct matching and integration across a shrinking layer}\\
\SMcell{0.44}{$\mathcal R,\mathcal R_D$ and finite-height sensitivity of the late root} & \SMcell{0.13}{consequence} & \SMcell{0.37}{Eqs.~(\ref{eq:ca-sm}) and~(\ref{eq:lambert-sm}), mean value theorem}\\
\SMcell{0.44}{High-temperature limit $\mathcal B\to\pi^2/6$ at fixed $\mu$} & \SMcell{0.13}{consequence} & \SMcell{0.37}{dominated convergence; Cor.~9.4}\\
\SMcell{0.44}{$13\ln S_0$ correction and linewidth ratio $1/9$ for the square and double peak, Eq.~(\ref{eq:thirteen-sm}) and following text} & \SMcell{0.13}{consequence} & \SMcell{0.37}{explicit layer matrices; Thm.~4.7; Lemma~3.1}\\
\SMcell{0.44}{Three fixed-shape scans in Fig.~\ref{fig:crossing}(a)} & \SMcell{0.13}{numerical} & \SMcell{0.37}{\texttt{plot\_revision.py}, no interval bounds}\\
\SMcell{0.44}{Phase ratios, shape dependence, fixed-action and thin-barrier scans, Tables~\ref{tab:tail-test}--\ref{tab:signal-cuts} and Figs.~\ref{fig:sm-tradeoff} and~\ref{fig:profile-tests}} & \SMcell{0.13}{numerical} & \SMcell{0.37}{spectral quadrature, complex roots and a first-order expansion for the deep scan}\\
\SMcell{0.44}{Time traces, Fig.~\ref{fig:time-traces}, Table~\ref{tab:two-wave-check}, visibility and free reference} & \SMcell{0.13}{numerical} & \SMcell{0.37}{spectral quadrature and refinement, free propagator}\\
\SMcell{0.44}{Condensate counts, Table~\ref{tab:atomic-cost}, phase contrast, calibration and optical budgets} & \SMcell{0.13}{estimate} & \SMcell{0.37}{product evolution, detection statistics and error propagation}\\
\SMcell{0.44}{Optical mapping, pole rejection and coherent comparison of the two profiles} & \SMcell{0.13}{consequence} & \SMcell{0.37}{odd extension and projections in the scalar model}\\
\SMcell{0.44}{Projected intensities, $f_D$, sign changes and joint probabilities at finite height} & \SMcell{0.13}{numerical} & \SMcell{0.37}{spectral quadrature and calibration estimates (Secs.~\ref{sec:numerics-sm} and~\ref{sec:scope-controls})}\\
\end{tabular}
\end{ruledtabular}
\end{table}

\FloatBarrier
\paragraph{Validation record.}
The \href{https://github.com/Arendelle-ftl/twilight-moving-window-lean4/actions/runs/48393820103}{public verification run} at this commit imported 397 project modules with Lean~4.36.0 and mathlib \texttt{fc4f59e577feb1a4956671bc04ac18aaaf8cd842}. For 5805 safe declarations, the recorded axiom dependencies are limited to \texttt{propext}, \texttt{Classical.choice} and \texttt{Quot.sound}. The log reports six excluded unsafe or partial declarations without listing their names. The audit checked 333 distinct index entries and 306 endpoint references across 50 numbered statements. Table~\ref{tab:derived} lists additional results outside this audit.

\section{Scope}
\label{sec:scope-controls}
The weighted theorem gives the mean number of particles in the well. For ideal bosons in a single orbital, product evolution also gives the probability that all particles remain (Sec.~\ref{sec:numerics-sm}). The two-fermion result below combines the wave estimate with antisymmetry. Taking opacity and $N$ large together, in particular to test an intermediate $t^{-1/3}$ law, would require uniform control of higher resonances. The model excludes collisional rethermalization.

Two other examples have different preparations and detectors~\cite[Secs.~7 and~8]{mathpaper}. An exterior offset shifts the threshold for a rectangular barrier. For a displaced P\"oschl--Teller barrier, survival samples the full spectrum while the left-well detector uses a local energy window. The constant $\pi/96$ and the ensemble estimate are proved here only for Sec.~\ref{sec:scope}.

\paragraph{From a tunneling rate to a time trace.}
The net outward flux measures probability loss~\cite{direct16,andreassen2017}. If only the first resonance contributes, dividing this flux by the well population as in Eq.~(1) of Ref.~\cite{garbrechtshort25} gives $\Gamma_1/\hbar$ in physical units. Garbrecht and Wagner~\cite{garbrecht26} linked the instanton integration contour to the outgoing Gamow--Siegert boundary condition. They obtained excited-state widths by projecting the finite-time Euclidean propagator onto approximate excited states~\cite{garbrechtexc25}. Steingasser and Kaiser~\cite{kaiser25} recovered a finite Euclidean-time instanton from a regulated real-time saddle. Predicting the late population also requires the spectral weight at threshold. In our well the same transfer matrix gives the resonance width and, together with the initial orbital, the threshold weight. Section~\ref{sec:window-sm} bounds the error when the two contributions become comparable.

\paragraph{Complex paths and boundary conditions.}
Picard--Lefschetz theory selects the saddles that contribute to a real-time path integral~\cite{tanizaki14}. For the symmetric Rosen--Morse barrier, Feldbrugge, Jow and Pen traced how these paths change as the endpoints move~\cite{pen25} and showed how to continue complex paths across singularities~\cite{pen23}. Feldbrugge and Pen~\cite{pen26} studied quantum reflection at smooth and abrupt steps. Using resurgence, Feldbrugge~\cite{feldbrugge26} identified the tunneling path and checked the resummed result against the exact Rosen--Morse propagator. Our detector integrates the squared modulus of the propagated orbital over the well.

\paragraph{Other experimental readouts.}
Rothe \textit{et al.}~\cite{rothe2006} observed power-law luminescence in solution and related the turnover time, measured in lifetimes, to the logarithm of the energy-to-width ratio [their Eq.~(2)]. Giacosa \textit{et al.}~\cite{giacosa2026} report different tails in two detection bands with the same lifetime. The lifetime distributions and energy-migration models tested in Ref.~\cite{giacosacheck26} failed to reproduce the sharp turnover. An emission band and a spatial detector weight the spectrum differently. Photonic lattices have simulated all three decay regimes~\cite{crespi2019}. Our proposed continuous optical system avoids the upper band edge of a lattice and measures the power in the well.

\paragraph{What a phase scan tests.}
The phase ratios survive removal of the barrier. The free half-line has $F(0)=1$ and the same ratio $J_2(0)/J_1(0)=-1/2$. At $\widetilde t=4$ even free expansion gives $P_\pi/P_1=0.7996$ and $P_{\rm inc}/P_1=0.3999$. Repeat ground-orbital release without the barrier, retaining the wall and counting in $(0,a)$. At fixed height,
\[
 \frac{P_{1,V}(t)}{P_{1,\mathrm{free}}(t)}\longrightarrow F_q(0)^{-4}.
\]
In the units of the scans the free kernel is $[\,\ee^{\ii(x-y)^2/(4t)}-\ee^{\ii(x+y)^2/(4t)}\,]/\sqrt{4\pi\ii t}$. Integrating it against the ground orbital gives $P_{1,\mathrm{free}}=8.387\times10^{-5}$ and $2.487\times10^{-5}$ at $\widetilde t=4,6$. For the Gaussian in Table~\ref{tab:phase-sm} the corresponding ratios are $0.0383$ and $0.0443$, approaching $0.0451$. Testing the linewidth law still requires a height scan.

\paragraph{Counting a phase difference.}
Write $\Delta P=P_\pi-P_{\rm inc}$. At a fixed time, take $M$ independent releases at each of $\pi,+\pi/2,-\pi/2$, each with $N$ input atoms in total and detection efficiency $\eta$. For independent Poisson background of mean $b$ per release, the difference between the first sample mean and the average of the other two has mean $\eta N\Delta P$ and, for rare detections, variance
\[
 \frac{\eta N(P_\pi+P_{\rm inc}/2)+3b/2}{M}.
\]
At $\widetilde t=4$ for the same Gaussian, $\Delta P=1.289\times10^{-6}$. For $N=10^5$ the expected signal-to-noise ratio reaches three at $M=175$ per phase (525 releases) with ideal detection and zero background. With $\eta=0.5$ and $b=0.1$ it takes $M=674$ per phase. A differential background of $0.00645$ counts per release then biases the contrast by $10\%$. Normalizing to $P_1$ requires separate releases. The 700 per setting in Sec.~\ref{sec:numerics-sm} target $10\%$ precision on $P_\pi/P_1$. Interleave blank releases and the three phases, calibrate the optical profile at the atoms, and check contrast versus density. With exact mode weights and the same additive phase error distribution at all settings, $\Delta P/P_1\to(2/5)\langle\cos\epsilon\rangle$ for phase error $\epsilon$. Incoherent atoms with phase-independent counts dilute the contrast.

\paragraph{Time resolution at the crossing.}
Averaging the cosine of Sec.~\ref{sec:window-sm} over a time bin $\delta t$ multiplies the limiting visibility by $|\sin u/u|$, $u=E_R\delta t/(2\hbar)$. A quarter-period bin gives $0.9003$, close to the factor $\sqrt{4/5}=0.8944$ from filling a second orbital. Equal bins give a common factor that cancels in the ratio if nonzero.

For the barrier in Fig.~\ref{fig:sm-dynamics}(a) we sample Eq.~(\ref{eq:full-numerical-sm}) at 257 equally spaced times over one period centered on each crossing. With one and two filled orbitals, the sampled visibilities are $0.9411$ and $0.9185$, well above the opaque limits $0.7797$ and $0.6974$. The two-wave model gives $0.9412$ and $0.9185$. Keeping alternate points changes the visibilities by less than $5\times10^{-6}$. Raising the spatial order from 12 to 20 and tightening the tolerance from $6\times10^{-13}$ to $6\times10^{-14}$ changes counts by less than $6.1\times10^{-7}$ in relative terms. The infinite interval starts at $E=900$. Neither run gives warnings.

\clearpage
\paragraph{Counting both fermions.}
For two noninteracting spin-polarized fermions initially in $\phi_1,\phi_2$, integrate the squared Slater determinant of the restricted orbitals $u_i=u_{q,i}(t)$ over $W^2$~\cite{delcampo2011},
\[
 G_{ij}=\langle u_i,u_j\rangle_W,\qquad
 N_W^{(2)}=\operatorname{Tr}G,\qquad
 P_{\rm both}=\det G=\norm{u_1}^2\norm{u_2}^2-|\langle u_1,u_2\rangle_W|^2 .
\]
Garc\'ia-Calder\'on and Mendoza-Luna~\cite{garciamendoza11} identified mixed exponential and power-law terms for two particles. Here $t_w,P_\times$ refer to the crossing of the \emph{mean} count for two filled orbitals.

By Eq.~(\ref{eq:source-ratio-sm}) we can write the two leading waves as
\[
 M_{q,1}=\alpha v_R+\beta\widehat h,\qquad
 M_{q,2}=\lambda_q\alpha v_R-\tfrac12\beta\widehat h,\qquad
 \lambda_q=-\frac{1-z_q/E_1}{2(1-z_q/E_2)}\longrightarrow0.
\]
The squared moduli of $\alpha,\beta$ are the ground-orbital envelopes at $t$. Antisymmetry removes both equal-profile products. Taking the determinant in the remaining two-dimensional span gives $d_\perp^2|\alpha\beta|^2|1/2+\lambda_q|^2$, independent of the beat phase. For bounded $u=\Gamma_q(t-t_w)$, Eq.~(\ref{eq:wave-relative-sm}) gives $\norm{u_i-M_{q,i}}=o(\sqrt{P_\times})$. Thus each entry of $G/P_\times$ changes by $o(1)$ and stays bounded. Substituting the two mean-count envelopes yields
\[
 \frac{P_{\rm both}(t)}{P_\times^2}
 =\frac{d_\perp^2|1/2+\lambda_q|^2}{(5/4)(1+|\lambda_q|^2)}
 \ee^{-u}(1+u/X_w)^{-3}+o(1)
 \longrightarrow\frac{1-6/\pi^2}{5}\,\ee^{-u}.
\]
Here $d_\perp^2\to1-6/\pi^2$ [Eq.~(\ref{eq:density-sm})]. This limit concerns bounded offsets from the crossing. Joint probabilities generally require more information than the diagonal mean occupations provide.

\paragraph{Finite-height tests and sensitivity.}
At $Q=4$ we sampled 49 offsets over $-2\le u\le2$ by real-axis quadrature and refined the nearest zero of $N_+-N_-$. For Fig.~\ref{fig:crossing}(b) of the Letter this gives $12.49031-0.01397=12.47634$ lifetimes for one orbital. The last three columns refer to the pair at $u=0$.
\[
 \setlength{\arraycolsep}{6pt}\begin{array}{c c c c c c}
 \ell/a& u_{\rm zero}^{(1)}&u_{\rm zero}^{(2)}&
 P_{\rm both}&P_{\rm both}/P_\times^2&\text{two-wave ratio}\\ \hline
 0.5& 0.00061& 0.00223&2.80\times10^{-29}&0.00679&0.00679\\
 0.1&-0.01397&-0.04952&1.35\times10^{-13}&0.00327&0.00385
 \end{array}
\]
Raising the spatial order from 12 to 20 and reducing segment tolerances tenfold to $6\times10^{-14}$ (wide) and $2\times10^{-12}$ (thin) shifted zeros by less than $4\times10^{-7}$ lifetimes. Across 196 samples the scaled difference and scaled pair probability changed by less than $7\times10^{-7}$ and $1.3\times10^{-7}$, respectively. Direct integration of the antisymmetrized product checked the determinant.

The factor $|1/2+\lambda_q|^2$ suppresses both ratios relative to the limit $0.07841$. Even at $Q=96$ the wider barrier gives $0.07069$ in the two-wave model. At $Q=4$ the thinner barrier would need $7.4\times10^{12}$ ideal releases per coincidence.

\paragraph{Counting requirements for the two output ports.}
For one incident particle let $p_\pm$ denote the two port probabilities. The signed outcome $+1,-1$ or $0$ (neither port) has mean $D_p=p_+-p_-$ and variance $p_++p_--D_p^2$. For the thinner barrier at $u=-0.1,+0.1$, we find $D_p=8.17\times10^{-8},-9.39\times10^{-8}$, respectively. A signal-to-noise ratio of three requires about $1.76\times10^{10}$ and $1.36\times10^{10}$ independent ideal trials. With coherent light the variance per incident photon is $p_++p_-$ at unit efficiency. For $1$~mW at $780$~nm and $10\%$ efficiency, photon shot noise alone gives exposure times of $45$ and $35\,\mu{\rm s}$.

In this optical example the two settings lie $50.6\,\mu{\rm m}$ on either side of $z_\times$. Gains $1\pm\epsilon$ add a bias $\epsilon(p_++p_-)$. An error of operator norm $\delta$ in $Z$ changes the difference by at most $\delta N_W$. For either error acting alone, a bound of $0.0062$ preserves both signs in the absence of other noise. Combined biases, stray light and unequal losses must share the same margin. Swapping the two output paths between equal exposures and subtracting the signed counts cancels stable additive offsets and the differential gain term.

\paragraph{A common test for the eight profiles.}
For ground-state release at $g=0.3$, $\ell/a=0.1$, we calibrated $v_R$ separately for each barrier in Table~\ref{tab:robust-sm}. The offsets of the computed zeros from envelope equality range from $-0.052$ to $+0.068$ lifetimes. Guided by this scan we chose two common lengths. At $12.23$~mm ($15.5$ lifetimes) the power difference is positive in all eight cases. At $12.94$~mm ($16.4$ lifetimes) it is negative. Both settings precede the linewidth prediction of $18.13$ lifetimes. They bracket a zero. A finer length scan is needed to locate it.

The smallest absolute difference is $5.94\times10^{-9}$ of incident power. With the parameters above, photon shot noise alone requires at most $0.217$~ms for a signal-to-noise ratio of three. A differential background of order $10^{-8}$ could reverse the sign. We integrated the spatial overlaps analytically. Refining the energy quadrature and doubling the layers for continuous profiles at rematched width changed offsets by less than $2\times10^{-6}$ lifetimes and preserved both signs.

\end{document}